\documentclass[preprint, superscriptaddress,amsmath, nofootinbib]{revtex4-1}
\pdfoutput=1
\usepackage{array}[=2016-10-06]
\usepackage{dcolumn}
\usepackage{bm}
\usepackage{graphicx}
\usepackage{tikz}
\usepackage{rotating}
\usepackage{amssymb,amsmath}
\usepackage{multirow}
\usepackage{units,changes}
\usepackage{color,url}
\usepackage{tabu}
\usepackage[colorlinks=true,urlcolor=blue,anchorcolor=blue
,citecolor=blue,filecolor=blue,linkcolor=blue,menucolor=blue
,linktocpage=true,pdfproducer=medialab,pdfa=true]{hyperref}
\usepackage{colordvi}
\usepackage{subcaption}
\def\beqa{\begin{eqnarray}}
\def\eeqa{\end{eqnarray}}

\usepackage{soul}
\usepackage{slashed}
\usepackage{booktabs}
\usetikzlibrary{arrows.meta,positioning,calc,backgrounds}
\usepackage{etoolbox}
\usepackage{adjustbox}
\AtBeginEnvironment{table}{\linespread{1}\selectfont}
\begin{document}

\title{Exploring QCD-like strongly interacting dark sectors with a gauged $U(1)_{L_{\mu}-L_{\tau}}$ symmetry}
\def\slash#1{#1\!\!\!/}

\author{Chih-Ting Lu}
\email{ctlu@njnu.edu.cn}
\affiliation{Department of Physics and Institute of Theoretical Physics, Nanjing Normal University, Nanjing, 210023, P. R. China}
\affiliation{Nanjing Key Laboratory of Particle Physics and Astrophysics, Nanjing, 210023, China}

\author{Changbin Xi}
\email{241002057@njnu.edu.cn}
\affiliation{Department of Physics and Institute of Theoretical Physics, Nanjing Normal University, Nanjing, 210023, P. R. China}

\begin{abstract}
We investigate the collider phenomenology and cosmology of a QCD-like strongly interacting dark sector through the $U(1)_{L_\mu-L_\tau}$ gauge boson $Z'$. At a $3~\mathrm{TeV}$ muon collider, dark quark pair production in association with an ISR photon gives rise to invisible or lepton-rich semi-visible dark showers. 
For the monophoton search, it probes $g_{\mu\tau}$ down to about $7\times 10^{-3}$. 
For lighter long-lived $\rho_d^0$ decaying to muons, isolated displaced muons and displaced muon jets complement the monophoton channel across broad regions of parameter space. For heavier $\rho_d^0$, as the $\tau^+\tau^-$ decay channel opens, searches for muons from short-lived and long-lived $\rho_d^0$'s complement semi-visible (displaced or emerging) jets 
analyzes, extending coverage to larger couplings while probing $g_{\mu\tau}$ down to the $3\times 10^{-3}$ level. By contrast, other bounds from direct searches for light $\rho_d^0$ remain weak owing to the $m_{\rho_d}^2/m_{Z'}^2$ suppression in the coupling. For stable dark pion DM, we compute the thermal relic abundance from $2\to 2$ and $3\to 2$ annihilation processes. 
On the forbidden annihilation branch, muon collider searches cover nearly all thermally equilibrated relic density solutions for $m_{\rho_d}=5$, $10~\mathrm{GeV}$, whereas for $m_{\rho_d}=1$, $3~\mathrm{GeV}$, the coverage is more sensitive to the dark meson mass ratio and leaves gaps at low $m_{Z'}$ and large $g_{\mu\tau}$ that can be partially probed at $1~\mathrm{GeV}$ by future NA64$\mu$ runs. For direct annihilation at $m_{\rho_d}/m_{\pi_d}>2$, the monophoton search covers all sampled relic density solutions. Finally, GeV-scale $\pi_d$'s satisfy self-interaction and current indirect detection bounds, while $\pi_d$--$p$ direct detection constrains heavier $\pi_d$ benchmarks,
highlighting the complementarity among collider, fixed-target, and DM probes.
\end{abstract}

\maketitle


\newpage 
\section{Introduction}

Astrophysical and cosmological observations provide strong evidence for dark matter (DM)~\cite{Planck:2018vyg}, but its microscopic particle nature and interactions remain unknown.
As conventional weakly interacting massive particle (WIMP) scenarios face increasingly stringent constraints from direct detection and collider searches~\cite{LZ:2024zvo,CMS:2021far,ATLAS:2021kxv}, dark sectors with richer dynamics have attracted growing interest. In particular, Hidden Valley models with a confining, QCD-like dark sector can provide composite DM candidates and novel collider signatures beyond those of conventional missing-energy searches~\cite{Strassler:2006im,Schwaller:2015gea,Cohen:2015toa,Knapen:2016hky,Pierce:2017taw,Park:2017rfb,Bernreuther:2019pfb,Li:2019wce,Cohen:2020afv,Bernreuther:2020xus,Knapen:2021eip,Zhang:2021orr,Cheng:2021kjg,Cohen:2023mya,Lu:2023gjk,Carmona:2024tkg,Liu:2025bbc,Lu:2025cty,Chen:2025btv,Cheng:2026bqf,Li:2026jop,Batz:2026jka}\footnote{Reviews of novel dark shower signatures can be found in Refs.~\cite{Alimena:2019zri,Albouy:2022cin,Asadi:2026mip}.}.

In a QCD-like dark sector, dark quarks confine and form composite hadrons, such as dark pions $\pi_d$ and dark rho mesons $\rho_d$. With suitable dark-flavor symmetries and a dark $G$-parity, the lightest dark pions are stable and can constitute thermal relic DM~\cite{Bernreuther:2019pfb}. In addition to direct annihilation into Standard Model (SM) particles,
the DM relic abundance can also be determined by forbidden annihilation
$\pi_d\pi_d\to\rho_d\rho_d$~\cite{Bernreuther:2019pfb}
and $3\to2$ annihilation
$3\pi_d\to\pi_d\rho_d$~\cite{Bernreuther:2023kcg}.
In early Hidden Valley models, the portal gauge boson $Z'$ can couple to both SM quarks and charged leptons~\cite{Strassler:2006im}. 
Such couplings lead to strong constraints from fermion-pair production at electron--positron colliders and dilepton resonance searches at hadron colliders~\cite{Aad:2019fac,Sirunyan:2021khd}.
To alleviate these constraints, subsequent phenomenological studies have considered simplified leptophobic $Z'$ portals, which give rise to signatures such as semi-visible jets and displaced dark-hadron decays at the LHC~\cite{Cohen:2015toa,Bernreuther:2019pfb,Bernreuther:2020xus}. 
Flavor-selective vector portals have also been explored in searches for semi-visible jets enriched in non-isolated tau leptons~\cite{Beauchesne:2022phk}. 
However, explicit UV completions of the simplified leptophobic $Z'$ portals are not specified in these phenomenological studies.

In this work, we consider an anomaly-free, renormalizable model with a QCD-like strongly interacting dark sector coupled to the SM particles through a gauged $U(1)_{L_\mu-L_\tau}$ symmetry.
Unlike leptophobic $Z'$ portals, the $U(1)_{L_\mu-L_\tau}$ gauge boson couples directly to muons, tau leptons, and their corresponding neutrinos, making high-energy muon colliders particularly suitable for probing the dark sector.
Dark showering and hadronization followed by dark meson decays can produce multiple collimated muons, tau leptons, and neutrinos in the final state. We investigate the novel dark shower signatures of this model at a muon collider with $\sqrt{s}=3~\mathrm{TeV}$ and an integrated luminosity of $1~\mathrm{ab}^{-1}$.
We also explore complementary constraints and projected sensitivities from fixed-target and neutrino experiments. Furthermore, we investigate the DM phenomenology of stable dark pions, including their thermal relic abundance, self-interactions, and constraints from direct and indirect detection experiments.

The remainder of this paper is organized as follows. Section~\ref{sec:model} presents the dark QCD with gauged $U(1)_{L_\mu-L_\tau}$ model, dark meson stability, and vector mixing and decays. Section~\ref{sec:muc} describes the signal and background analyses at the $3~\mathrm{TeV}$ muon collider. Section~\ref{sec:constraint} first discusses light dark vector meson constraints and projections from collider, fixed-target, and neutrino experiments, and then investigates dark pion DM phenomenology, including the relic density, self-interactions, and direct and indirect detection. Section~\ref{sec:conclusion} summarizes our results. Appendices~\ref{app:meson_eft}--\ref{sec:rdapp} contain technical details of the effective Lagrangian, signal cross sections, simulation settings, cutflow efficiencies, and dark pion reaction rates.

\section{The gauged $U(1)_{L_{\mu}-L_{\tau}}$ model with strongly interacting dark sectors}\label{sec:model}

\begin{table}[h]
\centering
\renewcommand{\arraystretch}{1.0}
\begin{tabular}{|c|c|c|c|c|}
\hline
 & Fields & $SU(2)_L$ & $U(1)_Y$ & $U(1)_{L_{\mu}-L_{\tau}}$ \\
\hline \hline
fermion & $L_2 = (\nu_{\mu},\mu_L)$ & 2 & -1/2 & +1 \\
\hline 
 & $L_3 = (\nu_{\tau},\tau_L)$ & 2 & -1/2 & -1 \\
\hline 
 & $\mu_R$ & 1 & -1 & +1 \\
\hline 
 & $\tau_R$ & 1 & -1 & -1 \\
\hline 
 & $q_{d,1}$ & 1 & 0 & +10 \\
\hline 
 & $q_{d,2}$ & 1 & 0 & -10 \\
\hline \hline
scalar & $H$ & 2 & 1/2 & 0 \\
\hline 
 & $\Phi$ & 1 & 0 & +3 \\
\hline 
\end{tabular}
\caption{The $U(1)_{L_{\mu}-L_{\tau}}$ charges $Q_{\mu\tau}$ for related particles.}
\label{tab:particle notataion}
\end{table}

Our QCD-like dark sector contains two vector-like dark quarks $q_{d,1}$ and $q_{d,2}$ in the fundamental representation of a dark $SU(3)$ gauge group. Their strong interactions inside the dark sector are described by 
\begin{equation}
{\mathcal L}_{DQCD} = 
-\frac{1}{4}G^{\prime a}_{\mu\nu}G^{\prime a\mu\nu} + \overline{q_{d,i}}i D\!\!\!\!/ \,q_{d,i} - \overline{q_{d,i}}M_{d,i}q_{d,i}, 
\end{equation}
where $i=1,2$. The $U(1)_{L_{\mu}-L_{\tau}}$ charges $Q_{\mu\tau}$ are listed in Table~\ref{tab:particle notataion}\footnote{
Notice we don't choose $Q_{\mu\tau}(\Phi) = \pm 20, \pm2$
since these choices allow
$(\overline{q_{d,1}}q_{d,2}\Phi^{(\ast)} + \mathrm{h.c.})$
and dimension-five operators, e.g.,
$\frac{1}{\Lambda_5}\Phi^{(\ast)}
\overline{L_2}H\tau_R+\mathrm{h.c.}$,
respectively, where $\Lambda_5$ denotes the new-physics scale.
For the former, after SSB and dark quark hadronization,
dark pions become unstable and can no longer be DM candidates.
For the latter, charged lepton flavor violation (CLFV)
can be induced~\cite{Ema:2026dao}.}. A complex scalar $\Phi$ breaks the $U(1)_{L_\mu-L_\tau}$ symmetry and gives the mass of $Z'$. The relevant Lagrangian is 
\begin{align}
{\mathcal L} = & 
g_{\mu\tau}Z'_{\mu}\left( \overline{L_2}\gamma^{\mu}L_2 + \overline{\mu_R}\gamma^{\mu}\mu_R - \overline{L_3}\gamma^{\mu}L_3 - \overline{\tau_R}\gamma^{\mu}\tau_R + 10\overline{q_{d,1}}\gamma^{\mu}q_{d,1} -10\overline{q_{d,2}}\gamma^{\mu}q_{d,2} \right), 
\nonumber  \\ & 
-\frac{1}{4}Z^{\prime\mu\nu}Z'_{\mu\nu}-\frac{1}{2}\epsilon Z^{\prime\mu\nu}B_{\mu\nu} +(D_{\mu}\Phi)^{\dagger}D^{\mu}\Phi - V(\Phi,H)
\end{align}
where $D_{\mu} = \partial_{\mu} - ig_{\mu\tau}Q_{\mu\tau}Z'_{\mu}$ and
\begin{align}
V(H,\Phi) = & 
-\mu^2_H H^{\dagger}H +\lambda_H (H^{\dagger}H)^2 -\mu^2_\Phi \Phi^{\ast}\Phi +\lambda_\Phi (\Phi^{\ast}\Phi)^2 
\nonumber  \\ &
+\lambda_{H\Phi}(H^{\dagger}H)(\Phi^{\ast}\Phi)
\end{align}

We assume the chiral symmetry breaking pattern $SU(2)_L\times SU(2)_R\to SU(2)_V$ for dark quarks.
Below the confinement scale, we adopt the dark meson
effective theory of Ref.~\cite{Bernreuther:2019pfb}
to describe the dark pions
and dark rho mesons.\footnote{In general, the dark hadron spectrum also contains
the flavor-singlet pseudoscalar and vector mesons $\eta_d$
and $\omega_d$, respectively, as well as dark baryons.
Following Ref.~\cite{Bernreuther:2019pfb}, we assume that
these states are sufficiently heavy to play no significant
role in the phenomenology considered here.}
The two dark quark flavors are mass degenerate and carry portal charges $Q=\operatorname{diag}(10,-10)$. Following Ref.~\cite{Bernreuther:2019pfb}, we determine the stability of the dark mesons as follows. The charged dark pions $\pi_d^\pm$ are the lightest states with nonzero dark flavor charge and are therefore stable. The neutral dark pion $\pi_d^0$ cannot decay through a single $Z'$ because the vacuum-to-pion matrix element of the vector dark current vanishes; its anomalous $\pi_d^0Z'Z'$ coupling also vanishes since $\operatorname{Tr}(T^3Q^2)=0$ for $Q^2=100\,\mathbf 1$. Higher-order Wess--Zumino--Witten~\cite{Witten:1983tw,Wess:1971yu} interactions could nevertheless induce its decay. As in Refs.~\cite{Bernreuther:2019pfb,Berlin:2018tvf}, we impose the dark $G$-parity $G_d=C'\times Z_2\times U_q$, where $C'$ is $U(1)'$ charge conjugation, $Z_2$ sends $Z'_\mu\to-Z'_\mu$, and $U_q=\left(\begin{smallmatrix}0&1\\-1&0\end{smallmatrix}\right)$ satisfies $U_q^\dagger Q U_q=-Q^T$. With degenerate dark quark masses, the dark quark mass and portal terms respect this symmetry. Under the combined transformation, the portal vector current, $Z'$, $\Phi$, and the SM fields are even. In the dark meson effective theory of Appendix~\ref{app:meson_eft}, the meson matrices transform as $\Pi\to-\Pi$ and $V_\mu\to V_\mu$, so all dark pions are $G_d$ odd while the dark rho mesons are even. Consequently, $G_d$ forbids $\pi_d^0$ decays to SM states, while dark flavor conservation forbids $\rho_d^\pm$ decays to SM states.

For $m_{\rho_d}<2m_{\pi_d}$, the strong decay $\rho_d^\pm\to\pi_d^\pm\pi_d^0$ is closed such that $\rho_d^\pm$ is stable. The $\rho_d^0$ is $G_d$ even and can decay to SM particles through its mixing with $Z'$, as discussed in Appendix~\ref{app:meson_eft}.
At tree level, the partial decay widths of $Z'$ into charged leptons,
neutrinos, and dark quarks are
\begin{align}
\Gamma(Z'\to \ell^+\ell^-)
&=\frac{g_{\mu\tau}^2m_{Z'}}{12\pi}
\left(1+2\frac{m_\ell^2}{m_{Z'}^2}\right)
\sqrt{1-\frac{4m_\ell^2}{m_{Z'}^2}},
\quad \ell=\mu,\tau,
\label{eq:Zp_lepton_width}\\
\Gamma(Z'\to\nu_\ell\bar\nu_\ell)
&=\frac{g_{\mu\tau}^2m_{Z'}}{24\pi},
\quad \ell=\mu,\tau,
\label{eq:Zp_neutrino_width}\\
\Gamma(Z'\to q_{d,i}\bar q_{d,i})
&=\frac{25g_{\mu\tau}^2m_{Z'}}{\pi}
\left(1+2\frac{m_{q_d}^2}{m_{Z'}^2}\right)
\sqrt{1-\frac{4m_{q_d}^2}{m_{Z'}^2}},
\quad i=1,2,
\label{eq:Zp_darkquark_width}
\end{align}
where the charged lepton and dark quark decay channels are included when
kinematically allowed. The total width of $Z'$ is
\begin{equation}
\Gamma_{Z'}=
\sum_{\ell=\mu,\tau}
\left[
\Gamma(Z'\to\ell^+\ell^-)
+\Gamma(Z'\to\nu_\ell\bar\nu_\ell)
\right]
+\sum_{i=1}^{2}\Gamma(Z'\to q_{d,i}\bar q_{d,i}).
\label{eq:Zp_total_width}
\end{equation}
The portal-charge magnitude is chosen so that the $Z'$ branching fractions
to $\mu^+\mu^-$ and $\tau^+\tau^-$ are each below $3\times10^{-3}$.
Mixing with the $Z'$ couples the $\rho_d^0$ to the SM lepton current
\[
J_{L_\mu-L_\tau}^\mu =
\bar\mu\gamma^\mu\mu-\bar\tau\gamma^\mu\tau
+\bar\nu_\mu\gamma^\mu P_L\nu_\mu
-\bar\nu_\tau\gamma^\mu P_L\nu_\tau,
\]
where $P_L=(1-\gamma^5)/2$. For $m_{Z'}\gg m_{\rho_d}$,
the effective coupling is given at leading order by
\begin{equation}
g_{\rho\ell}\simeq
\frac{20g_{\mu\tau}^2}{g}
\frac{m_{\rho_d}^2}{m_{Z'}^2},
\qquad
\mathcal L_{\rho\ell}
=g_{\rho\ell}\rho_\mu^0J_{L_\mu-L_\tau}^{\mu}.
\label{eq:rho_lepton_interaction}
\end{equation}
The corresponding leading $\rho_d^0$ partial widths are
\begin{equation}
\label{eq:Gammarho}
\Gamma(\rho_d^0\to\ell^+\ell^-)
= \frac{100}{3\pi}\,
\frac{g_{\mu\tau}^{4}}{g^{2}}\,
\frac{m_{\rho_d^0}^{5}}{m_{Z'}^{4}}\,
\sqrt{1 - \frac{4m_{\ell}^{2}}{m_{\rho_d^0}^{2}}}\,
\left(1 + \frac{2m_{\ell}^{2}}{m_{\rho_d^0}^{2}}\right), \quad \ell = \mu, \tau,\quad m_{\rho_d^0}>2m_\ell,
\end{equation}
\begin{equation}
\label{eq:Gammarhonu}
\Gamma(\rho_d^0\to \nu_\ell\bar{\nu}_\ell)
= \frac{50}{3\pi}\,
\frac{g_{\mu\tau}^{4}}{g^{2}}\,
\frac{m_{\rho_d^0}^{5}}{m_{Z'}^{4}},
\quad \ell = \mu, \tau.
\end{equation}

For $m_{\rho_d^0}<2m_{\pi_d}$, the total width of $\rho_d^0$ is the sum over the
open charged lepton and neutrino channels.
We use the KSRF relation~\cite{Kawarabayashi:1966kd,Riazuddin:1966sw}, $f_\pi=m_\rho/(\sqrt{2}\,g)$, where $g$ is the dark pion--rho coupling.
The dark meson effective Lagrangian and the details of $\rho_d^0$--$Z'$ mixing are given in Appendix~\ref{app:meson_eft}.
The low energy model is therefore characterized
by five independent input parameters,
\begin{equation}
\left\{
m_\pi,\ m_\rho,\ m_{Z'},\ g,\ g_{\mu\tau}
\right\}.
\label{eq:model_parameters}
\end{equation}

\section{Search strategies at the $3$ TeV muon collider}\label{sec:muc}

The model is implemented in FeynRules~\cite{Alloul:2013bka}, and the signal processes $\mu^+\mu^-\to q_{d,i}\bar q_{d,i}\gamma$ ($i=1,2$) are generated with MadGraph5\_aMC@NLO~3.5.8~\cite{Alwall:2014hca}.
At the generator level, we require $p_T^\gamma>10~\mathrm{GeV}$ and $|\eta_\gamma|<2.5$.
The two dark quarks have equal masses, $m_{q_{d,1}}=m_{q_{d,2}}=m_{\rho_d}/10$.
Dark showers, hadronization, and dark meson decays are simulated with the Hidden Valley module of Pythia~8.312~\cite{Bierlich:2022pfr}.
We set $N_{c_D}=3$, $N_{f_D}=2$, $\Lambda_{\mathrm D}=m_{\rho_d}$, $p_{T,\min}^{\mathrm{FSR}}=1.1m_{\rho_d}$, and $\texttt{HiddenValley:probVector}=0.51$ to obtain
$r_{\rm inv}\simeq 0.75$, where $r_{\rm inv}$ is defined as
the average fraction of stable dark hadrons among all
produced dark hadrons~\cite{Cohen:2017pzm,Albouy:2022cin}.
For the shower simulation, we set $m_{\rho_d^{0,\pm}}=m_{\rho_d}$ and $m_{\pi_d^{0,\pm}}=m_{\pi_d}=m_{\rho_d}/1.5$.
We treat $\pi_d^{0,\pm}$ and $\rho_d^\pm$ as stable, while $\rho_d^0$ can decay into $\mu^+\mu^-$, $\tau^+\tau^-$, and $\nu_{\mu,\tau}\bar\nu_{\mu,\tau}$, depending on its mass.
Detector effects are simulated using Delphes~3.5.1~\cite{deFavereau:2013fsa} and Gaussian smearing with the resolution parameters given in Table~\ref{tab:gaussian_smearing}~\cite{InternationalMuonCollider:2025sys,Carrasco:2025bct}. A reliable estimate of the beam-induced background (BIB) requires detailed detector simulations, which are beyond the scope of this work. 

We calculate the signal cross section as
\begin{equation}
\sigma_{\rm full}(s)=
\int_{4m_{q_d}^2}^{Q_{\max}^2} dQ^2\,
\sigma_{\gamma Z'^*}^{\rm cuts}(s,Q^2)
\frac{Q\,\Gamma_{\rm dark}(Q)}
{\pi\big[(Q^2-m_{Z'}^2)^2+m_{Z'}^2\Gamma_{Z'}^2\big]} .
\label{eq:muc_full_rate}
\end{equation}
Here $Q$ is the invariant mass of the dark quark pair,
and $m_{q_d}$ is the common dark quark mass.
$\Gamma_{\rm dark}(Q)$ sums the two dark quark partial widths at the scale $Q$,
and the production kernel includes the photon cuts specified above.
For a narrow resonance sufficiently far from the phase-space
boundaries, the production kernel and partial decay widths
can be approximated by their on-shell values. The integral then gives
\begin{equation}
\sigma_{\rm NWA}=
\sigma_{\gamma Z'}^{\rm cuts}(s,m_{Z'}^2)
\sum_{i=1}^2 \operatorname{Br}(Z'\to q_{d,i}\bar q_{d,i}).
\label{eq:muc_nwa_rate}
\end{equation}
At fixed masses and charges, the partial widths scale as
$g_{\mu\tau}^2$, so the branching fractions are independent of this
coupling. In the narrow-width limit, the cross section at any $g_{\mu\tau}$
can be obtained by rescaling that at a reference coupling
$g_{\mu\tau,0}$, $\sigma(g_{\mu\tau}) =
\sigma(g_{\mu\tau,0})(g_{\mu\tau}/g_{\mu\tau,0})^2$. 
As the coupling increases, the resonance broadens and the off-shell
contribution spoils this scaling. We then evaluate the total decay width
$\Gamma_{Z'}$ and the integral in Eq.~\eqref{eq:muc_full_rate} at each coupling.
Appendix~\ref{app:muc_rate} gives the kernel and compares the results
with direct MadGraph5\_aMC@NLO calculations.

\begin{figure}[htbp]
\centering
\includegraphics[width=0.6\textwidth]{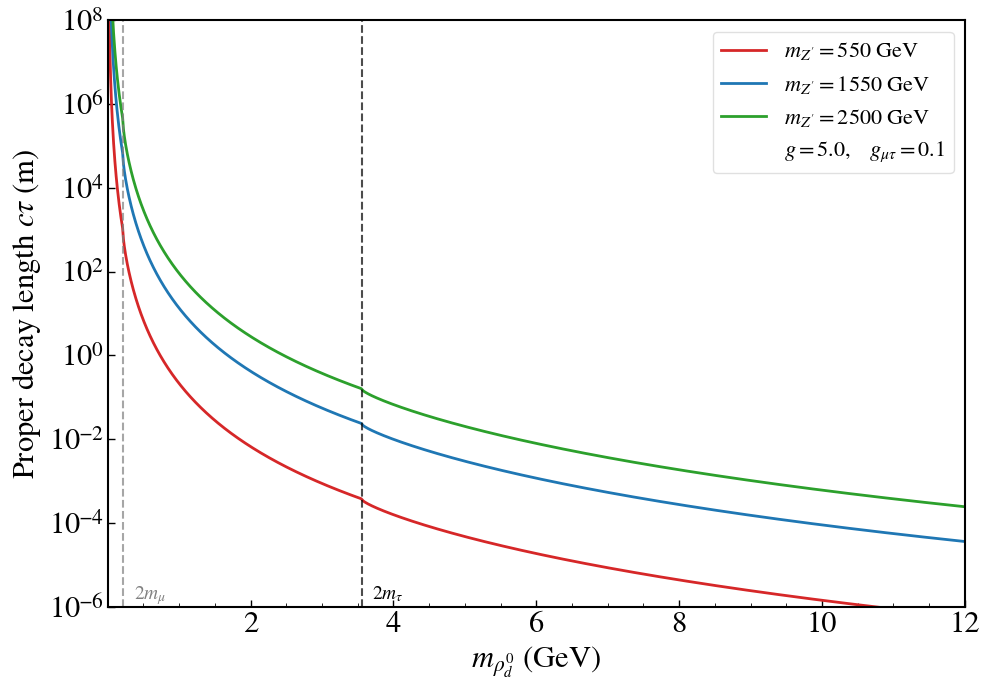}
\caption{Proper decay length $c\tau$ of the $\rho_d^0$ as a function of
$m_{\rho_d^0}$, with $g=5$, $g_{\mu\tau}=0.1$, and $m_{Z'}=550$, $1550$,
and $2500~\text{GeV}$.}
\label{fig:rho0d_ctau}
\end{figure}

For the benchmarks of collider studies, we fix $g=5$ and use
Eqs.~\eqref{eq:Gammarho} and~\eqref{eq:Gammarhonu} to calculate the
$\rho_d^0$ branching fractions and total width $\Gamma_{\rm tot}$.
As discussed in Appendix~\ref{app:meson_eft}, the kinetic-mixing condition
$|\sin\epsilon_{\rho Z'}|=20g_{\mu\tau}/g<1$ restricts our parameter
scan to $g_{\mu\tau}<0.25$. Near the upper end of the scanned coupling range (\(g_{\mu\tau}\to 0.25\)), the \(Z'\) becomes a broad resonance (\(\Gamma_{Z'}/m_{Z'}\to 1\)), and the kinetic mixing between \(\rho_d^0\) and \(Z'\) approaches unity. In this regime, higher order corrections, the momentum dependence of the propagator, and corrections beyond the leading order in the mixing expansion may become sizable. Consequently, the results obtained using the fixed width approximation and the EFT at leading order should be regarded as indicative estimates rather than precise quantitative predictions. The main collider sensitivity boundaries lie in the region of smaller couplings (\(g_{\mu\tau}\lesssim 0.1\)), where these effects are expected to be less significant.
Figure~\ref{fig:rho0d_ctau} shows the proper decay length $c\tau$ as a function of $m_{\rho_d^0}$ for $g_{\mu\tau}=0.1$ and $m_{Z'}=550$, $1550$, and $2500~\mathrm{GeV}$. 
The decay length decreases as $m_{\rho_d^0}$ increases and is longer for larger $m_{Z'}$. 
It also becomes shorter if $g_{\mu\tau}$ increases or $g$ decreases.

\begin{table}[htbp]
\centering
\small
\setlength{\tabcolsep}{6pt}
\renewcommand{\arraystretch}{1.15}
\begin{tabular}{|l|c|}
\hline
Requirement & Adopted value \\
\hline
Track $\sigma_{p_T}/p_T^2$ [$\mathrm{GeV}^{-1}$]
& $4\times10^{-5}$ \\
Photon energy resolution
& $0.2/\sqrt{E/\mathrm{GeV}}$ \\
Neutral hadron energy resolution
& $0.5/\sqrt{E/\mathrm{GeV}}$ \\
Transverse position resolution $\sigma_{x,y}$ [mm]
& $\sqrt{0.03^2+(0.01~\mathrm{GeV}/p_T)^2}$ \\
Longitudinal position resolution $\sigma_z$ [mm]
& $0.1$ \\
\hline
\end{tabular}
\caption{Detector resolution parameters adopted for Gaussian smearing. Energy resolutions are expressed as $\sigma_E/E$.}
\label{tab:gaussian_smearing}
\end{table}

\begin{sidewaysfigure}[p]
    \centering
    \includegraphics[
        width=0.98\textheight,
        height=0.85\textwidth,
        keepaspectratio
    ]{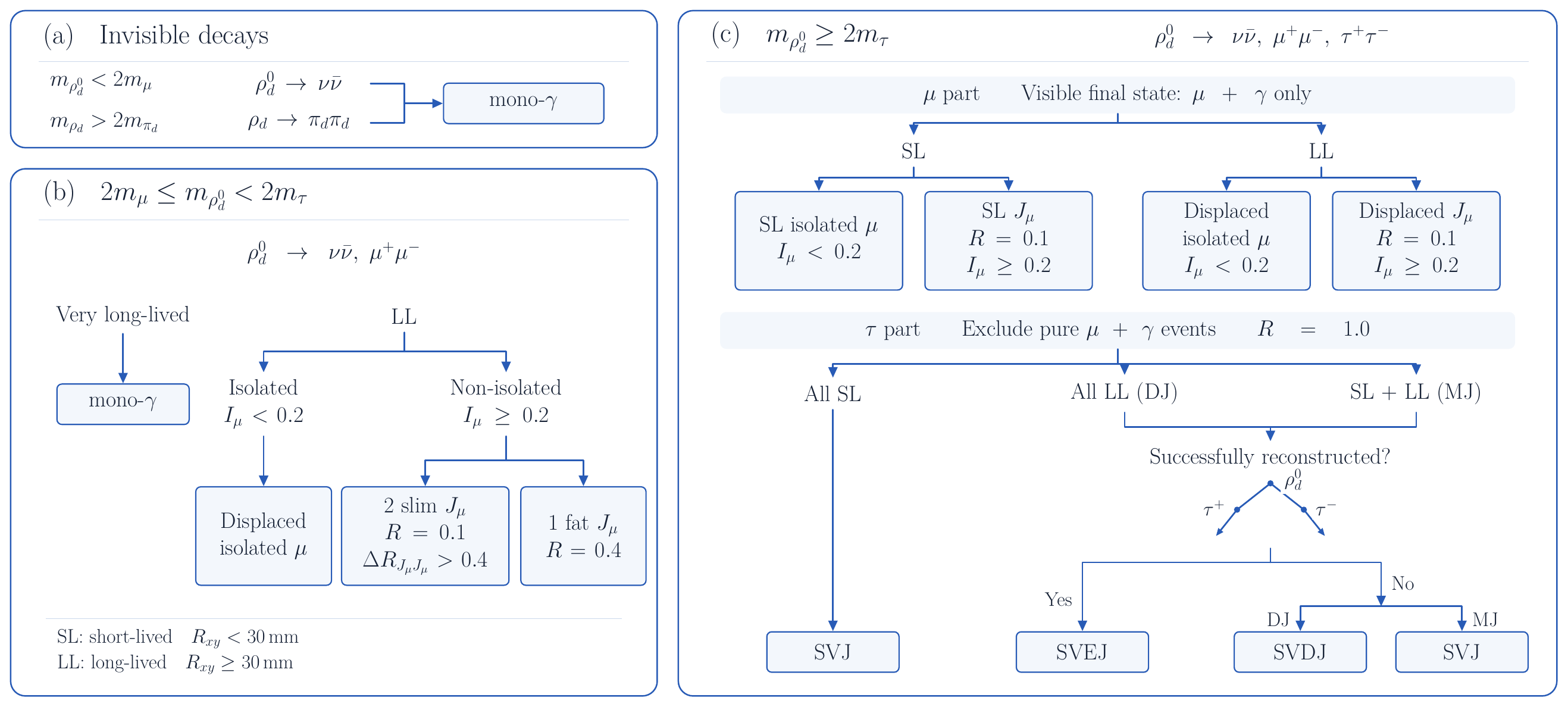}
    \caption{Overview of the classification and analysis workflow across the dark meson mass regions at the muon collider.
    The signal signatures studied in these mass regions are illustrated in Fig.~\ref{fig:muc-signal-topologies}.}
    \label{fig:muc-strategies}
\end{sidewaysfigure}

\begin{figure}[!htbp]
    \centering
    \begin{tabular*}{\linewidth}{@{}c@{\extracolsep{\fill}}c@{}}
        (a) $m_{\rho_d^0}<2m_\mu$,\quad $m_{\rho_d}>2m_{\pi_d}$ & (b) $2m_\mu\leq m_{\rho_d^0}<2m_\tau$ \\[2pt]
        \raisebox{-.5\height}{\includegraphics[width=.485\linewidth]{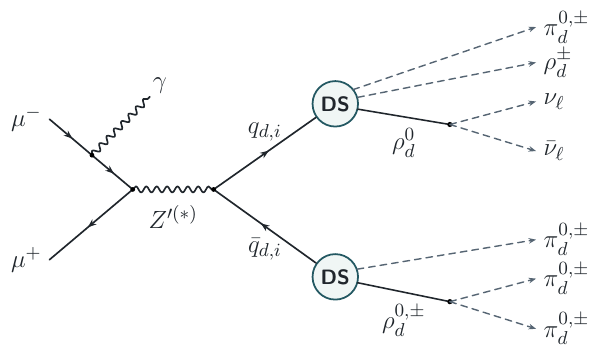}} & \raisebox{-.5\height}{\includegraphics[width=.485\linewidth]{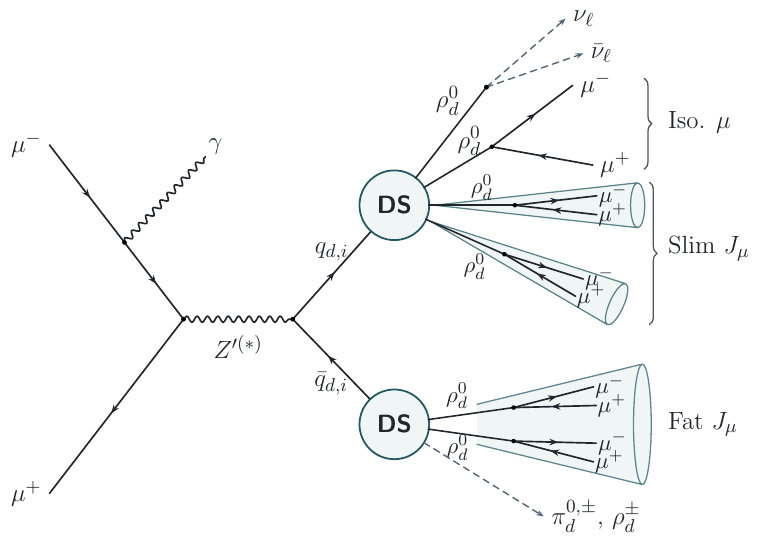}} \\[8pt]
        (c) $m_{\rho_d^0}\geq2m_\tau$, $\mu$ part & (c) $m_{\rho_d^0}\geq2m_\tau$, $\tau$ part \\[2pt]
        \raisebox{-.5\height}{\includegraphics[width=.485\linewidth]{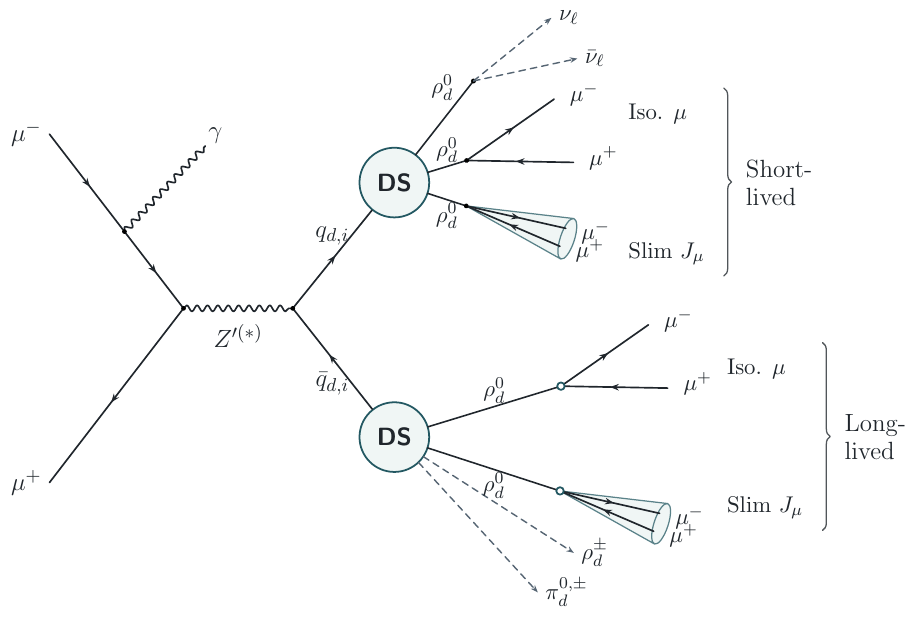}} & \raisebox{-.5\height}{\includegraphics[width=.485\linewidth]{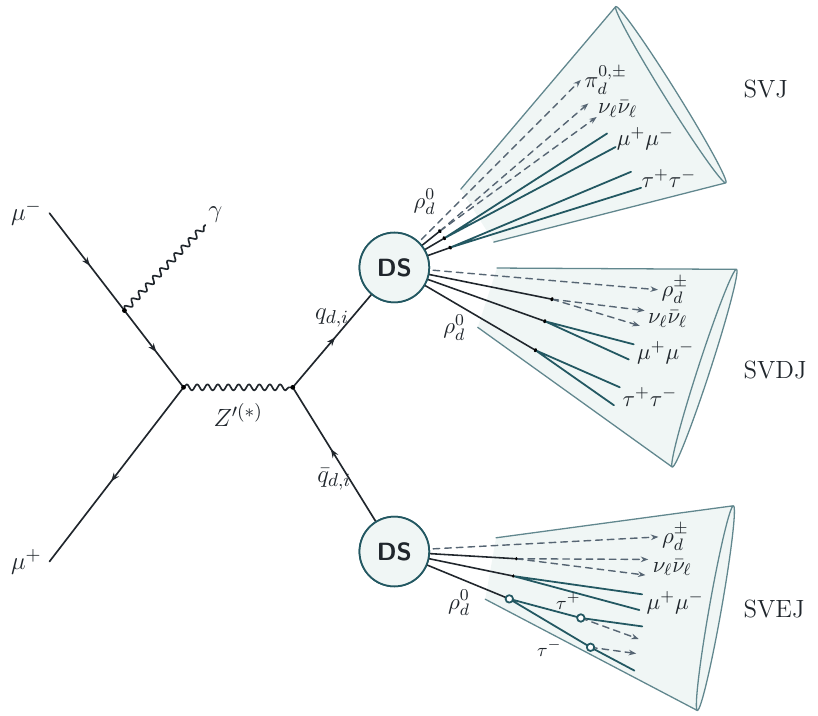}}
    \end{tabular*}
    \caption{Representative dark shower signatures at the muon collider. Each DS denotes a dark shower and its hadronization. These panels illustrate the signal signatures studied in the mass regions of the workflow in Fig.~\ref{fig:muc-strategies}.}
    \label{fig:muc-signal-topologies}
\end{figure} 

\begin{figure}[htbp]
\centering
\includegraphics[width=0.48\textwidth]{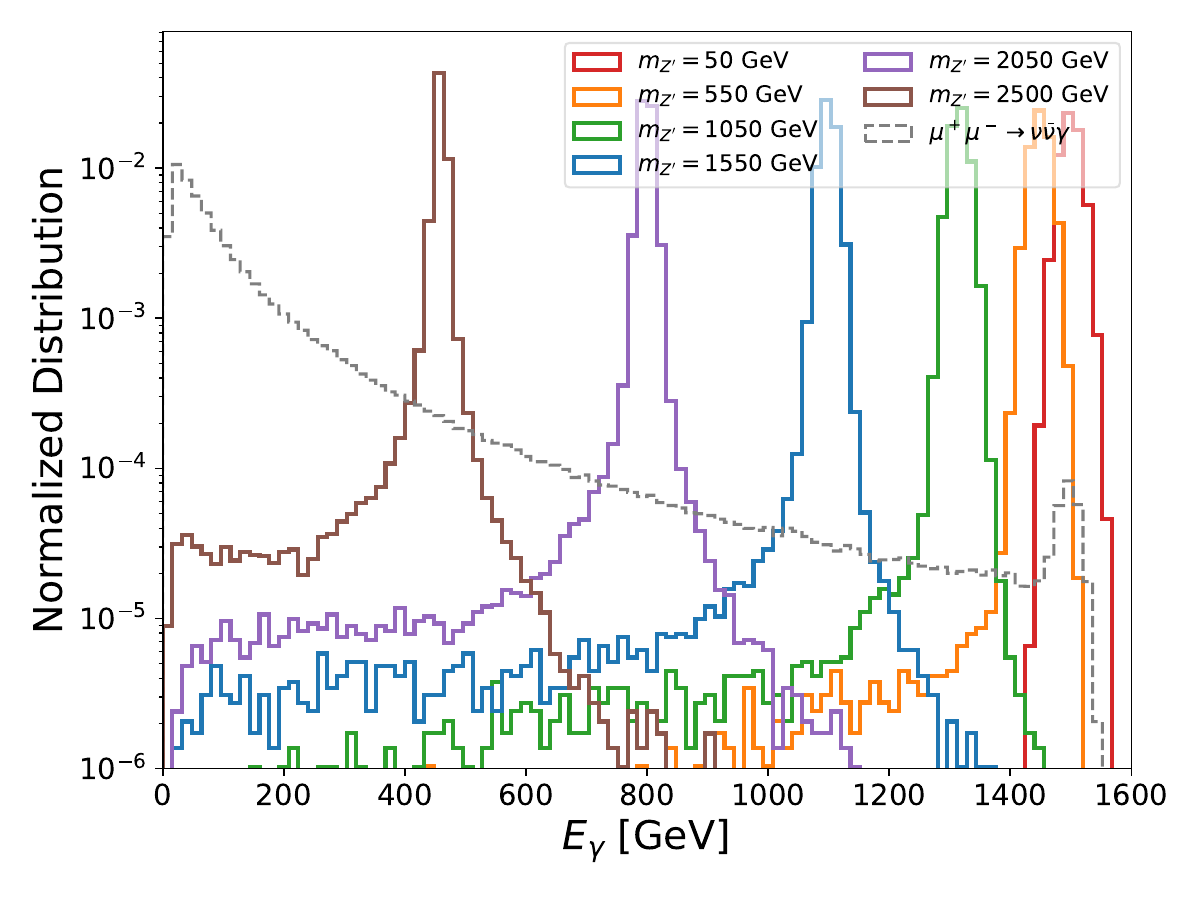}\hfill
\includegraphics[width=0.48\textwidth]{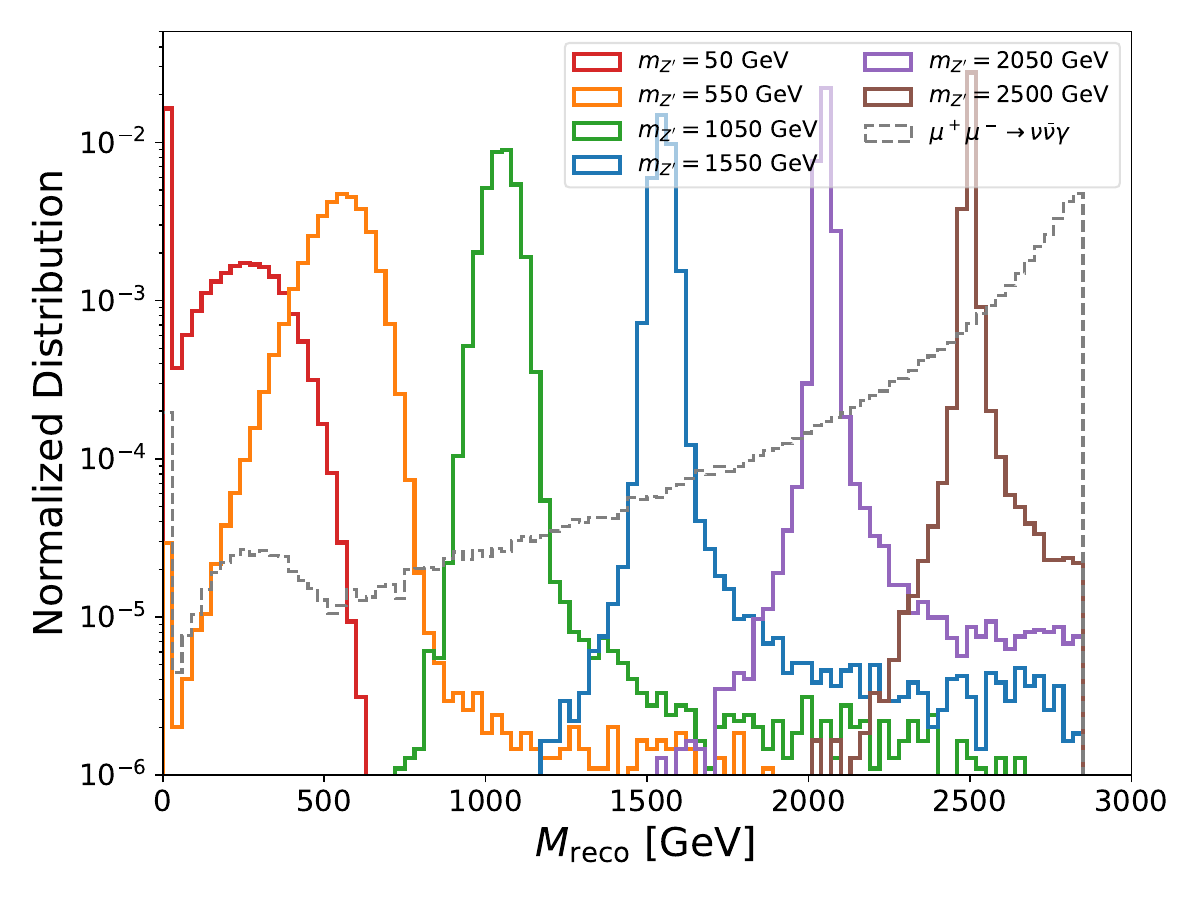}\par\vspace{-0.2cm}
\includegraphics[width=0.48\textwidth]{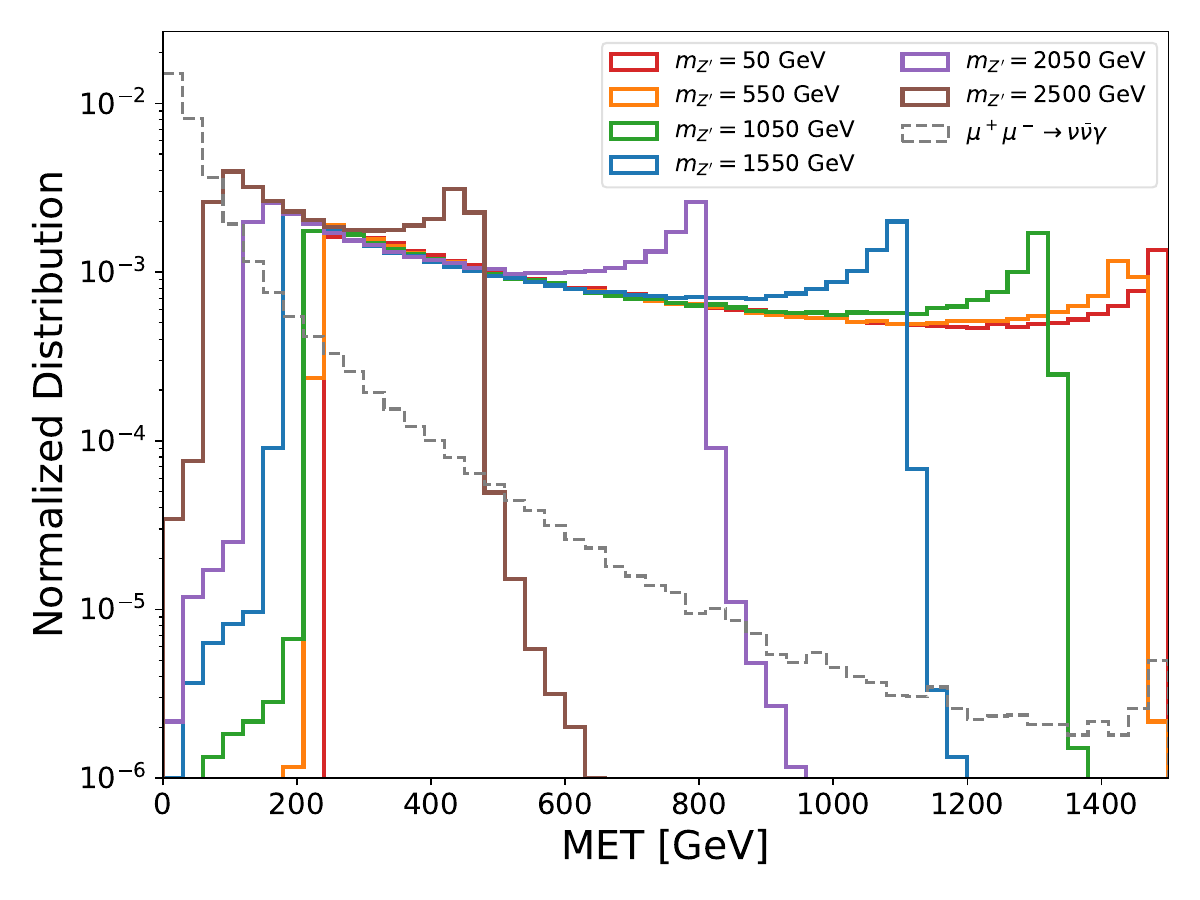}
\caption{Signal and background kinematic distributions for the monophoton channel, including $E_{\gamma}$, $M_{\text{reco}}$, and MET distributions.}
\label{fig:s1_monophoton_kplot}
\end{figure}

In the following, we present our search strategies across different $m_{\rho_d^0}$ regions, with the analysis workflow summarized in Fig.~\ref{fig:muc-strategies} and the schematic signal diagrams shown in Fig.~\ref{fig:muc-signal-topologies}. When $m_{\rho_d^0}<2m_\mu$, the invisible decay
$\rho_d^0\to\nu\bar{\nu}$, with $\nu=\nu_\mu,\nu_\tau$,
leads to a monophoton signature with missing transverse energy
(MET), denoted by $\slashed E_T$ [Fig.~\ref{fig:muc-signal-topologies}(a)].
The dominant background is $\mu^+\mu^-\to\nu\bar{\nu}\gamma$,
with a cross section of $2.98\times10^3~\mathrm{fb}$.
We take $m_{\rho_d^0}=0.2~\mathrm{GeV}$ as BP1 and scan
$50\le m_{Z'}\le2500~\mathrm{GeV}$.
Figure~\ref{fig:s1_monophoton_kplot} compares the signal and background
distributions of $E_\gamma$, the reconstructed $Z'$ mass $M_{\mathrm{reco}}$, and $\slashed{E}_T$.
The background $\slashed{E}_T$ distribution is concentrated at low values,
whereas signals at smaller $m_{Z'}$ have broader distributions extending
to higher values. The background photon energy is concentrated at low
values, while the signal exhibits a peak determined by $m_{Z'}$.
For the small couplings considered here, the photon energy spectrum 
in the narrow-width approximation peaks near~\cite{Liu:2019ogn,Zhang:2020fiu}
\begin{equation}
E_{\mathrm{peak}} \simeq \frac{s - m_{Z'}^2}{2\sqrt{s}},
\end{equation}
where $\sqrt{s}=3~\mathrm{TeV}$. The background reconstructed mass is concentrated at high values,
whereas signals at intermediate and high masses peak near the corresponding
$m_{Z'}$ values.
A lower mediator mass corresponds to a more energetic ISR photon with
a larger absolute energy uncertainty, leading to a broader reconstructed mass
distribution. Events with a negative reconstructed mass squared are assigned
$M_{\mathrm{reco}}=0$, producing a pileup at zero. The reconstructed mass
peaks become narrower as $m_{Z'}$ increases, motivating different selection
windows in different mass ranges.

\begin{figure}[htbp]
\centering
\includegraphics[width=0.48\textwidth]{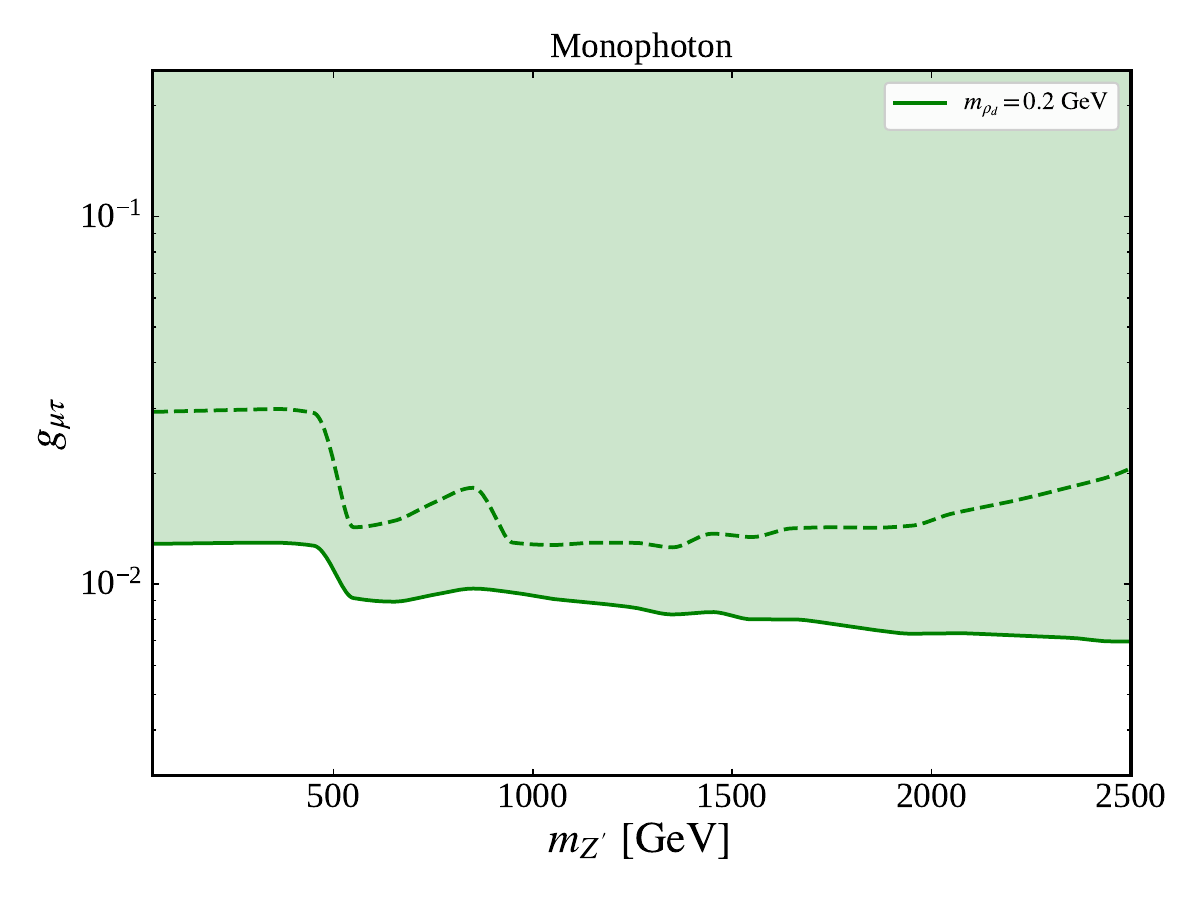}
\caption{Exclusion limits for the monophoton channel at $95\%$ confidence level ($Z=1.96$). The green
shaded region is excluded.
The green dashed line shows the lower limit including a 5\% systematic uncertainty on the SM background yield.}
\label{fig:s1_monophoton_exclusion}
\end{figure}

Based on these kinematic differences, we apply the selection criteria
summarized in Table~\ref{tab:sel_monophoton_cut}.
After the photon and MET requirements, we select on the reconstructed $Z'$ mass and photon energy in the three mediator-mass intervals shown in the table. The cumulative signal and background cut efficiencies are
given in Table~\ref{tab:sig_monophoton}.
For example, at \(m_{Z'}=550~\mathrm{GeV}\), the final signal and background efficiencies are \(0.723\) and \(6.40\times10^{-4}\), respectively. 
The background efficiency is approximately three orders of magnitude lower than the signal efficiency, indicating that the background is effectively suppressed. Figure~\ref{fig:s1_monophoton_exclusion} shows the exclusion limits obtained
with $Z=1.96$ ($95\%$ confidence level), where the significance is defined as~\cite{Arhrib:2019ywg}
\begin{equation}
Z(N_s,N_b)=\sqrt{2\left[(N_s+N_b)\ln\left(1+\frac{N_s}{N_b}\right)-N_s\right]}.
\label{eq:significance}
\end{equation}
Here $N_s$ and $N_b$ are the expected signal and background yields, with $N_b=\mathcal L\sum_i\sigma_{b,i}\epsilon_{b,i}$, where $\sigma_{b,i}$ and $\epsilon_{b,i}$ are the cross section and final selection efficiency of background process $i$. The green shaded region is excluded.
With a 5\% systematic uncertainty on the SM background ($\sigma_b=0.05N_b$), the significance $Z$ is given by~\cite{Arhrib:2019ywg}
\begin{equation}
Z=\sqrt{2\left[(N_s+N_b)\ln\!\left[\frac{(N_s+N_b)(N_b+\sigma_b^2)}{N_b^2+(N_s+N_b)\sigma_b^2}\right]-\frac{N_b^2}{\sigma_b^2}\ln\!\left[1+\frac{\sigma_b^2 N_s}{N_b(N_b+\sigma_b^2)}\right]\right]}.
\label{eq:significance-systematics}
\end{equation}

At larger $m_{Z'}$, the increase in the signal cross section improves the
sensitivity despite the increasing background efficiency for
$m_{Z'}>900~\mathrm{GeV}$.
The changes in the curve shape around $m_{Z'}=500$ and $900~\mathrm{GeV}$ coincide
with changes in the selection windows, which affect both signal retention
and background acceptance and hence the local coupling sensitivity.
Toward the upper end of the $500$--$900~\mathrm{GeV}$ interval, the signal
efficiency increases more slowly, while the selected background yield
continues to grow. To reach $Z=1.96$, a slightly larger coupling is required
to enhance the signal cross section, leading to a modest increase in the
lower coupling boundary of the excluded region. At large $g_{\mu\tau}$, the narrow-width approximation breaks down
and the signal selection efficiency decreases, but the larger production cross section
can still yield $Z>1.96$.
Above $m_{Z'}\sim1500~\mathrm{GeV}$, the background selection efficiency rises rapidly from $8.68\times10^{-4}$ at $1550~\mathrm{GeV}$ to $1.01\times10^{-2}$ at $2500~\mathrm{GeV}$, causing $N_b$ to grow rapidly. In the $\sigma_b=0$ case, the growth of the signal cross section outweighs the $\sqrt{N_b}$ growth, so the lower limit keeps decreasing. With the $5\%$ systematic uncertainty, by contrast, the linear growth with $N_b$ outpaces the growth of the signal cross section, causing the lower coupling limit to rise.

\begin{table}[htbp]
\centering
\small
\setlength{\tabcolsep}{8pt}
\renewcommand{\arraystretch}{1.1}
\begin{tabular}{|l|l|l|}
\hline
Cut & $m_{Z'}$ range [GeV] & Requirement \\
\hline
\multirow{2}{*}{Cut-1}
& \multirow{2}{*}{$50\le m_{Z'}\le2500$}
& $N_\gamma\ge1,\quad E_\gamma>150~\mathrm{GeV},$ \\
& & $|\eta_\gamma|<2.5,\quad \slashed{E}_T\ge40~\mathrm{GeV}$ \\
\hline
\multirow{3}{*}{Cut-2}
& $50\le m_{Z'}<500$ & $M_{\mathrm{reco}}\le800~\mathrm{GeV}$ \\
& $500\le m_{Z'}\le900$ & $|M_{\mathrm{reco}}-m_{Z'}|<0.20\,m_{Z'}$ \\
& $900<m_{Z'}\le2500$ & $|M_{\mathrm{reco}}-m_{Z'}|<0.10\,m_{Z'}$ \\
\hline
\multirow{3}{*}{Cut-3}
& $50\le m_{Z'}<500$ & $|E_\gamma-E_{\mathrm{peak}}|<50~\mathrm{GeV}$ \\
& $500\le m_{Z'}\le900$ & $|E_\gamma-E_{\mathrm{peak}}|<0.05\,m_{Z'}$ \\
& $900<m_{Z'}\le2500$ & $|E_\gamma-E_{\mathrm{peak}}|<0.01\,m_{Z'}$ \\
\hline
\end{tabular}
\caption{Event selection criteria for the monophoton channel, for $m_{\rho_d^0}<2m_\mu$.}
\label{tab:sel_monophoton_cut}
\end{table}

In the mass range $2m_\mu \le m_{\rho_d^0} < 2m_\tau$,
$\rho_d^0$ exhibits semi-visible decays through the channels
$\rho_d^0\to\nu\bar{\nu}$ and $\rho_d^0\to\mu^+\mu^-$. The visible decays give the muon signatures in Fig.~\ref{fig:muc-signal-topologies}(b).
We choose $m_{\rho_d^0}=1~\mathrm{GeV}$ and $3~\mathrm{GeV}$
as the two benchmark points in this mass range, denoted by BP2 and BP3,
respectively. We search for the displaced muon signal when the long-lived particle (LLP) $\rho_d^0$ decays inside the detector and use the monophoton search strategy when it predominantly decays outside.

For the displaced muon signal, we classify muons into two categories
based on isolation criteria, quantified by the isolation variable~\cite{deFavereau:2013fsa}
\begin{equation}
I(P)=
\frac{
\sum\limits_{i\neq P}^{\Delta R<0.1,\; p_T(i)>0.5~\text{GeV}}
p_T(i)
}
{p_T(P)},
\label{eq:isolation}
\end{equation}
where $I(P)$ is the ratio of the scalar $p_T$ sum of other visible
final state particles\footnote{The visible final state particles used in the analysis must satisfy $E\ge0.5~\mathrm{GeV}$ for electrons, muons, and photons, $E\ge1~\mathrm{GeV}$ for hadrons, and $|\eta|<2.5$.}
in the isolation cone to the $p_T$ of the
candidate muon $P$.
Muons with $I<0.2$~\cite{Haghighat:2021djz} are classified as isolated, whereas those with
$I\ge0.2$ are classified as non-isolated. Highly collimated non-isolated muons can form a special
type of lepton jet, referred to as a muon jet ($J_\mu$)~\cite{Chang:2016lfq,Lu:2023ryd}.
We cluster non-isolated muons using the anti-$k_t$
algorithm~\cite{Cacciari:2008gp}, as implemented in
FASTJET~\cite{Cacciari:2011ma}, with $R=0.1$ to form slim muon
jets ($2\mu$-jets). Since two slim muon jets can be very close
to each other, especially for small $m_{Z'}$, we also perform
a fat muon jet ($4\mu$-jet) analysis with a larger cone size
of $R=0.4$. 

Figure~\ref{fig:nc_3_s2_kplot} shows the kinematic distributions relevant
to the displaced muon channel. The upper left panel shows the muon
isolation variable $I$.
The upper right and lower left panels show the angular separation
between the leading photon and the isolated muons
($\Delta R(\gamma,\mu^\pm)$) and between the leading photon and the
muon jets ($\Delta R(\gamma,J_\mu)$), respectively.
The muons and muon jets are approximately back to back with the
leading photon.
The lower right panel shows the angular separation between the two
leading slim muon jets. These jets tend to be closer to each other
for a lighter $Z'$, as illustrated by the smaller angular separation
at $m_{Z'}=550~\mathrm{GeV}$ compared with $1550~\mathrm{GeV}$.
Some closely spaced slim muon jets may fail the $\Delta R>0.4$
requirement. This motivates the complementary fat muon jet analysis
with $R=0.4$.
The bottom three panels show the reconstructed LLP decay vertex
distributions for $c\tau=50$~mm: the transverse decay length $R_{xy}$,
the absolute longitudinal decay length $|R_z|$, and
$\theta_{\text{lab}}$, defined as the angle between the position vector of the
decay vertex and the beam axis.

\begin{figure}[htbp]
\centering
\includegraphics[width=0.48\textwidth]{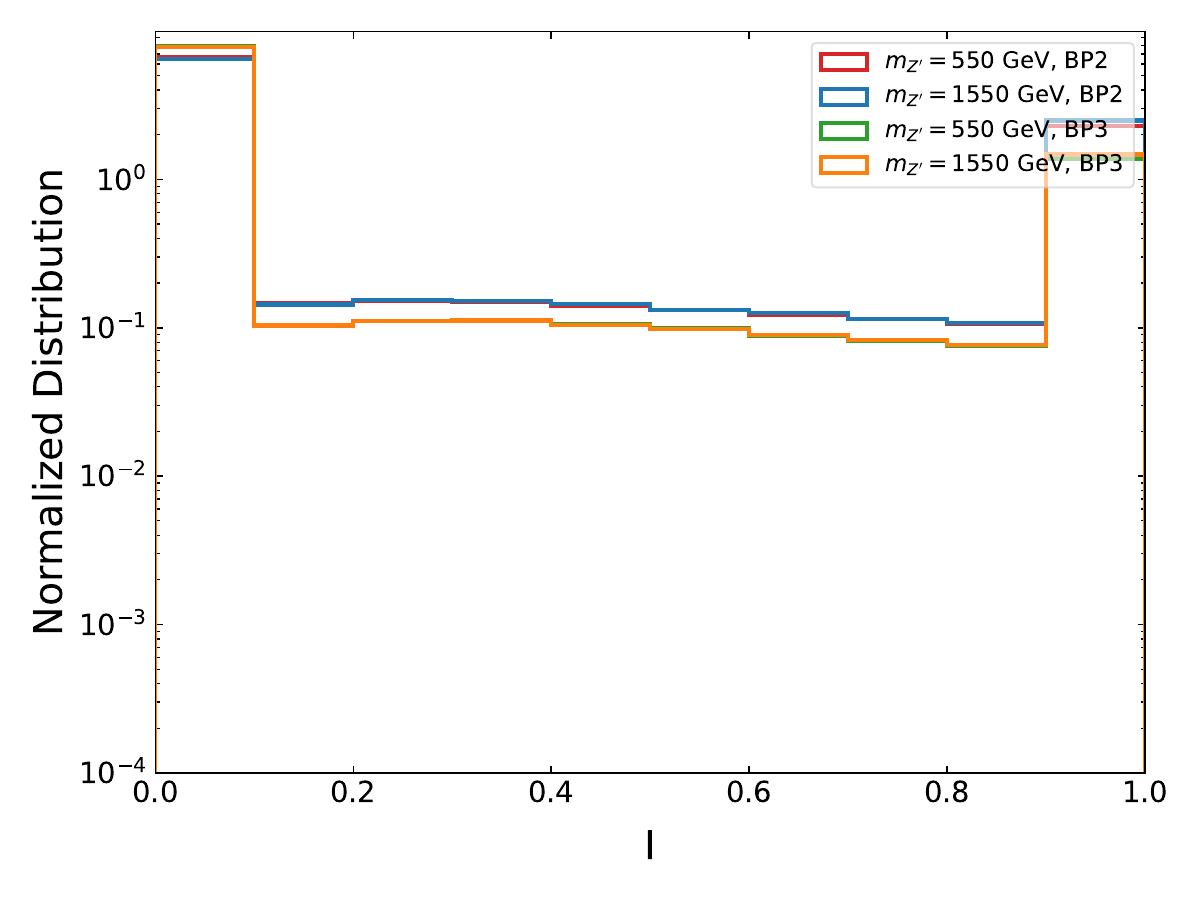}\hfill
\includegraphics[width=0.48\textwidth]{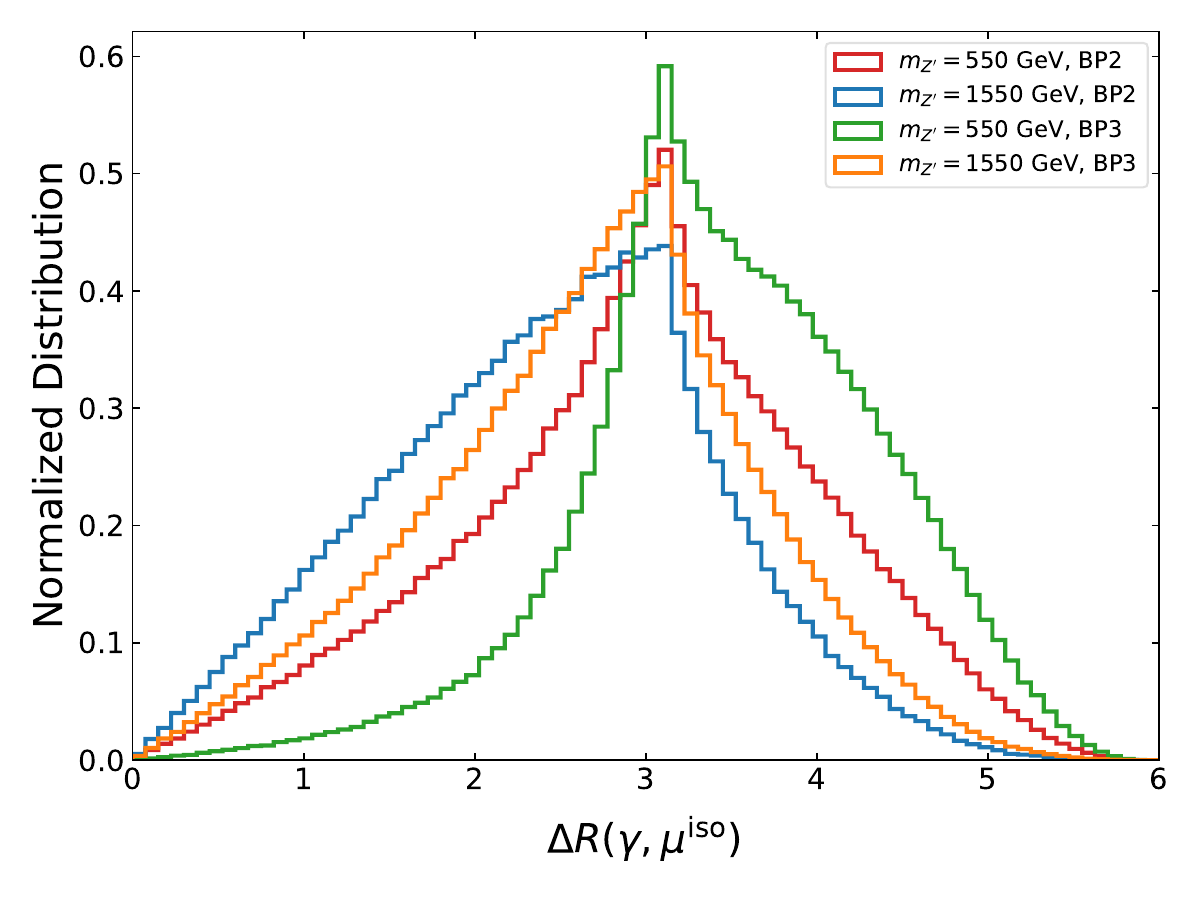}\par\vspace{-0.2cm}
\includegraphics[width=0.48\textwidth]{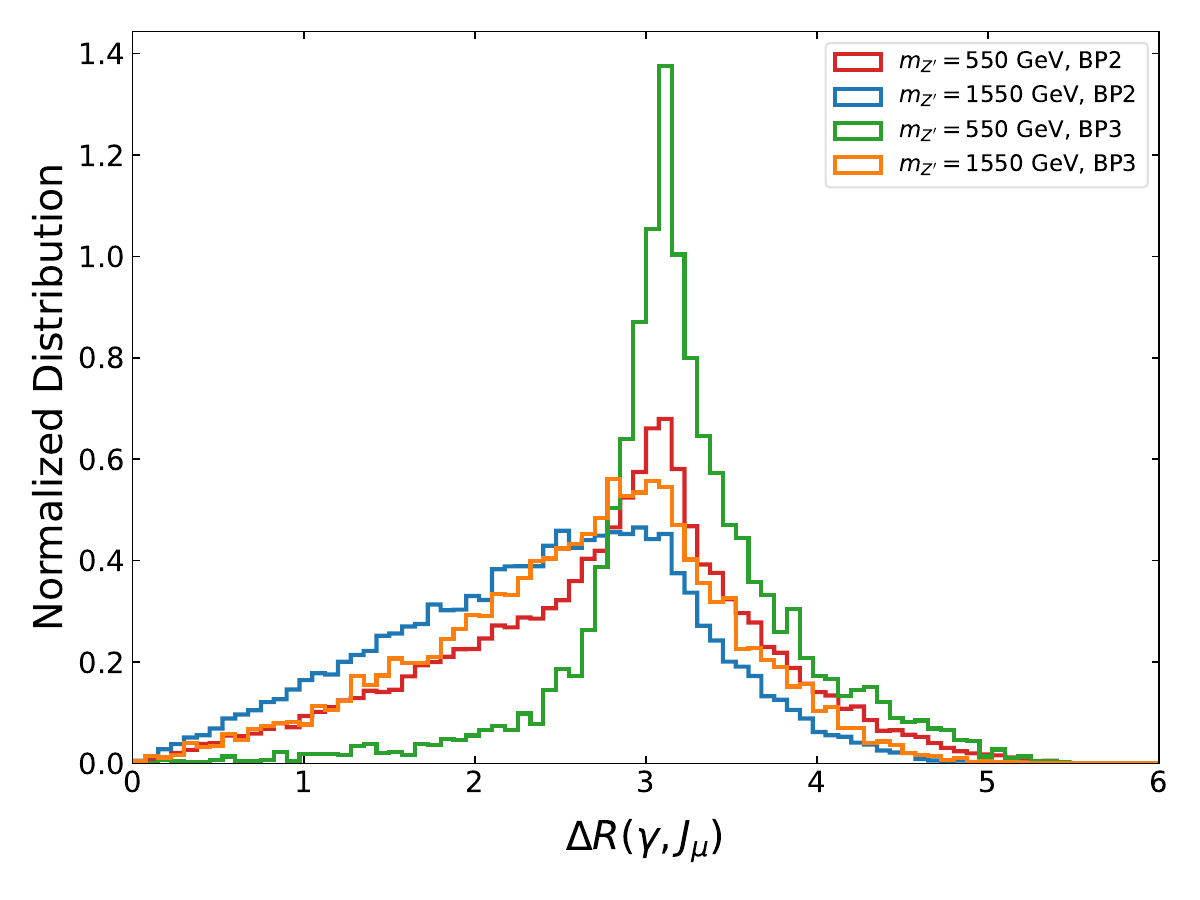}\hfill
\includegraphics[width=0.48\textwidth]{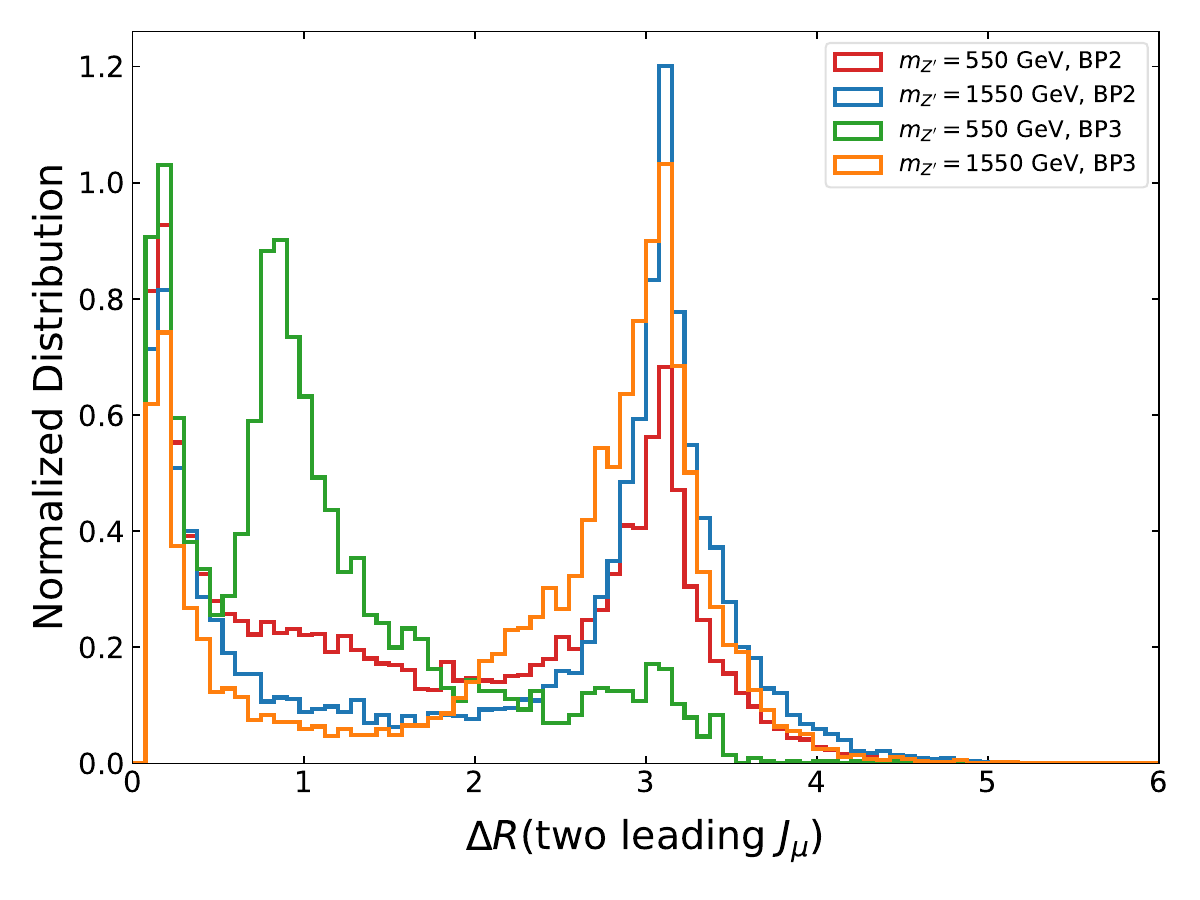}
\caption{Kinematic distributions for the displaced muon channel ($c\tau=50$~mm) with BP2 ($m_{\rho_d^0}=1$~GeV) and BP3 ($m_{\rho_d^0}=3$~GeV). Upper left: muon isolation variable $I$; upper right: $\Delta R$ between the leading photon and the isolated muon; lower left: $\Delta R$ between the leading photon and the muon jet; lower right: $\Delta R$ between the two leading muon jets.}
\label{fig:nc_3_s2_kplot}
\end{figure}
\begin{figure}[htbp]
\ContinuedFloat
\centering
\includegraphics[width=0.48\textwidth]{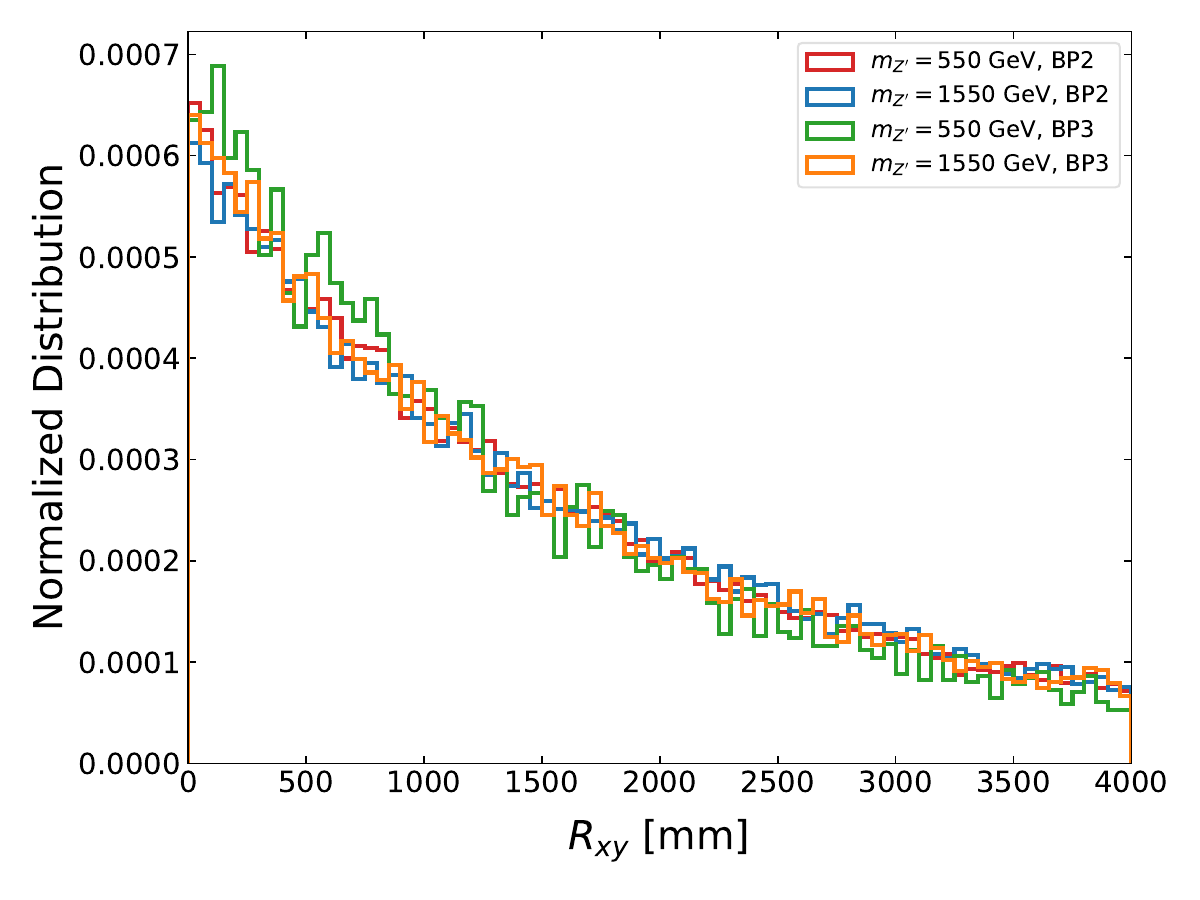}\hfill
\includegraphics[width=0.48\textwidth]{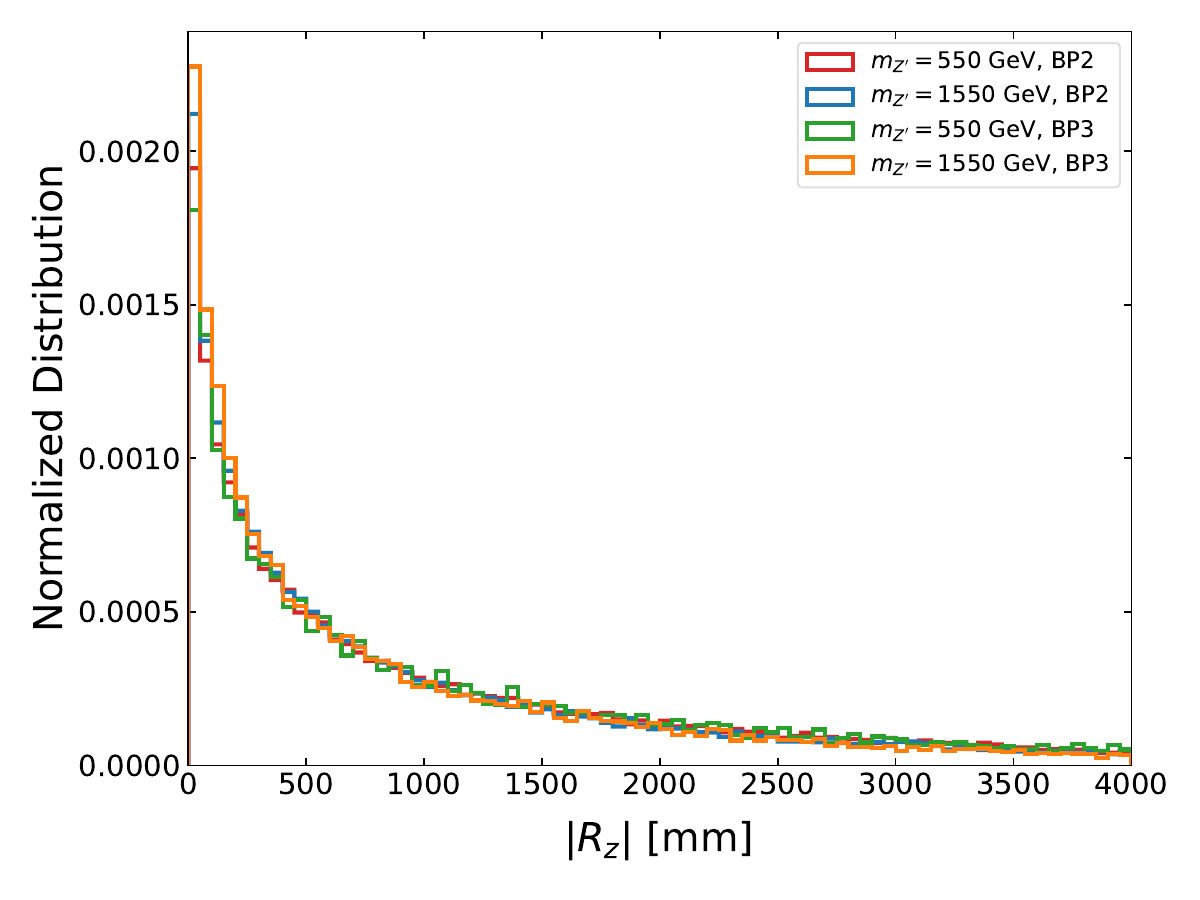}\par\vspace{-0.2cm}
\includegraphics[width=0.48\textwidth]{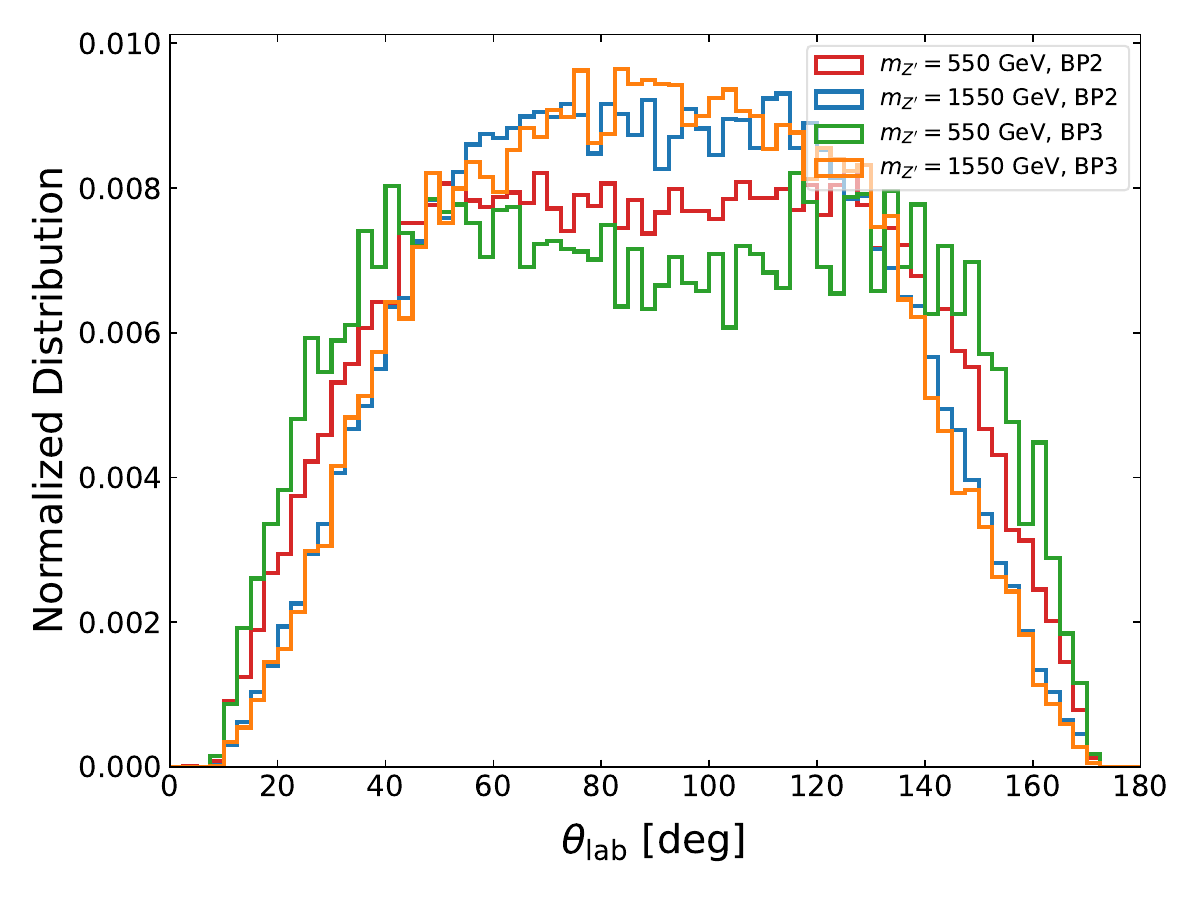}
\caption{(Continued) Kinematic distributions for the displaced muon channel. Transverse decay length $R_{xy}$ (top left), absolute longitudinal decay length $|R_z|$ (top right), and $\theta_{\mathrm{lab}}$ (bottom) of the reconstructed LLP.}
\end{figure}

Based on these kinematic distributions, we consider three muon analyses. Muons used in the reconstruction must satisfy
$E_\mu\ge2.5~\mathrm{GeV}$ and $|\eta_\mu|<2.5$.
In the isolated displaced muon analysis, each LLP is reconstructed from
an oppositely charged pair of isolated muons, and at least two LLPs must
be reconstructed per event. The slim muon jet analysis requires at least
two muon jets, each containing at least one reconstructed LLP, with
$\Delta R(J_{\mu,1},J_{\mu,2})>0.4$ between the two leading selected jets.
The fat muon jet analysis requires at least one muon jet containing at
least two reconstructed LLPs. Both muon jet analyses require
$p_T(J_\mu)>20~\mathrm{GeV}$.
All three analyses share the same LLP vertex criteria.
The three-dimensional distance $\Delta r$ between the production
positions of a $\mu^+\mu^-$ pair must satisfy
$\Delta r\le0.3~\mathrm{mm}$.
The average of the two positions defines our estimated vertex position, whereas experimental analyses typically require vertex fitting based on tracks.
Each vertex must satisfy $30\le R_{xy}\le6450~\mathrm{mm}$,
$|R_z|\le5638~\mathrm{mm}$, and
$10^\circ\le\theta_{\mathrm{lab}}\le170^\circ$~\cite{InternationalMuonCollider:2025sys}.
We require the high energy ISR photon to be separated from the selected
isolated muons or muon jets by $\Delta R(\gamma,X)>0.4$, with
$X=\mu^\pm$ or $J_\mu$.
The event selection criteria are summarized in
Table~\ref{tab:nc_3_muon_part_selection_disp}. 

\begin{table}[htbp]
\centering
\small
\setlength{\tabcolsep}{6pt}
\renewcommand{\arraystretch}{1.05}
\begin{tabular}{|c|ccc|}
\hline
Cut & Isolated muon & Slim muon jet & Fat muon jet \\
\hline
\multirow{2}{*}{Cut-1}
& \multicolumn{3}{c|}{$N_\gamma\ge1,\quad E_\gamma>150~\mathrm{GeV},
\quad |\eta_\gamma|<2.5$} \\
& \multicolumn{3}{c|}{$\slashed{E}_T\ge40~\mathrm{GeV}$} \\
\hline
\multirow{3}{*}{Cut-2}
& \multicolumn{3}{c|}{$E_\mu\ge2.5~\mathrm{GeV},
\quad |\eta_\mu|<2.5$} \\
& $I<0.2$ & \multicolumn{2}{c|}{$I\ge0.2$} \\
& --- & \multicolumn{2}{c|}{$p_T(J_\mu)>20~\mathrm{GeV}$} \\
\hline
\multirow{5}{*}{Cut-3}
& \multicolumn{3}{c|}{$\Delta r\le0.3~\mathrm{mm}$} \\
& \multicolumn{3}{c|}{$30\le R_{xy}\le6450~\mathrm{mm},
\quad |R_z|\le5638~\mathrm{mm}$} \\
& \multicolumn{3}{c|}{$10^\circ\le\theta_{\mathrm{lab}}\le170^\circ$} \\
\cline{2-4}
& $\ge2$ reconstructed LLPs
& $\ge2$ jets, each with
& $\ge1$ jet with \\
& per event
& $\ge1$ reconstructed LLP
& $\ge2$ reconstructed LLPs \\
\hline
\multirow{2}{*}{Cut-4}
& \multicolumn{3}{c|}{$\Delta R(\gamma,X)>0.4,
\quad X=\mu^\pm\ \text{or}\ J_\mu$} \\
& --- & $\Delta R(J_{\mu,1},J_{\mu,2})>0.4$ & --- \\
\hline
\end{tabular}
\caption{Event selection criteria for the displaced muon analyses with
$2m_\mu\le m_{\rho_d^0}<2m_\tau$.}
\label{tab:nc_3_muon_part_selection_disp}
\end{table}

The dominant background to the displaced muon signal is
$\mu^+\mu^-\to b\bar{b}\gamma$, with a cross section of
$\sigma\simeq 8.3~\mathrm{fb}$. Since the signal final states contain
only photons and muons, we apply a QCD jet veto to suppress the
background. Specifically, we use the jets reconstructed by Delphes
after detector simulation using the Cambridge/Aachen (C/A)
algorithm~\cite{Dokshitzer:1997in,Wobisch:1998wt} with $R=0.5$. We consider jets satisfying
$p_{T,j}\geq 20~\mathrm{GeV}$, $|\eta_j|<2.5$, and
$\Delta R(j,\gamma_{\mathrm{ISR}})>0.5$. For each such jet, we require
a nonzero HCAL energy deposition, $E_{\mathrm{had}}>0$, and a hadronic
energy fraction
$f_{\mathrm{had}}=E_{\mathrm{had}}/(E_{\mathrm{had}}+E_{\mathrm{em}})
>10^{-3}$, where $E_{\mathrm{em}}$ denotes the ECAL energy deposition.
Events containing at least one jet satisfying all these criteria are
vetoed. After this veto and the subsequent selection cuts, the remaining
$b\bar{b}\gamma$ background is not expected to mimic the displaced muon
signal. Other possible background processes, including those related to
the detector geometry, may not have been fully considered and are not
included in this analysis. We therefore adopt an optimistic
background-free assumption for the displaced muon searches and set the
exclusion limits by requiring $N_s=3$ signal events at $95\%$ confidence
level. For very long-lived $\rho_d^0$, we instead adopt the monophoton
analysis described for $m_{\rho_d^0}<2m_\mu$, provided that the
efficiency for detecting at least two observable isolated muons does
not exceed $10^{-4}$. This requirement represents an optimistic
estimate of the absence of observable muons. Imposing a more stringent
requirement or adopting a more refined dedicated muon-jet definition
would lower the upper boundary of the monophoton region.

\begin{figure}[htbp]
\centering
\includegraphics[width=0.48\textwidth]{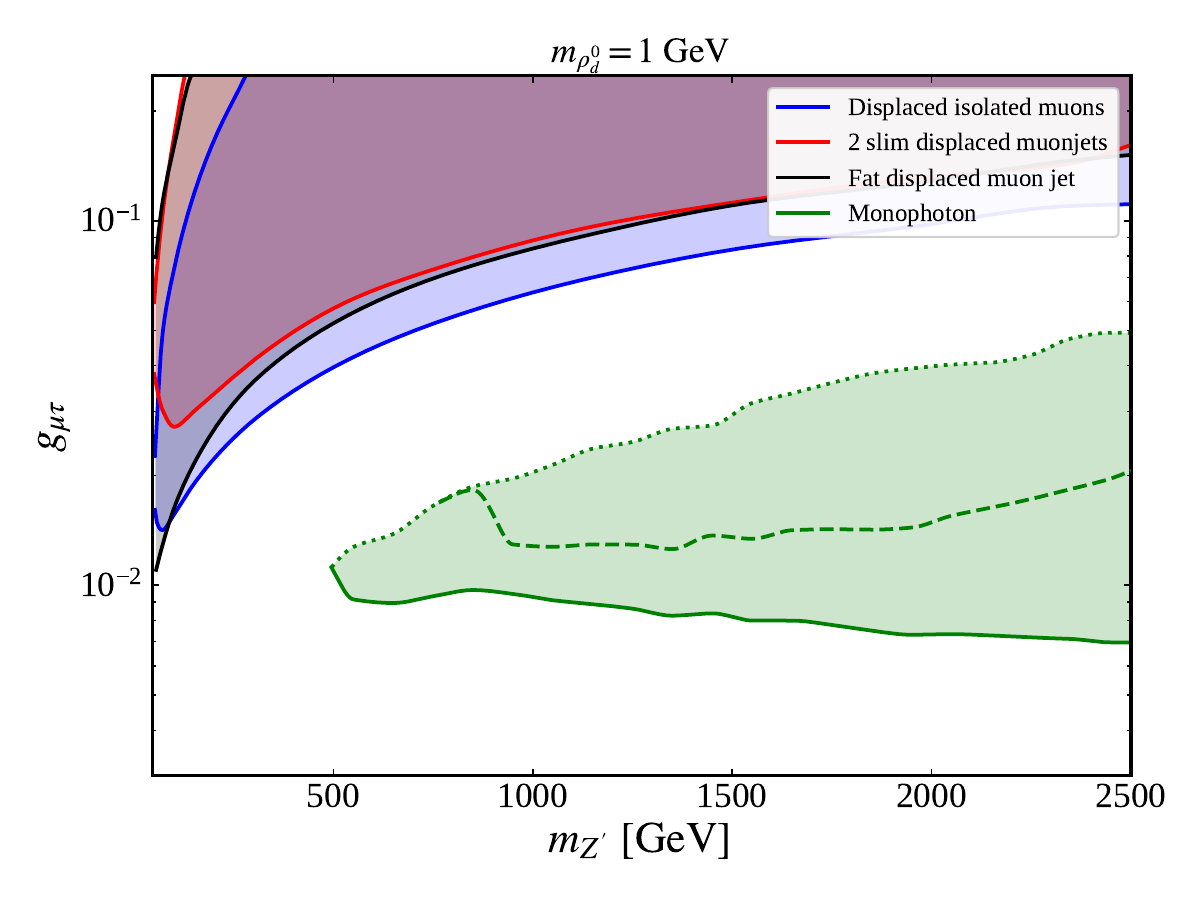}\hfill
\includegraphics[width=0.48\textwidth]{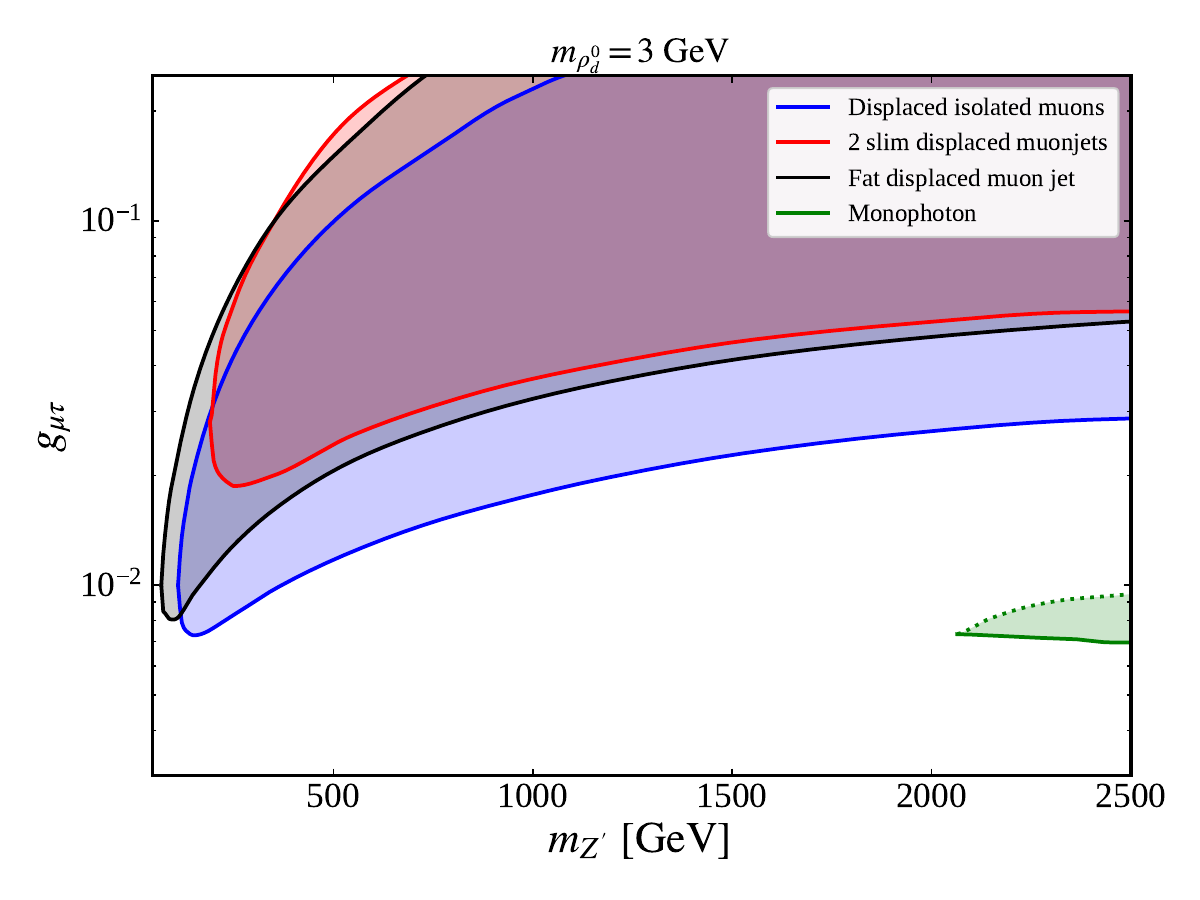}
\caption{Exclusion limits for BP2 ($m_{\rho_d^0}=1$~GeV, left) and BP3 ($m_{\rho_d^0}=3$~GeV, right) for all four signal types.
The green dashed line shows the monophoton lower limit including a 5\% systematic uncertainty on the SM background yield. For BP3, this line lies above the monophoton upper boundary, so the 5\% uncertainty leaves no monophoton exclusion region. The green dotted lines mark the monophoton upper boundaries.}
\label{fig:nc_3_exclusion}
\end{figure}

Figure~\ref{fig:nc_3_exclusion} shows the exclusion limits for the four
signal types at the two BPs.
The three displaced muon analyses in BP2 together cover $50\le m_{Z'}\le2500~\mathrm{GeV}$ nearly continuously,
while the monophoton analysis covers $m_{Z'}=500$ to $2500~\mathrm{GeV}$. At a given $m_{Z'}$ in the common mass range,
the displaced muon analyses probe larger $g_{\mu\tau}$, while the monophoton search
probes smaller $g_{\mu\tau}$, for which the longer-lived $\rho_d^0$ mesons are
more likely to escape the detector.
BP3, by comparison, has a narrower mass coverage.
The displaced isolated, slim muon jet, and fat muon jet analyses
have sensitivity extending down to $m_{Z'}\simeq110$, $200$, and
$70~\mathrm{GeV}$, respectively.
The monophoton analysis is sensitive only to the region at higher masses,
approximately $2000\lesssim m_{Z'}\le2500~\mathrm{GeV}$,
within the scanned range.
The weaker monophoton sensitivity in BP3 follows from the much shorter
$\rho_d^0$ lifetime at $3~\mathrm{GeV}$ than at $1~\mathrm{GeV}$, which
reduces the probability of decay outside the detector.
Note that changing $m_{\rho_d^0}$ among $0.2$, $1$, and $3~\mathrm{GeV}$ does not affect the lower boundary of the monophoton exclusion region.
In general, the exclusion range increases with $m_{Z'}$, with BP2 reaching
higher $g_{\mu\tau}$ values because the lighter dark meson is more abundant
and has a longer lifetime.
The fat muon jet analysis provides complementary sensitivity
at low $m_{Z'}$, covering parameter regions beyond the reach of the
slim muon jet analysis. The small angular separation between
slim jets reduces the signal efficiency through the
$\Delta R(J_{\mu,1},J_{\mu,2})>0.4$ requirement.
The isolated channel covers lower $g_{\mu\tau}$ values, while the
non-isolated channel extends to higher values: the stronger boost of
the parent $\rho_d^0$ mesons produces larger flight distances, allowing
sensitivity to higher couplings. 

In the mass range $m_{\rho_d^0}\ge2m_\tau$, $\rho_d^0$ can decay through
$\rho_d^0\to\nu_\ell\bar\nu_\ell$ ($\ell=\mu,\tau$), $\rho_d^0\to\mu^+\mu^-$, and
$\rho_d^0\to\tau^+\tau^-$, with representative jet signatures from the subsequent tau decays shown in Fig.~\ref{fig:muc-signal-topologies}(c). We choose $m_{\rho_d^0}=5~\mathrm{GeV}$ and
$10~\mathrm{GeV}$ as the two benchmark points in this mass range,
denoted by BP4 and BP5, respectively. Since heavier dark mesons have
shorter lifetimes, we consider both short-lived and long-lived
$\rho_d^0$ scenarios in this mass range.
We analyze final states with muons as the only visible dark meson decay products separately from those with jets from $\tau$ decays.

In the muon part, we first consider displaced muon signals from
long-lived $\rho_d^0$. Using the isolation definition in
Eq.~\eqref{eq:isolation}, we classify muons as isolated or non-isolated
and perform the isolated displaced muon and slim muon jet analyses.
Both analyses retain the photon and MET preselection, basic muon selection criteria, and displaced vertex
requirements used in the second mass range. For the backgrounds of the muon-part signatures, we apply the QCD jet veto after the photon and MET preselection and before the remaining muon selections. Since requiring two
reconstructed LLPs leads to low signal efficiencies for BP4 and BP5, we relax the
requirement to at least one reconstructed LLP per event. To compensate
for the resulting reduction in background rejection, we impose mass
windows on the isolated muon pair and the slim muon jet, and apply
additional kinematic selections in the slim muon jet analysis. 

\begin{figure}[htbp]
\centering
\includegraphics[width=0.48\textwidth]{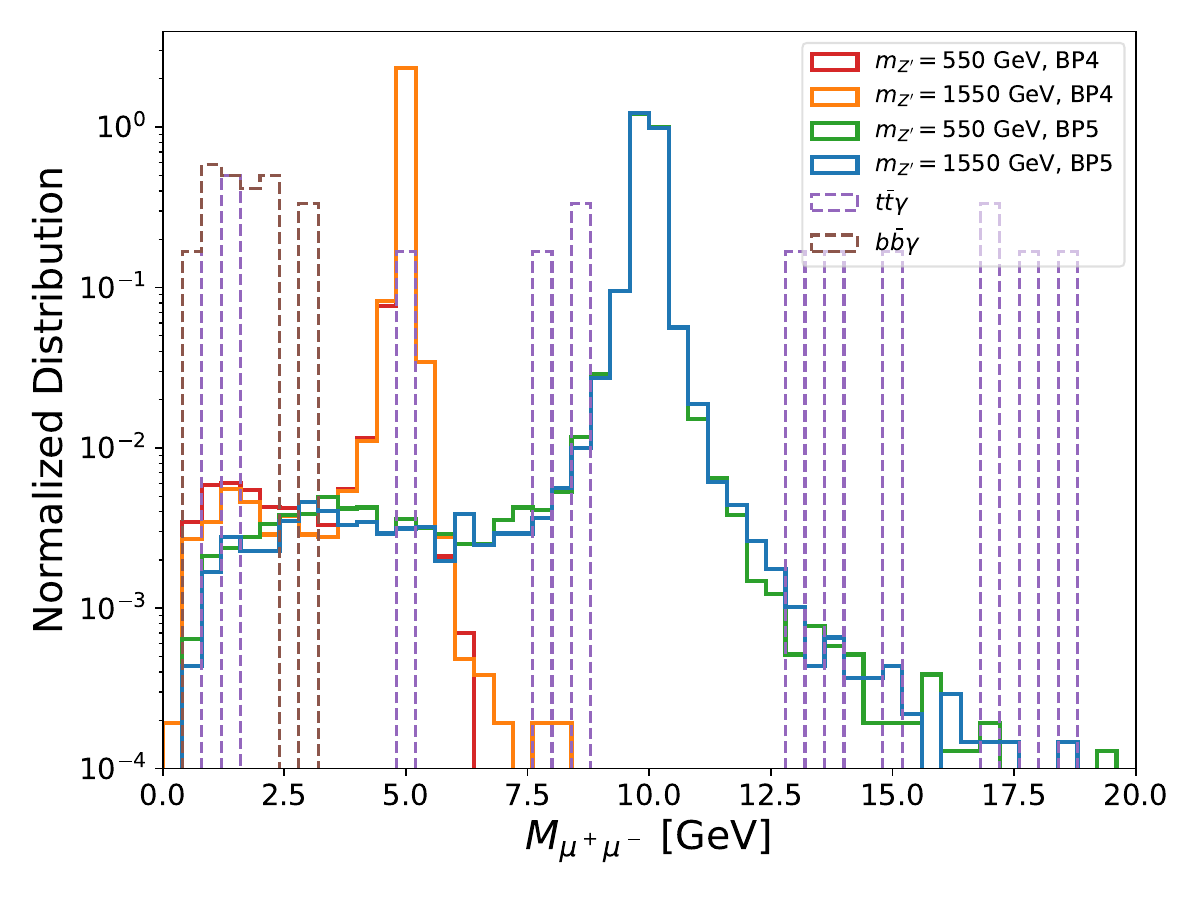}\hfill
\includegraphics[width=0.48\textwidth]{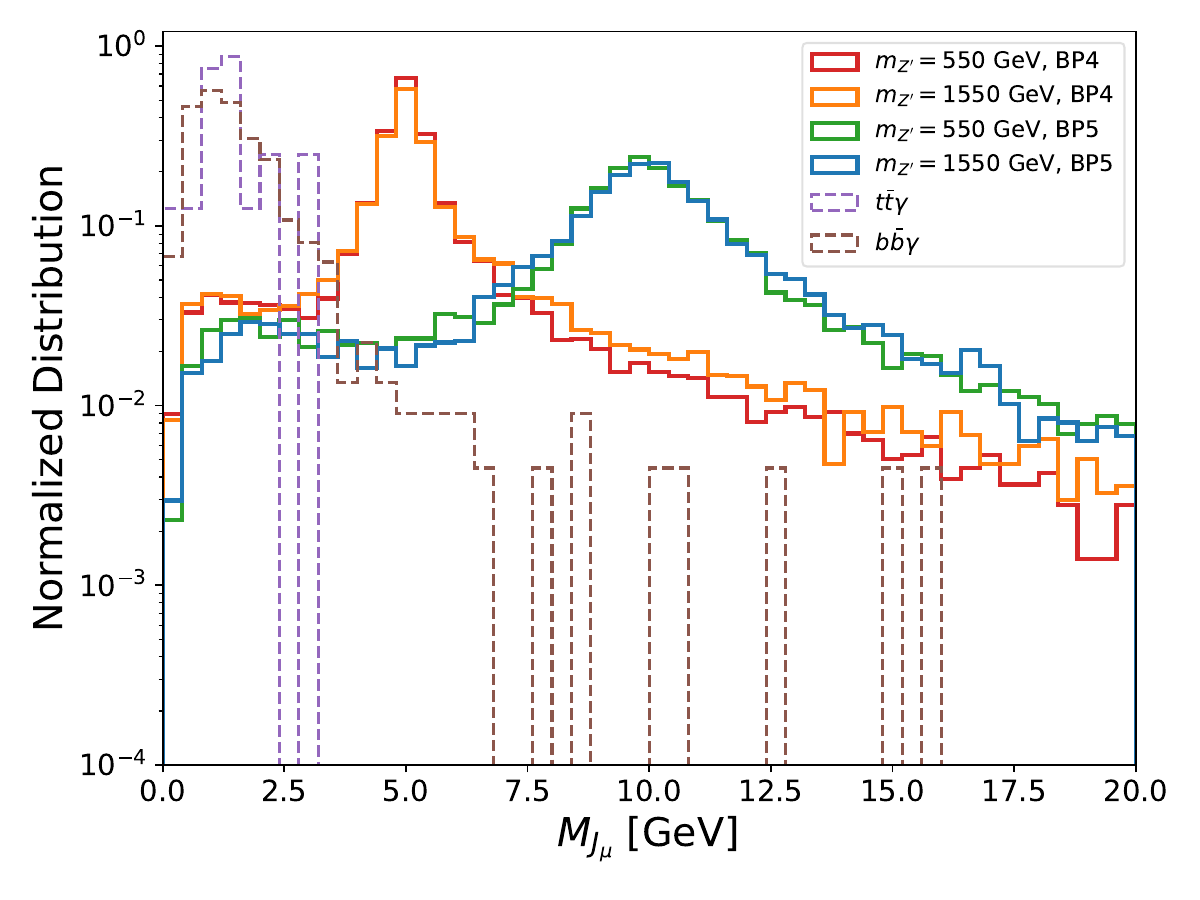}\par\vspace{-0.2cm}
\includegraphics[width=0.48\textwidth]{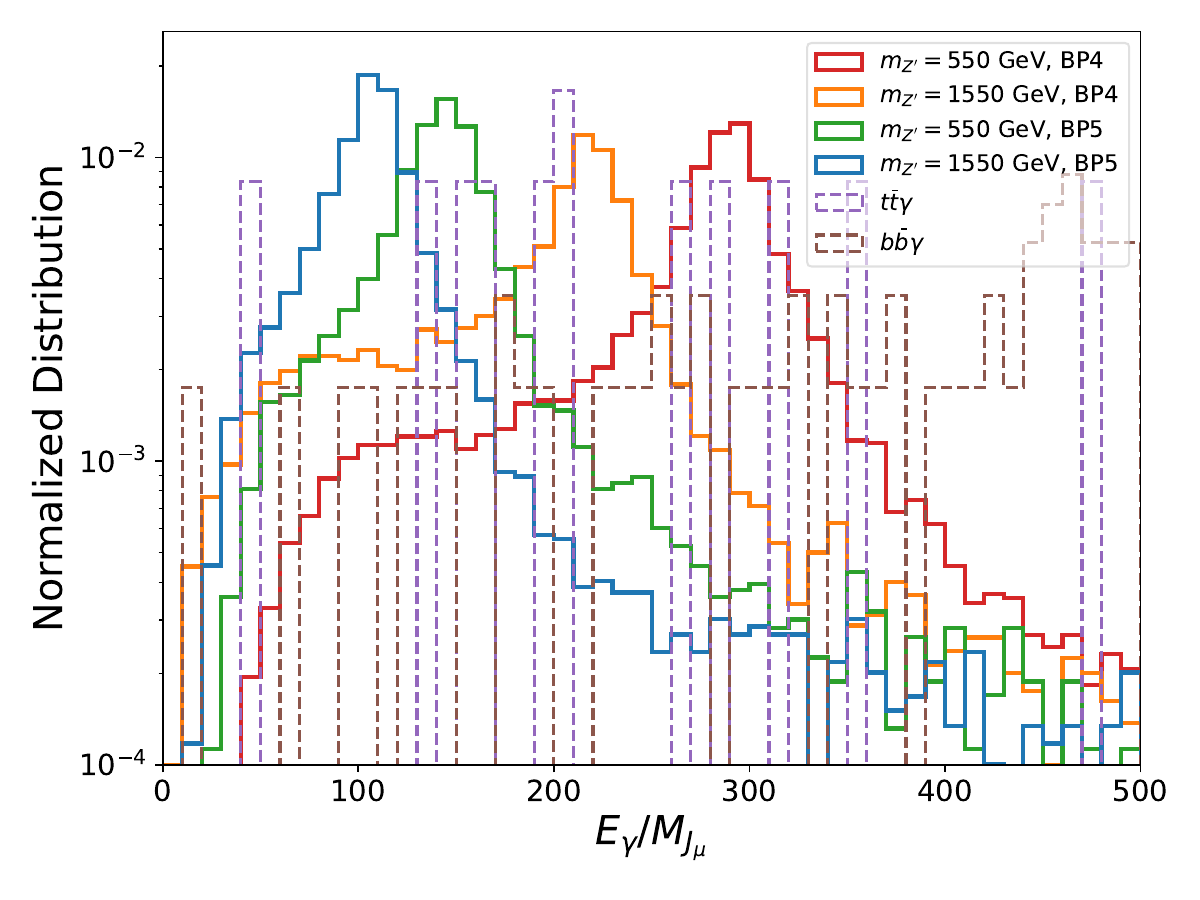}\hfill
\includegraphics[width=0.48\textwidth]{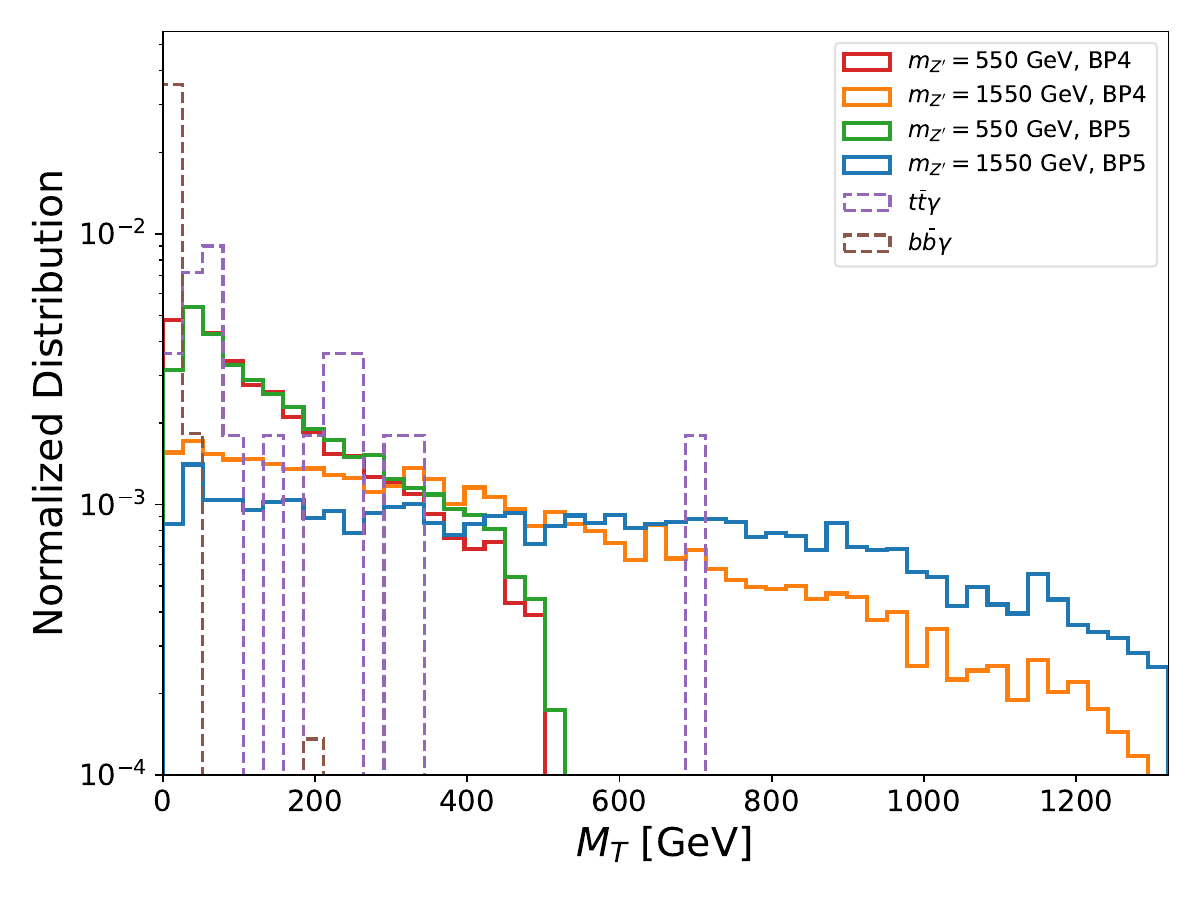}
\caption{Kinematic distributions for the displaced muon channel after preselection. BP4 ($m_{\rho^0_d}=5$~GeV, $c\tau_{\rho^0_d}=50$~mm) and BP5 ($m_{\rho^0_d}=10$~GeV, $c\tau_{\rho^0_d}=50$~mm) are shown as solid lines; the $b\bar b\gamma$ and $t\bar t\gamma$ backgrounds are shown as dashed lines.
The background distributions are evaluated after the QCD jet veto. 
Top left: invariant mass of the isolated muon pair, $M_{\mu^+\mu^-}$. Top right: invariant mass of the muon jet, $M_{J_\mu}$. Bottom left: ratio of the leading photon energy to the muon jet mass, $E_{\gamma}/M_{J_\mu}$. Bottom right: transverse mass, $M_T$.}
\label{fig:nc_3_md_5+10_disp_muon_part}
\end{figure}

For the displaced muon signals, we consider the background processes
$\mu^+\mu^-\to b\bar b\gamma$ and $\mu^+\mu^-\to t\bar t\gamma$,
with cross sections of $8.3~\mathrm{fb}$ and $3.8~\mathrm{fb}$, respectively.
To distinguish signal from background, we examine the invariant mass of the
isolated muon pair, $M_{\mu^+\mu^-}$, the slim muon jet mass, $M_{J_\mu}$,
the ratio of the photon energy to the muon jet mass, $E_\gamma/M_{J_\mu}$,
and the transverse mass, $M_T$. 
Figure~\ref{fig:nc_3_md_5+10_disp_muon_part} shows the signal and background
distributions for BP4 and BP5 at different $m_{Z'}$ values. In the upper
panels, the signal mass distributions peak near the corresponding dark meson
mass, with narrower peaks for the isolated muon pair than for the muon jet.
In the isolated muon channel, the $b\bar b\gamma$ background is concentrated
at low masses, while the $t\bar t\gamma$ distribution is relatively flat. 
In the slim muon jet channel, both backgrounds are concentrated at low masses.
We therefore impose mass windows around $m_{\rho_d^0}$ to retain signal
and suppress background. The lower left panel shows the distribution of
$E_\gamma/M_{J_\mu}$, where $M_{J_\mu}$ is the mass of the leading $p_T$
candidate slim muon jet. The signal distributions
exhibit pronounced peaks, whereas the background distributions are broader
and extend to larger ratios. An upper bound on this variable therefore
suppresses the background tail at large ratios.

The lower right panel shows the transverse mass $M_T$ formed from the
muon jet system and the missing transverse momentum. If at least two
candidate slim muon jets are present, we construct this system by summing
the four-momenta of the two leading $p_T$ candidates.
If only one candidate is present, its four-momentum is used instead.
The subscript $\mathrm{sys}$ labels this system containing one or two jets, and its
transverse mass is defined as~\cite{Bernreuther:2019pfb}
\begin{equation}
M_{\mathrm{T}}
=
\sqrt{
M_{\mathrm{sys}}^{2}
+
2\left(
\sqrt{M_{\mathrm{sys}}^{2}+p_{T,\mathrm{sys}}^{2}}\,
\slashed{E}_T
-
\vec{p}_{T,\mathrm{sys}}\cdot\vec{\slashed{E}}_T
\right)
},
\end{equation}
where $M_{\mathrm{sys}}$ is the invariant mass of the selected system,
$\vec p_{T,\mathrm{sys}}$ is its transverse momentum vector, and
$p_{T,\mathrm{sys}}$ is the magnitude of that vector.
The background distributions are concentrated at low $M_T$, especially for
$b\bar b\gamma$, while the signal distributions extend to higher values.
We impose $M_T>15~\mathrm{GeV}$ to suppress the background at low $M_T$
and set the upper bound $M_T<m_{Z'}$ according to the mediator
mass under study. The selection criteria are summarized in
Table~\ref{tab:nc_3 md_5+10 disp_muon_part selection_cuts}. The signal cut efficiencies are given in Table~\ref{tab:eff_iso}, and the corresponding background cut efficiencies
are given in Table~\ref{tab:nc_3_md_5+10_bgeff_iso_muon} of Appendix~\ref{app:cutflows}.
After the final selections, we assume a negligible background in both displaced muon channels and set the exclusion limits by requiring $N_s=3$. 

\begin{table}[htbp]
\centering
\small
\linespread{1}\selectfont
\setlength{\tabcolsep}{5pt}
\renewcommand{\arraystretch}{1.05}
\newcommand{\sThreeCutCell}[1]{\begin{tabular}[c]{@{}c@{}}#1\end{tabular}}
\begin{tabular}{|>{\centering\arraybackslash}m{\dimexpr0.10\textwidth-2\tabcolsep-2\arrayrulewidth\relax}|*{2}{>{\centering\arraybackslash}m{\dimexpr0.36\textwidth-2\tabcolsep-\arrayrulewidth\relax}|}}
\hline
\textbf{Cut} & \textbf{Isolated muon} &
\textbf{Slim muon jet}\\
\hline
Cut-1 & \multicolumn{2}{c|}{\sThreeCutCell{
$N_\gamma\ge1,\quad E_\gamma>150~\mathrm{GeV},\quad |\eta_\gamma|<2.5$\\
$\slashed E_T\ge40~\mathrm{GeV}$\\
$E_\mu\ge2.5~\mathrm{GeV},\quad |\eta_\mu|<2.5$\\
QCD jet veto}}\\
\hline
Cut-2
& \sThreeCutCell{$I<0.2,\quad N_\mu^{\mathrm{isolated}}\ge2$\\
$|M_{\mu^+\mu^-}-m_{\rho_d^0}|<2~\mathrm{GeV}$}
& \sThreeCutCell{$I\ge0.2,\quad N_{J_\mu}\ge1$\\
$p_T(J_\mu)>20~\mathrm{GeV},\quad |\eta_{J_\mu}|<2.5$\\
$|M_{J_\mu}-m_{\rho_d^0}|<2~\mathrm{GeV}$}\\
\hline
Cut-3 & $\Delta R(\gamma,\mu^\pm)>0.4$
& \sThreeCutCell{$\Delta R(\gamma,J_\mu)>0.4$\\
$E_\gamma/M_{J_\mu}<400\ (200)$\\
$15~\mathrm{GeV}<M_T<m_{Z'}$}\\
\hline
Cut-4 & \multicolumn{2}{c|}{\sThreeCutCell{
$\ge1$ reconstructed LLP,\qquad $\Delta r\le0.3~\mathrm{mm}$\\
$30\le R_{xy}\le6450~\mathrm{mm},\quad |R_z|\le5638~\mathrm{mm}$\\
$10^\circ\le\theta_{\mathrm{lab}}\le170^\circ$}}\\
\hline
\end{tabular}

\caption{Event selection criteria for the long-lived muon analyses. The $E_\gamma/M_{J_\mu}$ bound is $400$ for
BP4 and $200$ for BP5.}
\label{tab:nc_3 md_5+10 disp_muon_part selection_cuts}
\end{table}

\begin{figure}[htbp]
\centering
\includegraphics[width=0.48\textwidth]{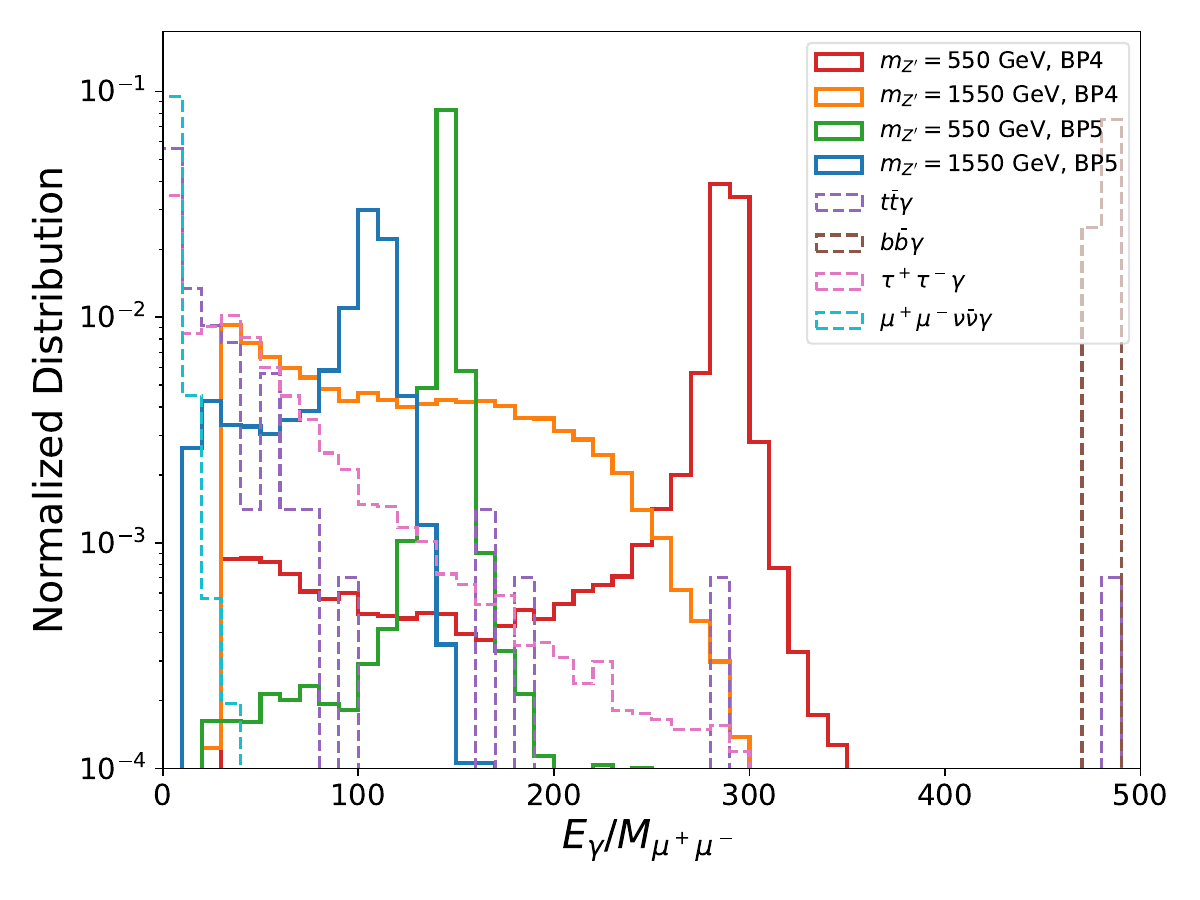}\hfill
\includegraphics[width=0.48\textwidth]{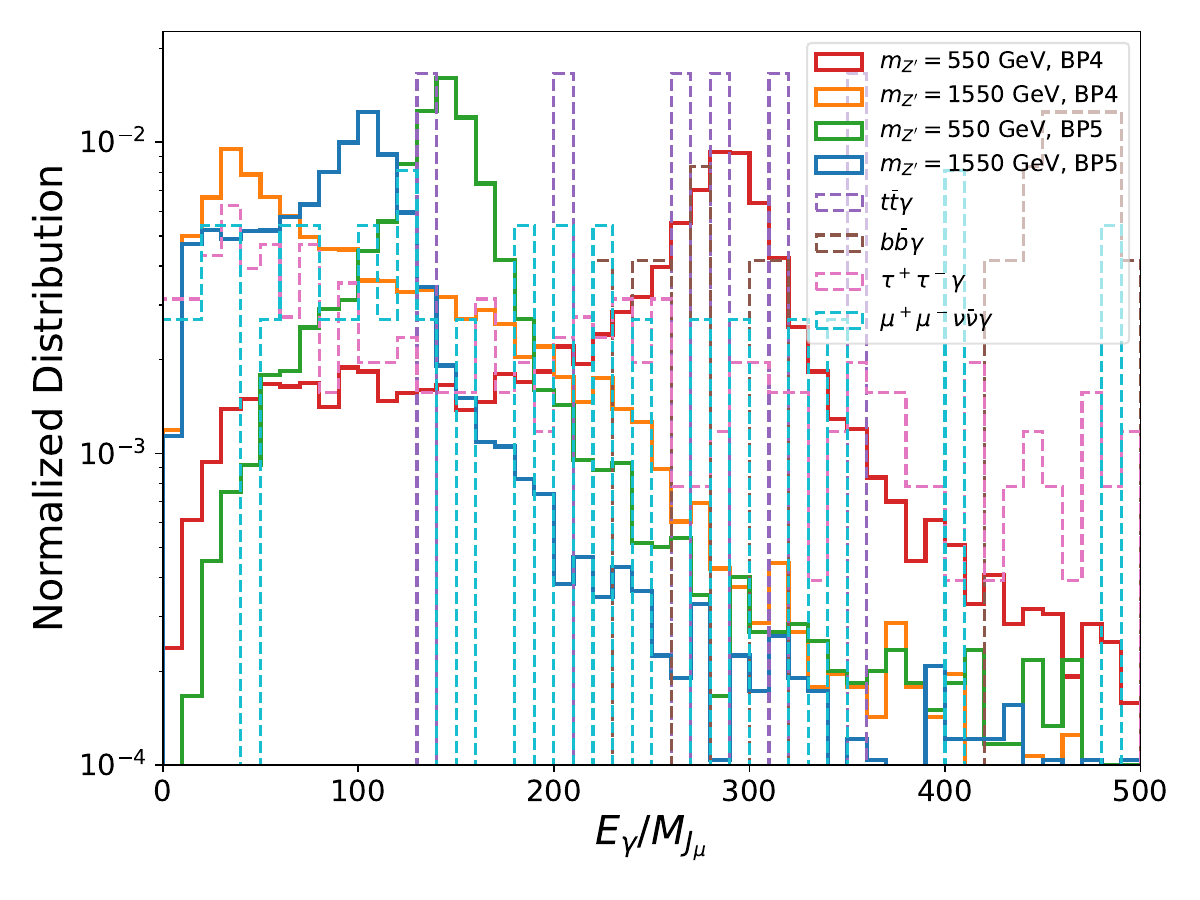}
\caption{Kinematic distributions for the short-lived $\rho_d^0$ channel after preselection. BP4 ($m_{\rho^0_d}=5$~GeV, $c\tau_{\rho^0_d}=0.1$~mm) and BP5 ($m_{\rho^0_d}=10$~GeV, $c\tau_{\rho^0_d}=0.1$~mm) signals are shown as solid lines.
Background distributions after the QCD jet veto are shown as dashed lines, while the $jj\gamma$ background is strongly suppressed by the preselection criteria.
$E_\gamma / M_{\mu^+\mu^-}$ (left) and $E_\gamma / M_{J_\mu}$ (right).}
\label{fig:nc_3_md_5+10_prompt_muon_part}
\end{figure}

For short-lived $\rho_d^0$, we require $R_{xy}<30~\mathrm{mm}$ and consider isolated muon and slim muon jet signals. In addition to the $b\bar b\gamma$ and $t\bar t\gamma$ backgrounds discussed above, we include $jj\gamma$, $\tau^+\tau^-\gamma$, and $\mu^+\mu^-\nu\bar\nu\gamma$, with cross sections of $20.11$, $2.70$, and $10.63~\mathrm{fb}$, respectively. Since the displaced vertex requirements are not applied here, we use mass windows and kinematic selections to suppress these backgrounds. Figure~\ref{fig:nc_3_md_5+10_prompt_muon_part} shows the distributions of $E_\gamma/M_{\mu^+\mu^-}$ and $E_\gamma/M_{J_\mu}$. In the isolated muon channel, a lower threshold on $E_\gamma/M_{\mu^+\mu^-}$ suppresses the backgrounds concentrated at low values. In the slim muon jet channel, an upper threshold on $E_\gamma/M_{J_\mu}$ suppresses the broad background tail at large values, and we also require $15~\mathrm{GeV}<M_T<m_{Z'}$. Both channels employ a mass window around the dark meson mass, with the selection criteria summarized in Table~\ref{tab:sel_short}. The signal and background cut efficiencies are given in
Tables~\ref{tab:eff_iso_short}
and~\ref{tab:bgeff_iso_short}
of Appendix~\ref{app:cutflows}, respectively. The muon multiplicity or slim muon jet requirement and the subsequent mass window reduce the backgrounds substantially. Table~\ref{tab:nc3_s3_short_muon_part_nb_1550} in Appendix~\ref{app:cutflows} lists the expected background yields at $m_{Z'}=1550~\mathrm{GeV}$. Since the remaining backgrounds cannot be neglected in the two short-lived isolated muon channels, we use $Z=1.96$ to determine their exclusion limits. For both short-lived slim muon jet benchmarks, we adopt the optimistic zero-background approximation with $N_s=3$.

\begin{table}[htbp]\centering\small
\renewcommand{\arraystretch}{1.1}
\begin{tabular}{|c|>{\centering\arraybackslash}p{.34\textwidth}|>{\centering\arraybackslash}p{.34\textwidth}|}
\hline
Cut & Isolated muon & Slim muon jet\\\hline
Cut-1 & \multicolumn{2}{c|}{\shortstack{$N_\gamma\ge1,\ E_\gamma>150~\mathrm{GeV},\ |\eta_\gamma|<2.5$\\$N_\mu\ge2,\ E_\mu\ge2.5~\mathrm{GeV},\ |\eta_\mu|<2.5$\\$\slashed E_T\ge40~\mathrm{GeV}$\\QCD jet veto}}\\\hline
Cut-2 & $N_\mu^{\mathrm{iso}}\ge2,\ I<0.2$\newline $|M_{\mu^+\mu^-}-m_{\rho_d^0}|<2~\mathrm{GeV}$ & $I\ge0.2,\ N_{J_\mu}\ge1$\newline $R=0.1,\ p_T(J_\mu)>20~\mathrm{GeV}$\newline $|\eta_{J_\mu}|<2.5$\newline $|M_{J_\mu}-m_{\rho_d^0}|<2~\mathrm{GeV}$\\\hline
Cut-3 & $\Delta R(\gamma,\mu^\pm)>0.4$\newline $E_\gamma/M_{\mu^+\mu^-}>50\ (25)$ & $\Delta R(\gamma,J_\mu)>0.4$\newline $E_\gamma/M_{J_\mu}<400\ (200)$\newline $15~\mathrm{GeV}<M_T<m_{Z'}$\\\hline
\end{tabular}

\caption{Event selection for short-lived muon signals with $R_{xy}<30~\mathrm{mm}$. Values outside (inside) parentheses apply to BP4 (BP5).}
\label{tab:sel_short}
\end{table}

In the tau part, we study jet signals associated with $\rho_d^0\to\tau^+\tau^-$ decays and consider the backgrounds $\mu^+\mu^-\to b\bar b\gamma$, $t\bar t\gamma$, $jj\gamma$, and $\tau^+\tau^-\gamma$. We reject events whose selected visible final state particles consist only of muons and photons, and apply the same photon and MET preselection as above. Jet clustering uses only visible particles produced within the outer boundaries of the HCAL, $R_{xy}<3330~\mathrm{mm}$ and $|R_z|<4129~\mathrm{mm}$. We use the anti-$k_T$ algorithm with $R=1.0$ and retain jets satisfying $p_T(J)\ge20~\mathrm{GeV}$, $|\eta_J|<2.5$, and $\Delta R(\gamma,J)>0.4$ with respect to the ISR photon. Jets satisfying these requirements are referred to as basic jets. We classify each jet using the transverse decay radii $R_{xy}$ of the $\rho_d^0$ mesons identified from its constituents, considering only vertices inside the tracker, $R_{xy}\le1486~\mathrm{mm}$ and $|R_z|\le2190~\mathrm{mm}$. Jets with fewer than two selected tracks or with no $\rho_d^0$ identified from their constituents produced inside the tracker are treated directly as semi-visible jet (SVJ) candidates. Among the remaining jets, those with all $\rho_d^0$ decays at $R_{xy}<30~\mathrm{mm}$ are also treated as SVJ candidates, those with all decays at $R_{xy}\ge30~\mathrm{mm}$ are classified as displaced jets (DJ), and those containing decays in both regions are classified as mixed jets (MJ). For DJ and MJ candidates, we attempt to reconstruct three displaced vertices (3DVs) and define a jet containing such a structure as a semi-visible emerging jet (SVEJ). Successful candidates enter the SVEJ analysis, while DJ and MJ candidates that fail this reconstruction enter the semi-visible displaced jet (SVDJ) and SVJ analyses, respectively. This classification is clearly illustrated in Figs.~\ref{fig:muc-strategies} and~\ref{fig:muc-signal-topologies}, as noted earlier.

In the SVEJ and SVDJ analyses, we identify decay chains using the mother--daughter relations in the simulation and construct vertices from the production positions of the relevant decay products.
For background events, we identify vertex candidates from the simulated decay history when two charged tracks share a neutral mother particle, or when a track decays into a daughter track and a neutral particle. 
The selected charged tracks used for track counting must satisfy $p_T>1~\mathrm{GeV}$ and $|\eta|<2.5$, with production positions inside the tracker. Their number within a jet is denoted by $N_{\mathrm{trk}}$. 
As illustrated by the SVEJ signature in
Fig.~\ref{fig:muc-signal-topologies}(c), the decay
$\rho_d^0\to\tau^+\tau^-$ followed by the subsequent $\tau$
decays can give rise to a 3DVs structure.
We refer to the two charged tracks originating from the
$\rho_d^0$ decay vertex as primary tracks and the charged tracks
produced in their subsequent decays as secondary tracks.
Both primary tracks must satisfy
$p_T^{\mathrm{prim}}\ge1~\mathrm{GeV}$ and
$|\eta_{\mathrm{prim}}|<2.5$, with a transverse flight distance
$R_{xy}^{\mathrm{prim}}>0.1~\mathrm{mm}$.
Each primary track must have at least one associated secondary
track within the same jet satisfying
$p_T^{\mathrm{sec}}>1~\mathrm{GeV}$,
$|\eta_{\mathrm{sec}}|<2.5$, and
$|\Delta\phi(\mathrm{prim},\mathrm{sec})|>10^{-3}$.
All three vertices must satisfy the DV requirements
in Table~\ref{tab:sel_tau}.
We denote the number of 3DVs structures within a jet satisfying
these conditions by $N_{\mathrm{3DVs}}$ and require
$N_{\mathrm{3DVs}}\ge1$.
In addition, the jet must satisfy $2\le N_{\mathrm{trk}}\le10$,
with the upper limit suppressing backgrounds with high track
multiplicities.

In the SVDJ analysis, we construct a displaced vertex (DV) candidate from at least two selected charged tracks within the same jet, associated with the same $\rho_d^0$ decay chain and satisfying $d_{xy}>0.1~\mathrm{mm}$, where $d_{xy}$ is the magnitude of the transverse impact parameter.
At least one DV within the candidate jet must be located within the tracker volume specified in Table~\ref{tab:sel_tau} and satisfy $M_{\mathrm{DV}}/\Delta R_{\mathrm{DV}}>4~\mathrm{GeV}$ and $\sum p_T^{\mathrm{DV}}>10~\mathrm{GeV}$~\cite{Carrasco:2025bct}.
For the tracks forming that DV, $M_{\mathrm{DV}}$, $\Delta R_{\mathrm{DV}}$, and $\sum p_T^{\mathrm{DV}}$ denote their invariant mass, maximum pairwise $\Delta R$, and scalar sum of transverse momenta, respectively.
Candidate jets must also satisfy $2\leq N_{\mathrm{trk}}\leq10$ and $\mathrm{PTF}<0.08$, where the prompt track transverse momentum fraction is defined as $\mathrm{PTF}=\sum_{\text{prompt tracks}}p_T/p_T^{\mathrm{jet}}$~\cite{ATLAS:2025bsz}, the ratio of the scalar $p_T$ sum of all selected prompt tracks within the candidate jet to the jet transverse momentum.
Prompt tracks satisfy $d_{xy}/\sigma_{d0}<2.5$ and $|d_z|<10~\mathrm{mm}$, where $\sigma_{d0}=0.03~\mathrm{mm}$ is the transverse impact-parameter resolution and $d_z$ is the longitudinal impact parameter~\cite{ATLAS:2025bsz}.

\begin{figure}[htbp]
\centering
\includegraphics[width=0.48\textwidth]{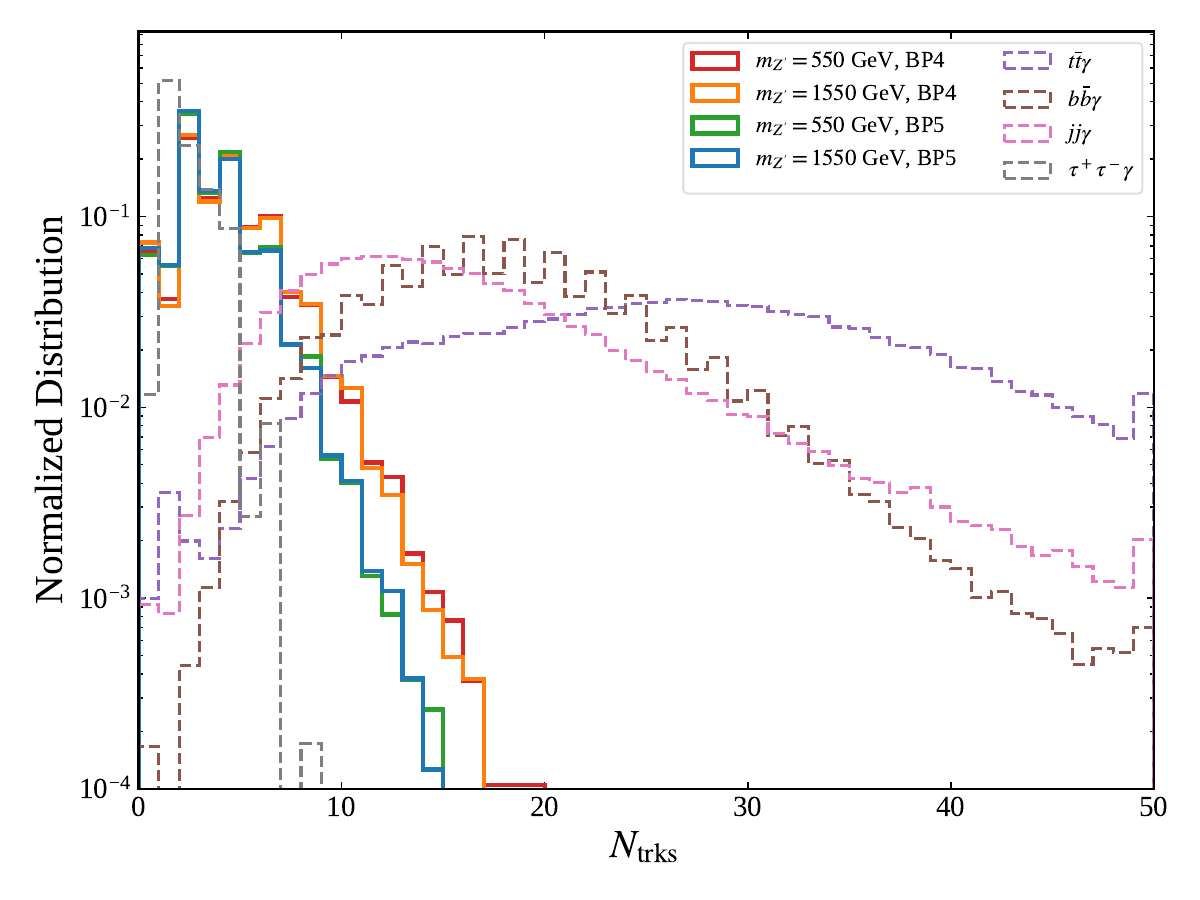}\hfill
\includegraphics[width=0.48\textwidth]{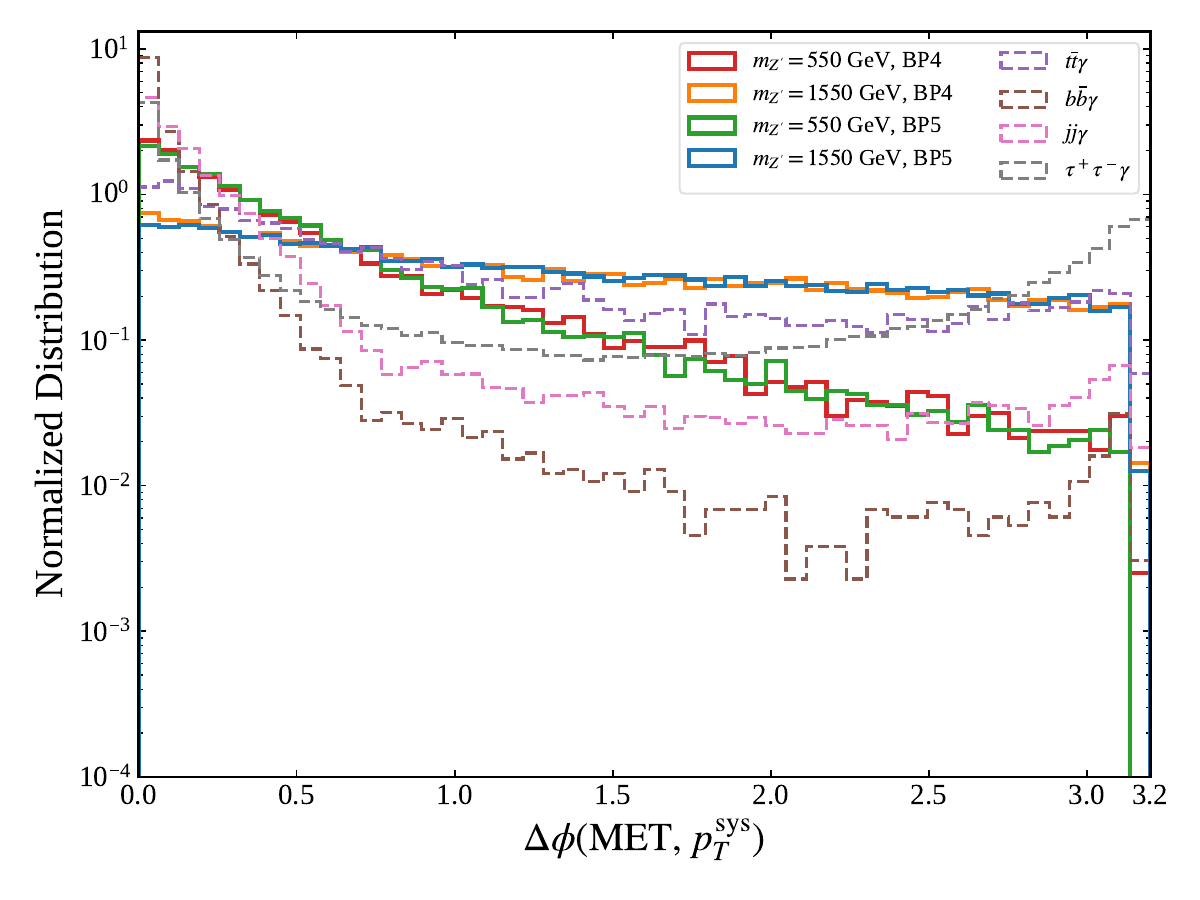}\par\vspace{-0.2cm}
\includegraphics[width=0.48\textwidth]{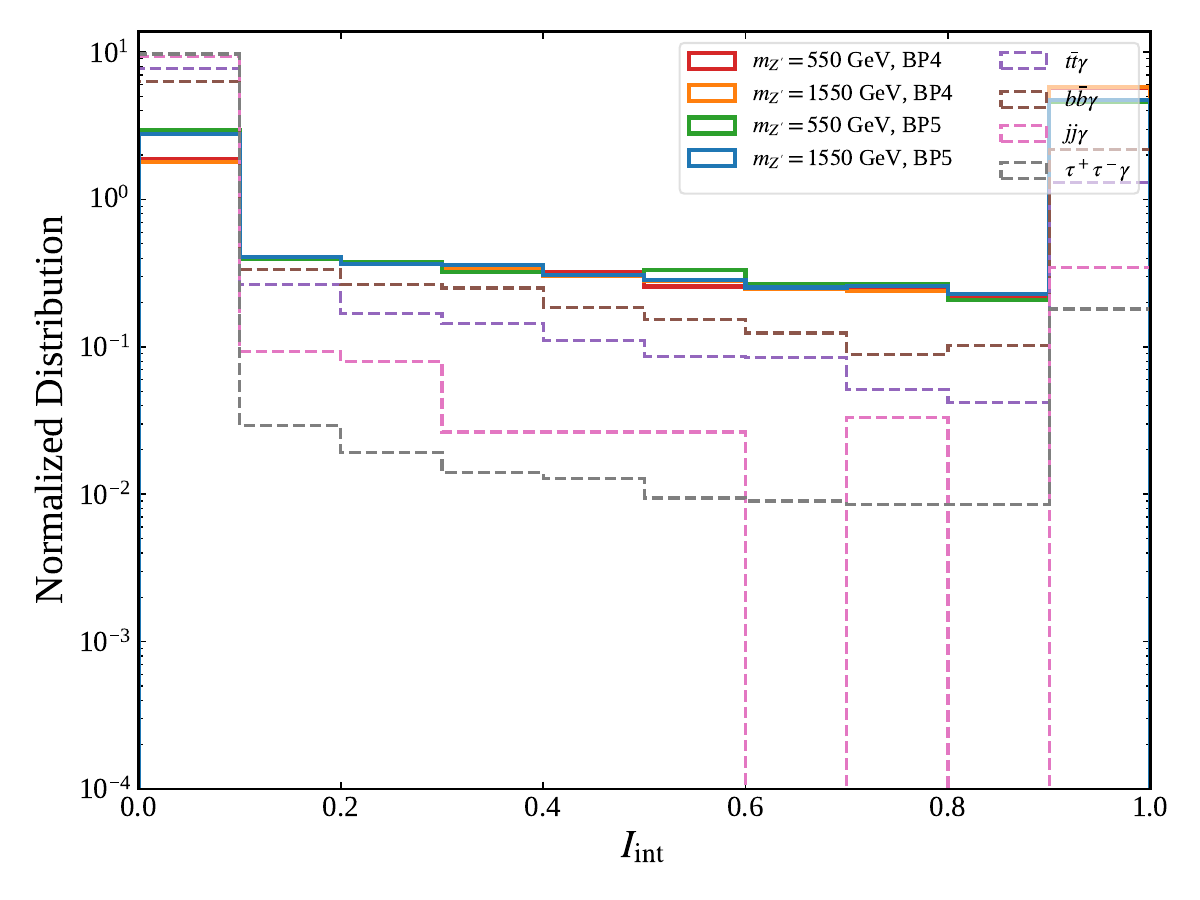}\hfill
\includegraphics[width=0.48\textwidth]{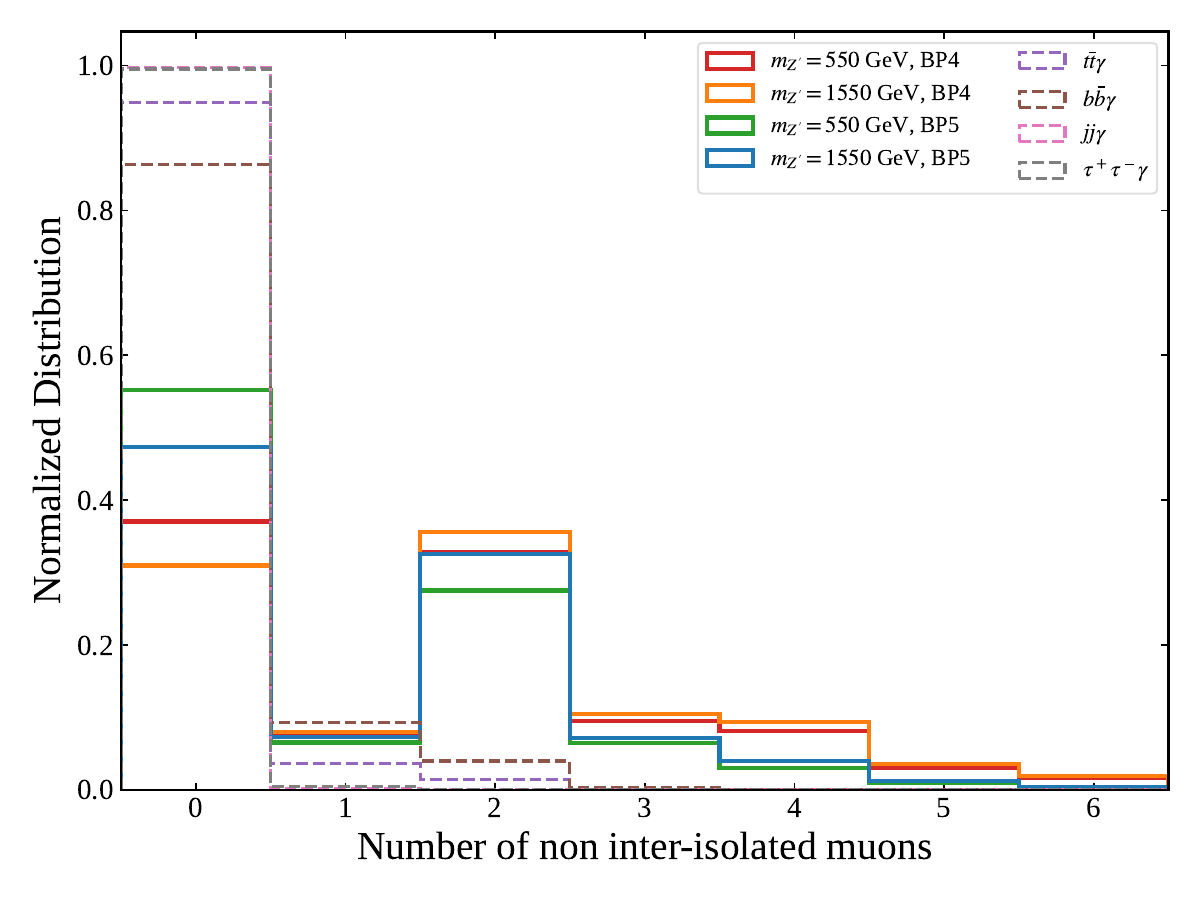}
\caption{Kinematic distributions for the $\rho_d^0\to\tau^+\tau^-$ channel with the signal benchmarks: BP4 ($m_{\rho_d}=5$~GeV) and BP5 ($m_{\rho_d}=10$~GeV). Top left: number of tracks in the basic jet; top right: $\Delta\phi(\mathbf p_{T,\mathrm{sys}},\vec{\slashed E}_T)$; bottom left: inter-isolation variable $I_{\mathrm{int}}$ (last bin includes overflow); bottom right: number of non-inter-isolated muons per SVJ.}
\label{fig:nc_3_s3_tau_part_kplot}
\end{figure}

For SVJ candidates, we use track multiplicity and muon inter-isolation to distinguish signal from background. The upper left panel of Fig.~\ref{fig:nc_3_s3_tau_part_kplot} shows that signal jets are concentrated at low track multiplicities, while the $b\bar b\gamma$, $t\bar t\gamma$, and $jj\gamma$ backgrounds have pronounced tails at high multiplicities. In the SVJ analysis, we therefore check the two leading $p_T$ basic jets, or the sole basic jet if only one is present, and reject the event if any of these jets has $N_{\mathrm{trk}}>10$. The lower left and right panels show the inter-isolation variable $I_{\mathrm{int}}$~\cite{Cazzaniga:2022hxl} and the number of non-inter-isolated muons per SVJ, respectively. We define $I_{\mathrm{int}}$ as the ratio of the scalar $p_T$ sum of other electrons and muons in the same jet within $\Delta R<0.5$ of the candidate muon to the candidate muon's $p_T$, excluding the candidate itself from the sum. Muons with $I_{\mathrm{int}}>0.1$ are classified as non-inter-isolated, and their number within a selected SVJ is denoted by $N_\mu^{\text{non-int}}$. Background muons are more concentrated at low $I_{\mathrm{int}}$, whereas signal jets more often contain multiple non-inter-isolated muons, motivating the requirement of at least one selected SVJ with $N_\mu^{\text{non-int}}\ge2$.
Both the SVJ and SVDJ analyses require candidate jets with $p_T>50~\mathrm{GeV}$ and impose $M_T<m_{Z'}$ and $\slashed E_T/M_T>0.4$ to suppress backgrounds. The upper right panel of Fig.~\ref{fig:nc_3_s3_tau_part_kplot} shows the azimuthal separation $\Delta\phi$ between $\mathbf p_{T,\mathrm{sys}}$ and $\vec{\slashed E}_T$, with signals at lower mediator masses more concentrated at small values and those at higher masses exhibiting broader distributions. We accordingly require $\Delta\phi<2.5$ for $m_{Z'}<1250~\mathrm{GeV}$ and $0.2<\Delta\phi<3.0$ for $m_{Z'}\ge1250~\mathrm{GeV}$. 

\begin{table}[htbp]
\centering
\footnotesize
\linespread{1}\selectfont
\setlength{\tabcolsep}{4pt}
\setlength{\arrayrulewidth}{0.45pt}
\renewcommand{\arraystretch}{1.1}

\newcommand{\tauCutWidth}{13mm}
\newcommand{\tauChannelWidth}{\dimexpr(\textwidth-\tauCutWidth-8\tabcolsep-5\arrayrulewidth)/3\relax}
\newcommand{\tauBoxCell}[2]{\begin{minipage}[c]{#1}\centering\vspace{2pt}#2\par\vspace{2pt}\end{minipage}}
\newcommand{\tauCell}[1]{\tauBoxCell{\tauChannelWidth}{#1}}
\newcommand{\tauCutCell}[1]{\tauBoxCell{\tauCutWidth}{#1}}
\newcommand{\tauMerged}[2]{\multicolumn{#1}{c|}{\tauBoxCell{\dimexpr#1\tauChannelWidth+2\tabcolsep*(#1-1)+\arrayrulewidth*(#1-1)\relax}{#2}}}
\newcommand{\tauPaired}[3]{\multicolumn{2}{@{}c@{}|}{%
\begin{tabular}{c|c}
\tauCell{#2} & \tauCell{#3}\\\hline
\multicolumn{2}{c}{\tauBoxCell{\dimexpr2\tauChannelWidth+2\tabcolsep+\arrayrulewidth\relax}{#1}}\\\hline
\tauCell{$N_{\mathrm{SVEJ}}\ge1$} & \tauCell{$N_{\mathrm{SVDJ}}\ge1$}\\
\end{tabular}}}
\begin{tabular}{|c|c|c|c|}
\hline
\tauCutCell{\textbf{Cut}} & \tauCell{\textbf{SVEJ}} & \tauCell{\textbf{SVDJ}} & \tauCell{\textbf{SVJ}}\\\hline
\tauCutCell{Cut-1} & \tauMerged{3}{
$N_\gamma\ge1,\quad E_\gamma>150~\mathrm{GeV},\quad |\eta_\gamma|<2.5,\quad \slashed E_T\ge40~\mathrm{GeV}$
}\\\hline
\tauCutCell{Cut-2} & \tauMerged{3}{
$R=1.0,\quad p_T(J)\ge20~\mathrm{GeV},\quad |\eta_J|<2.5,\quad \Delta R(\gamma,J)>0.4$
}\\\hline
\tauCutCell{Cut-3} & \tauCell{
$2\le N_{\mathrm{trk}}\le10$
} & \tauCell{
$2\le N_{\mathrm{trk}}\le10$\\[1pt]
$p_T(J)>50~\mathrm{GeV}$
} & \tauCell{
$N_{\mathrm{trk}}(J_i)\le10\quad(i=1,2)$\\[1pt]
$p_T(J)>50~\mathrm{GeV}$
}\\\hline
\tauCutCell{Cut-4} & \multicolumn{3}{@{}c@{}|}{%
\begin{tabular}{c|c|c}
\tauCell{---} & \multicolumn{2}{c}{\tauBoxCell{\dimexpr2\tauChannelWidth+2\tabcolsep+\arrayrulewidth\relax}{
$M_T<m_{Z'},\qquad \slashed E_T/M_T>0.4$\\[2pt]
$\begin{array}{@{}ll@{}}
\Delta\phi<2.5 & (m_{Z'}<1250~\mathrm{GeV})\\[1pt]
0.2<\Delta\phi<3.0 & (m_{Z'}\ge1250~\mathrm{GeV})
\end{array}$
}}\\\hline
\tauPaired{
$30\le R_{xy}\le1486~\mathrm{mm},\qquad |R_z|\le2190~\mathrm{mm}$\\[1pt]
$10^\circ<\theta_{\mathrm{lab}}<170^\circ$
}{
$N_{\mathrm{3DVs}}\ge1$\\[2pt]
$p_T^{\mathrm{prim}}\ge1~\mathrm{GeV},\; |\eta_{\mathrm{prim}}|<2.5$\\[1pt]
$R_{xy}^{\mathrm{prim}}>0.1~\mathrm{mm}$\\[1pt]
$p_T^{\mathrm{sec}}>1~\mathrm{GeV},\; |\eta_{\mathrm{sec}}|<2.5$\\[1pt]
$|\Delta\phi(\mathrm{prim},\mathrm{sec})|>10^{-3}$
}{
$N_{\mathrm{disp\text{-}trk}}\ge2$\\
with $d_{xy}>0.1~\mathrm{mm}$\\[1pt]
$\mathrm{PTF}<0.08$\\[2pt]
$N_{\mathrm{DV}}\ge1$\\[1pt]
$M_{\mathrm{DV}}/\Delta R_{\mathrm{DV}}>4~\mathrm{GeV}$\\[1pt]
$\sum p_T^{\mathrm{DV}}>10~\mathrm{GeV}$
} & \tauCell{
$N_{\mathrm{SVJ}}\ge1$ with $N_\mu^{\text{non-int}}\ge2$
}\\
\end{tabular}}\\\hline
\end{tabular}
\caption{Event selection criteria for the tau analyses.
$J_1$ and $J_2$ denote the leading $p_T$ basic jets, when present.
The labels prim and sec denote primary and secondary tracks, respectively.}
\label{tab:sel_tau}
\end{table}

The selection criteria for the three tau analyses are summarized in Table~\ref{tab:sel_tau}.
The signal cut efficiencies for the SVEJ and SVDJ analyses
at $c\tau=50~\mathrm{mm}$ and the SVJ analysis at
$c\tau=0.1~\mathrm{mm}$ are given in
Table~\ref{tab:eff_sig_3dvs} of Appendix~\ref{app:cutflows}.
The background cut efficiencies for the SVJ analysis are
given in Table~\ref{tab:bgeff_svj}. The combined kinematic and muon requirements in Cut-4 reduce the $\tau^+\tau^-\gamma$ background by more than three orders of magnitude relative to Cut-3, while also reducing the signal efficiency. Since background remains in the SVJ analysis, we determine its exclusion limits using $Z=1.96$. For SVEJ and SVDJ, we assume negligible background after the track and vertex requirements and set the exclusion limits by requiring $N_s=3$.

\begin{figure}[htbp]
\centering
\includegraphics[width=0.48\textwidth]{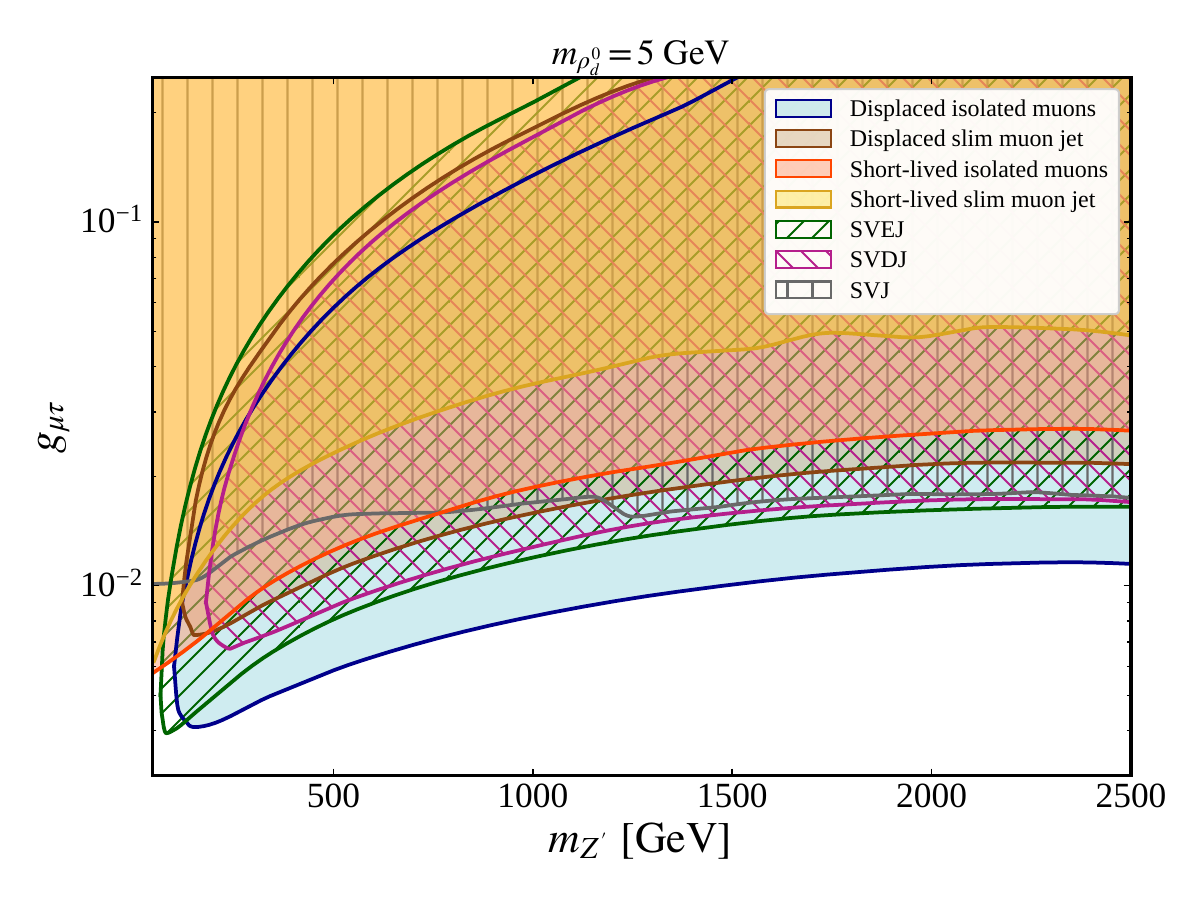}
\hfill
\includegraphics[width=0.48\textwidth]{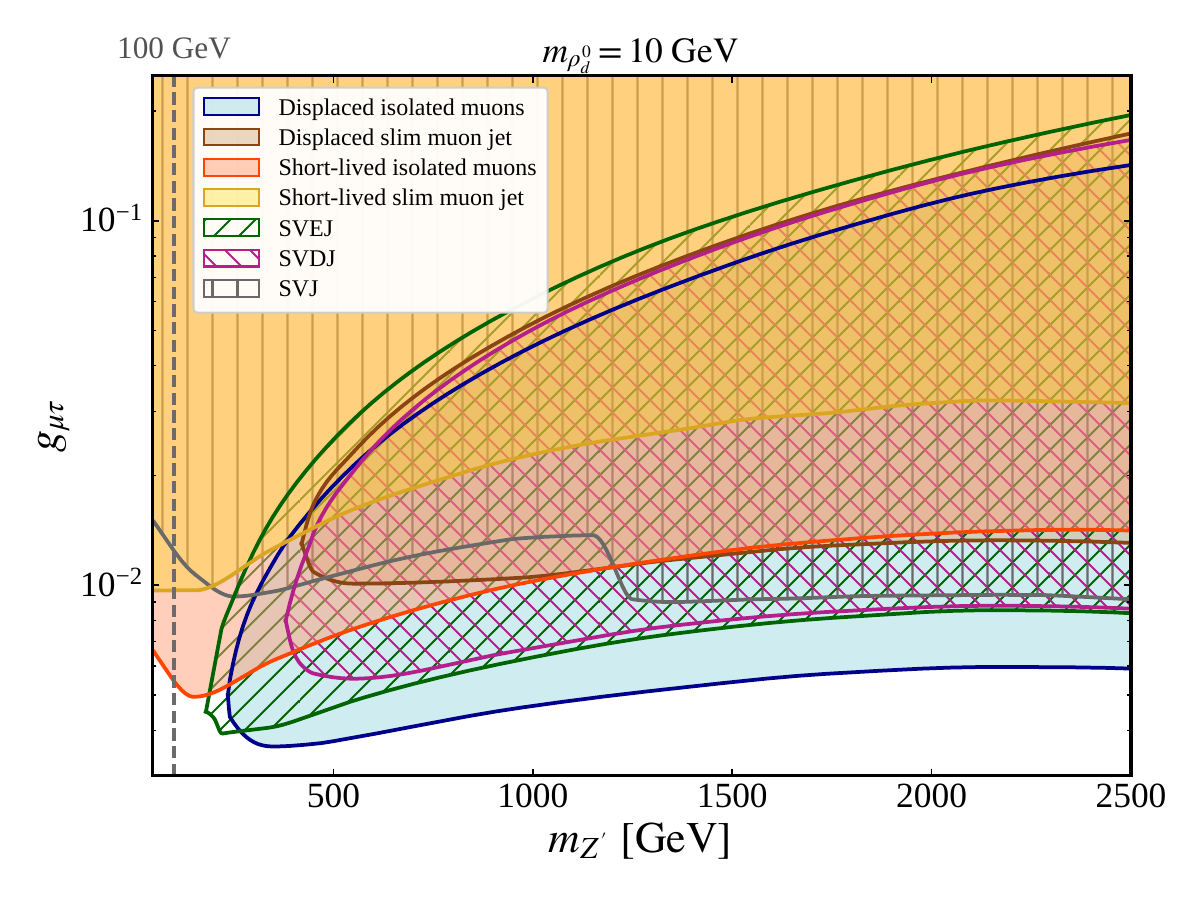}
\caption{Exclusion limits from all seven analyses for BP4 ($m_{\rho_d^0}=5~\mathrm{GeV}$, left) and BP5 ($m_{\rho_d^0}=10~\mathrm{GeV}$, right). Each shaded or hatched region is excluded by the corresponding analysis as mentioned in the main text.}
\label{fig:exclusion_s3}
\end{figure}

Figure~\ref{fig:exclusion_s3} shows the exclusion limits from all seven analyses for BP4 ($m_{\rho_d^0}=5~\mathrm{GeV}$, left) and BP5 ($m_{\rho_d^0}=10~\mathrm{GeV}$, right). The light blue and tan regions correspond to the displaced isolated muon and displaced slim muon jet analyses, while the light red and yellow regions correspond to their short-lived counterparts. The SVEJ, SVDJ, and SVJ regions are indicated by green diagonal, magenta diagonal, and gray vertical hatching, respectively.
The displaced isolated muon analysis generally reaches the lowest coupling bound, while SVEJ extends the displaced searches to lower $m_{Z'}$ and larger couplings; the SVDJ and displaced slim muon jet regions overlap substantially with these regions. The short-lived muon and SVJ analyses further cover larger couplings, with SVJ reaching lower coupling bounds than the short-lived muon channels at higher $m_{Z'}$. The drop in the SVJ lower bound near $1250~\mathrm{GeV}$ results from the background reduction following the switch in the $\Delta\phi$ selection window. At fixed $g_{\mu\tau}$ and $m_{Z'}$, the $10~\mathrm{GeV}$ dark meson has a shorter lifetime than the $5~\mathrm{GeV}$ dark meson, shifting most displaced exclusion regions towards smaller couplings. For BP5, both the fraction of events entering the muon part and the selection efficiency for isolated muon pairs decrease at low mediator masses, causing the lower bound of the short-lived isolated muon analysis to rise. In the SVJ analysis, the requirement of at least two non-inter-isolated muons in the same jet also substantially reduces the signal acceptance at low mediator masses, producing a similar upturn. For the short-lived slim muon jet analysis, the overall selection efficiency and the production cross section at fixed coupling are similar at the two scan points $m_{Z'}=50$ and $150~\mathrm{GeV}$, yielding an approximately flat lower bound. As $m_{Z'}$ increases further, the dark meson lifetime at fixed coupling becomes longer, reducing the fraction of events that satisfy the short-lived requirements and raising the lower bounds of the short-lived analyses. 

%

\section{Other constraints}\label{sec:constraint} 

\subsection{Directly detecting the light $\rho_d^0$ at collider and fixed-target experiments}
\label{sec:directly_detecting}
We reinterpret existing limits and projected sensitivities to light
vector bosons as constraints on $\rho_d^0$
\cite{Belle-II:2022yaw,Belle-II:2024wtd,CMS:2018yxg,CMS:2026xzs,
ATLAS:2024uvu,ATLAS:2023vxg,NA64:2024nwj,DUNE:2020fgq,
Ballett:2019xoj,Melas:2023olz}.
For $m_{Z'}\gg m_{\rho_d}$, the effective
interaction in Eq.~\eqref{eq:rho_lepton_interaction} gives the coupling
$g_{\rho\ell}$ 
of $\rho_d^0$ to the $L_\mu-L_\tau$ current.
The light dark vector mass and its coupling to leptons in the reference
models are identified with $m_{\rho_d}$ and $g_{\rho\ell}$,
respectively. 
For a fixed $m_{\rho_d}$, we denote the observed and projected coupling limits by
$g_{\rho\ell}^{\mathrm{lim}}(m_{\rho_d})$.
The mapping to our model then gives
\begin{equation}
g_{\mu\tau}^{\mathrm{lim}}(m_{Z'})
=
\frac{m_{Z'}}{m_{\rho_d}}
\sqrt{\frac{g\,g_{\rho\ell}^{\mathrm{lim}}(m_{\rho_d})}{20}}.
\label{eq:map}
\end{equation}
We apply this mapping for
$m_{\rho_d}=0.2,\,1,\,3,\,5,\,10~\mathrm{GeV}$
and present the results in the $(m_{Z'},g_{\mu\tau})$ plane.
We consider $50\le m_{Z'}\le2500~\mathrm{GeV}$, with
$m_{Z'}\ge100~\mathrm{GeV}$ for the $m_{\rho_d}=10~\mathrm{GeV}$
benchmark.
Only results covering the relevant dark meson masses are included,
and the confidence levels quoted in the original studies are retained.

Belle II has searched for an invisibly decaying $Z'$ in
$e^+e^-\to\mu^+\mu^-Z'$, with $Z'\to\nu\bar\nu$, yielding two
muons and missing energy~\cite{Belle-II:2022yaw}.
We use the solid black curve in Fig.~4 of
Ref.~\cite{Belle-II:2022yaw}, which gives the observed
$90\%$ CL limit on $g'$ in the minimal $L_\mu-L_\tau$ model.
The relevant leptonic couplings and decay channels have the same
structure as those of $\rho_d^0$, allowing this limit to be
translated using Eq.~\eqref{eq:map}.
No curve is shown for $m_{\rho_d}=10~\mathrm{GeV}$, which lies
outside the mass range covered by this search.
For visible decays, Belle II has searched for a dimuon resonance
in $e^+e^-\to\mu^+\mu^-X$, followed by
$X\to\mu^+\mu^-$~\cite{Belle-II:2024wtd}.
We take the solid black curve in the upper panel of Fig.~14
in Ref.~\cite{Belle-II:2024wtd}, corresponding to the observed
$90\%$ CL coupling limit for the $L_\mu-L_\tau$ model.
The $m_{\rho_d}=0.2$ and $10~\mathrm{GeV}$ benchmarks are
outside the reported search range and are therefore omitted
for this channel. 

At the LHC, CMS has searched for an $L_\mu-L_\tau$ gauge boson
in $Z\to Z'\mu^+\mu^-\to4\mu$ decays~\cite{CMS:2018yxg}.
We use the observed $95\%$ CL limit on the gauge coupling,
shown by the solid black curve in the upper panel of Fig.~6
of Ref.~\cite{CMS:2018yxg}.
This result assumes
$\operatorname{Br}(Z'\to\mu^+\mu^-)=1/3$.
The precision measurement of the $Z\to4\mu$ branching fraction
in Ref.~\cite{CMS:2026xzs} also constrains the coupling of a
neutral vector boson $U$ to muons.
We denote this coupling by $g_U$ and use the solid blue curve
labelled ``Vector $U$ observed'' in the upper right panel
of Fig.~7 of that reference.
It gives the observed $95\%$ CL exclusion contour for
vanishing electron coupling, $g_e=0$, which corresponds to $\operatorname{Br}(U\to\mu^+\mu^-)=1$.
To account approximately for
$\operatorname{Br}(\rho_d^0\to\mu^+\mu^-)\simeq1/3$ in our model,
we rescale the reported $g_U$ limit by $\sqrt{3}$ before
applying Eq.~\eqref{eq:map}.

We also include two ATLAS searches involving neutral-current
and charged-current Drell--Yan production.
The four muon search in Ref.~\cite{ATLAS:2023vxg} considers
$pp\to Z'\mu^+\mu^-\to4\mu$.
We take its observed $95\%$ CL coupling limit from Fig.~6(b).
The search in Ref.~\cite{ATLAS:2024uvu} instead considers
$pp\to W^{\pm(*)}\to Z'\mu^\pm\nu$, followed by
$Z'\to\mu^+\mu^-$, giving three muons and large missing
transverse momentum.
For this study, we use the observed $95\%$ CL coupling limit
in Fig.~4(a), obtained from the statistical combination of
the three muon and four muon channels. 

NA64 searches for invisible vector boson decays in muon bremsstrahlung,
$\mu N\to\mu NZ'$, at the CERN SPS~\cite{NA64:2024nwj}.
The search employs a missing energy or momentum signature.
We use the observed $90\%$ CL limit shown by the solid magenta
curve labelled $\mathrm{NA64}_\mu$ in the left panel of
Fig.~17 of Ref.~\cite{NA64:2024nwj}.
From the same panel, we also take the projected sensitivities
labelled pre-LS3, pre-LS4, and post-LS4 for the NA64 muon
program, together with the Phase~1 and Phase~2 projections
for the $M^3$ missing momentum experiment at Fermilab.

Finally, we consider the projected sensitivity of the DUNE
near detector to neutrino trident production and elastic
neutrino--electron scattering.
From the DUNE BSM physics study~\cite{DUNE:2020fgq}, we use
the solid blue sensitivity curve in Fig.~17, labelled DUNE1 in our plots.
For Ref.~\cite{Ballett:2019xoj}, we take the two
$90\%$ CL sensitivity curves in the lower panel of Fig.~9,
which assumes loop-induced kinetic mixing.
The solid black curve corresponds to dimuon trident production,
while the dashed black curve corresponds to
neutrino--electron scattering; these are labelled DUNE2 in our plots.
We also include the solid blue DUNE-ND curve in the right
panel of Fig.~8 of Ref.~\cite{Melas:2023olz}.
This is the $90\%$ CL sensitivity to the $L_\mu-L_\tau$
model from elastic neutrino--electron scattering, with the
electron coupling induced by kinetic mixing, and is labelled DUNE3 in our plots. 

\begin{figure}[htbp]
\centering
\begin{tabular}{cc}
\includegraphics[width=0.48\textwidth]{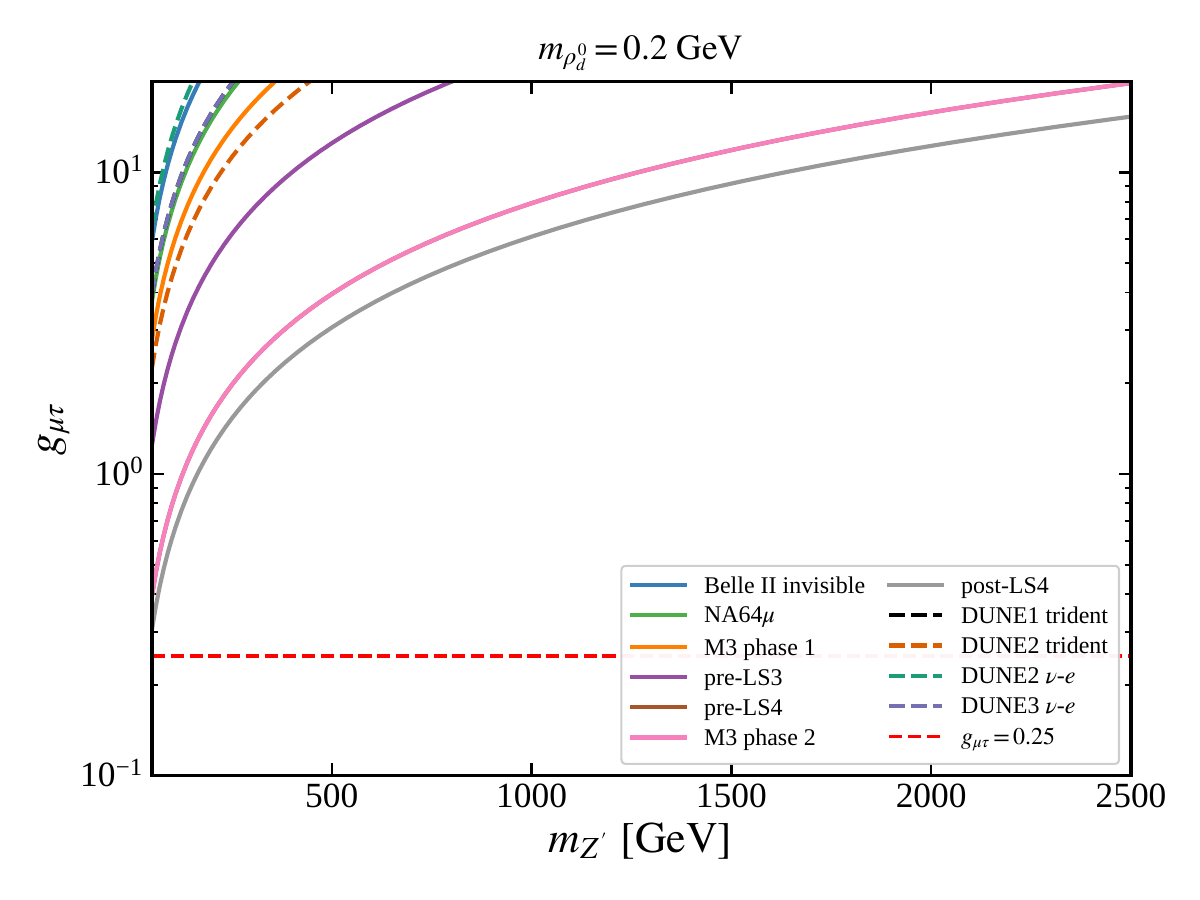} &
\includegraphics[width=0.48\textwidth]{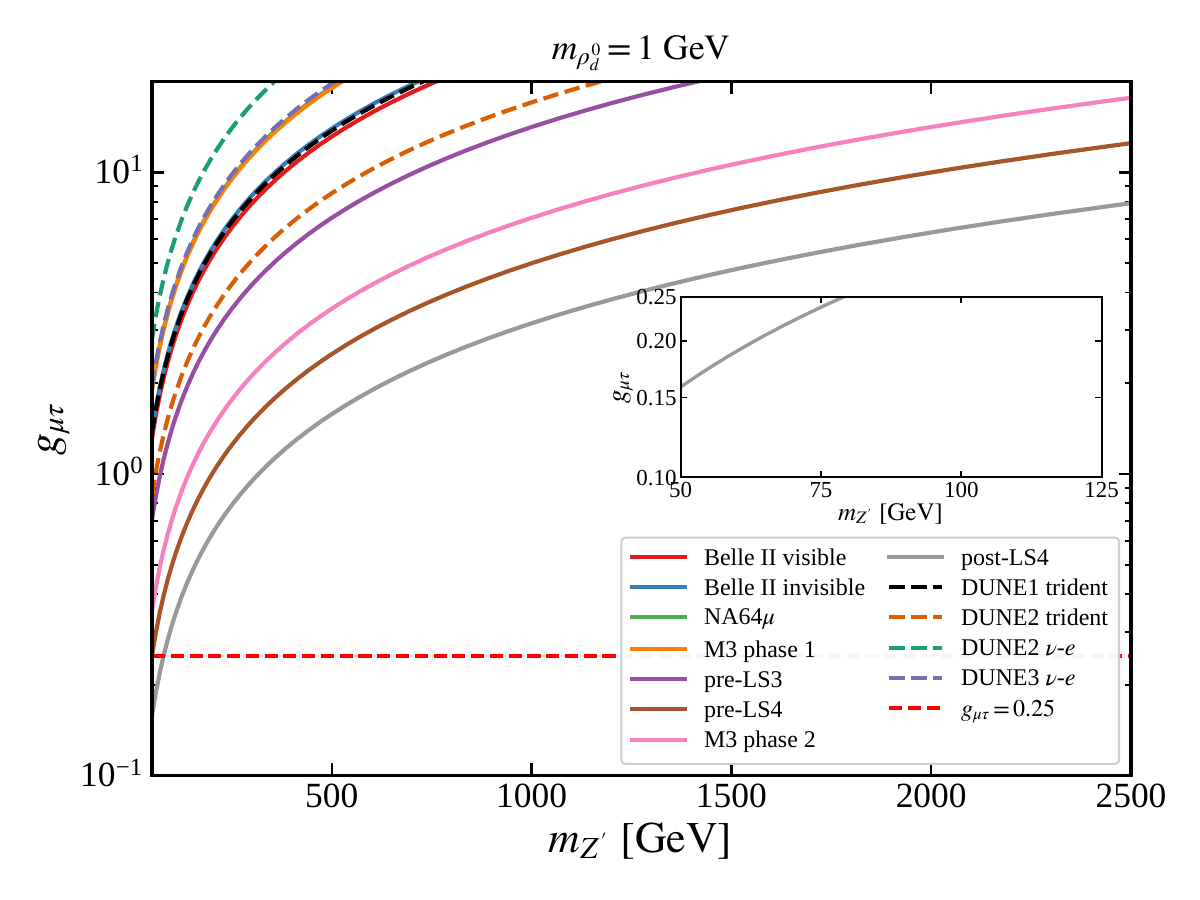} \\[-0.2cm]
\includegraphics[width=0.48\textwidth]{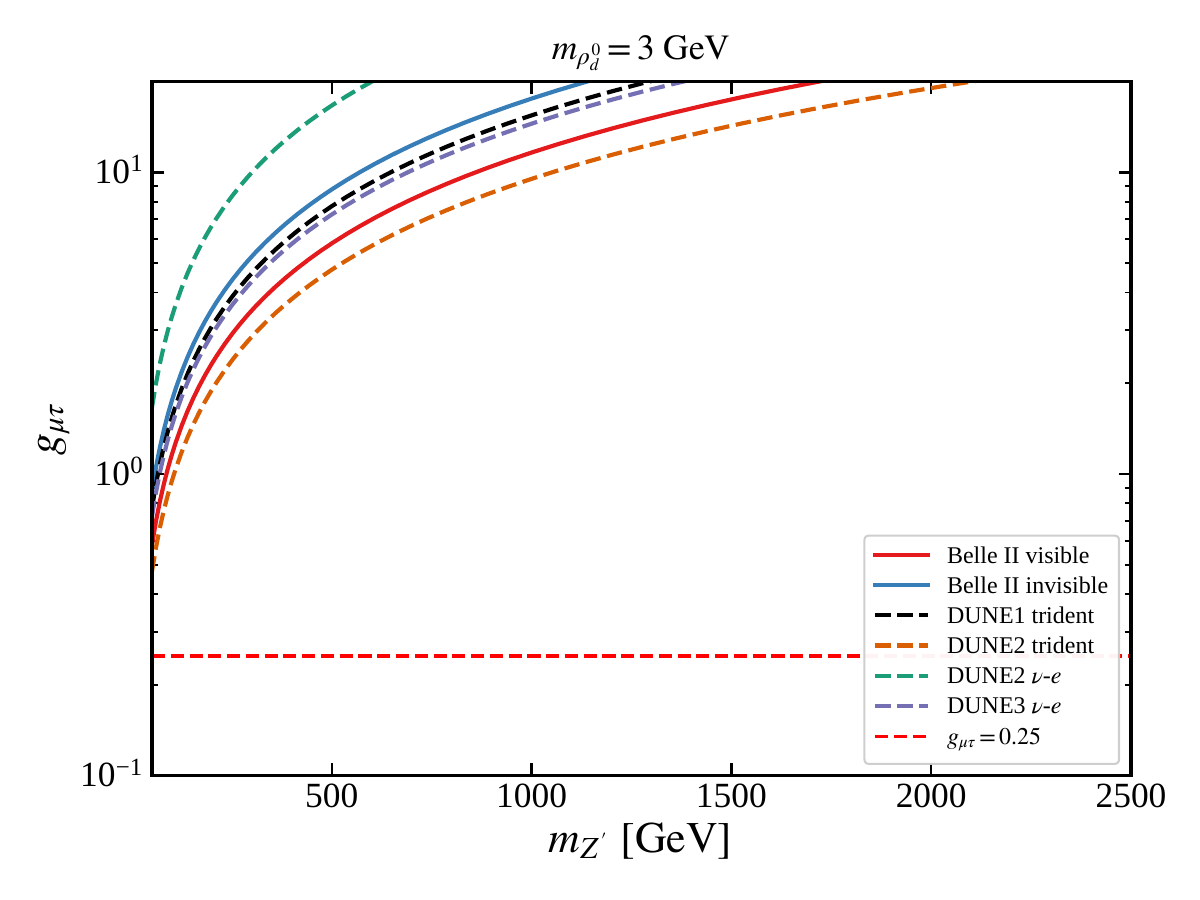} &
\includegraphics[width=0.48\textwidth]{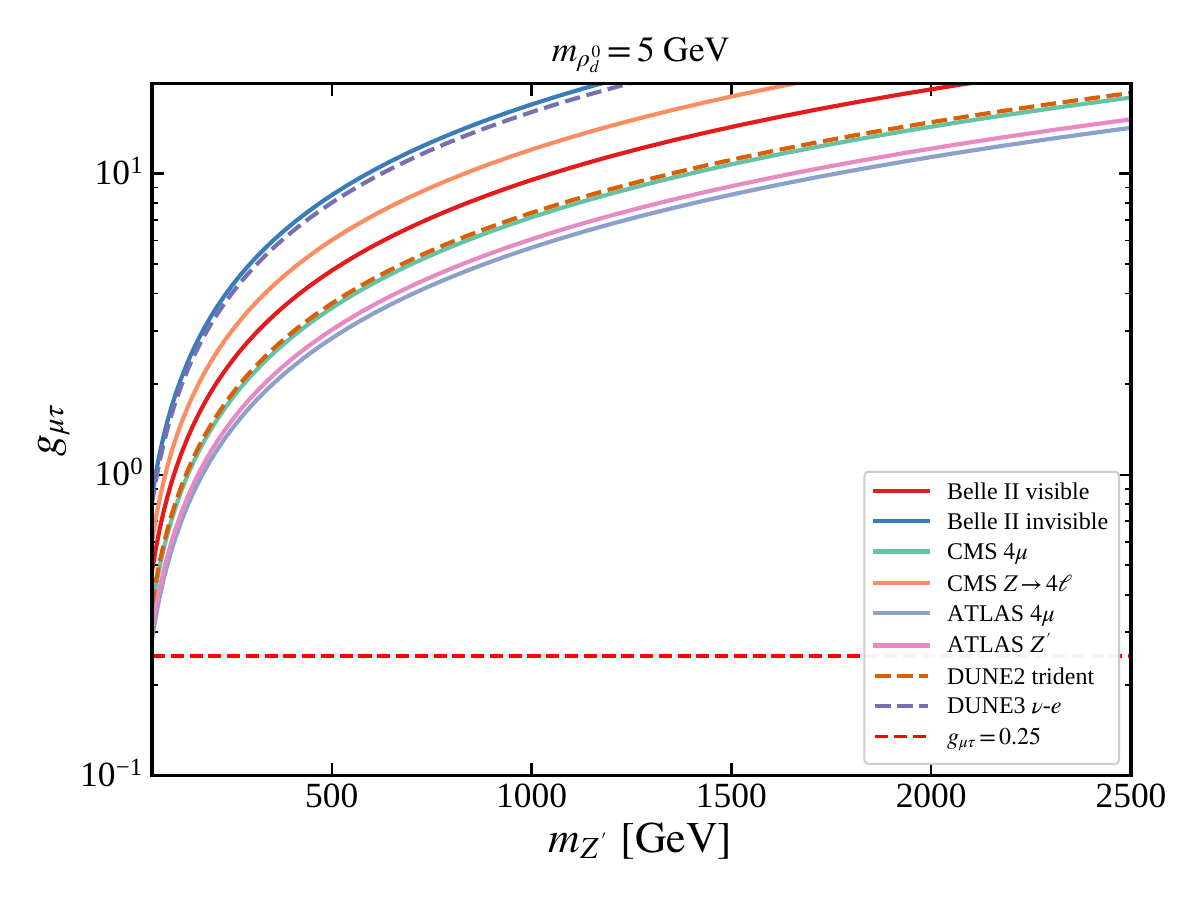} \\[-0.2cm]
\multicolumn{2}{c}{\includegraphics[width=0.48\textwidth]{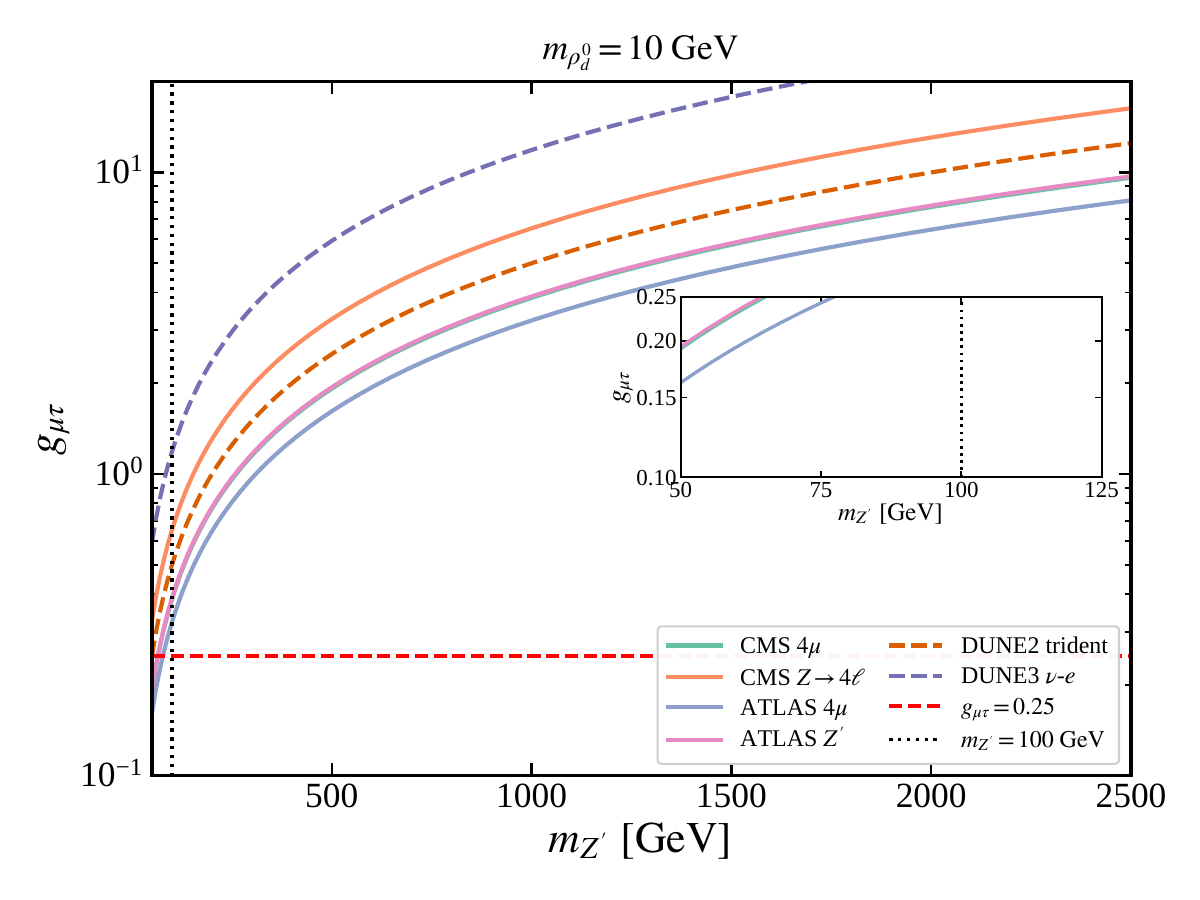}}
\end{tabular}
\caption{Existing constraints and projected sensitivities for
$m_{\rho_d^0}=0.2,\,1,\,3,\,5,$ and $10~\mathrm{GeV}$, obtained from
Eq.~\eqref{eq:map} at their original confidence levels.
Regions above the curves are excluded by existing searches or can be probed by future ones.
The red dashed line marks the kinetic-mixing boundary $g_{\mu\tau}=0.25$; curves above this line lie outside the EFT validity regime and are shown only for illustration.
The vertical dotted line indicates the lower bound $m_{Z'}=100~\mathrm{GeV}$ for $m_{\rho_d^0}=10~\mathrm{GeV}$.}
\label{fig:beam_dump_exclusion_plot}
\end{figure}

The projections of resulting limits are shown in
Fig.~\ref{fig:beam_dump_exclusion_plot}.
The suppression of $g_{\rho\ell}$ by
$m_{\rho_d}^2/m_{Z'}^2$ makes these light meson searches
relatively weak probes of the parameter space considered here.
At fixed $m_{\rho_d}$, Eq.~\eqref{eq:map} implies that the
coupling limits scale linearly with $m_{Z'}$.
Within the mediator mass ranges considered here, only the
NA64 post-LS4 projection for $m_{\rho_d}=1~\mathrm{GeV}$
reaches $g_{\mu\tau}<0.25$, at the low end of the mediator
mass range.
All other curves remain above this coupling range within the adopted mass ranges. 

\subsection{Phenomenology of dark pion dark matter}\label{sec:relic_density}

We calculate the relic density of the stable dark pions and compare the
parameters giving $0.108\leq\Omega_{\pi_d}h^2\leq0.132$ with the reach of
the muon collider and fixed-target searches discussed above. The heavier
charged $\rho_d^\pm$ are Boltzmann suppressed relative to the dark pions at low
temperatures~\cite{Berlin:2018tvf,DAgnolo:2015ujb,Li:2019ulz}. Following Ref.~\cite{Bernreuther:2019pfb}, we neglect their
contribution to the dark matter density today.
The scan fixes $g=5$ and varies $m_{Z'}$, $g_{\mu\tau}$,
and $r=m_{\rho_d}/m_{\pi_d}$.
The calculation assumes that the dark mesons and the SM bath share a temperature $T$ during freeze-out. For $1<r<2$, decays and inverse decays maintain $\rho_d^0$ in equilibrium with the SM, while dark strong interactions keep $\rho_d^\pm$ in equilibrium with $\rho_d^0$~\cite{Bernreuther:2019pfb}. 
Rapid interconversion among the three degenerate dark pion states gives
them equal densities, so we evolve their total number density $n_{\pi_d}$.
We have verified that the interconversion rate $\Gamma_{\rm conv}$ remains
much larger than the Hubble expansion rate $H$ even after freeze-out.

\begin{figure}[htbp]
\centering
\includegraphics[width=.90\linewidth]{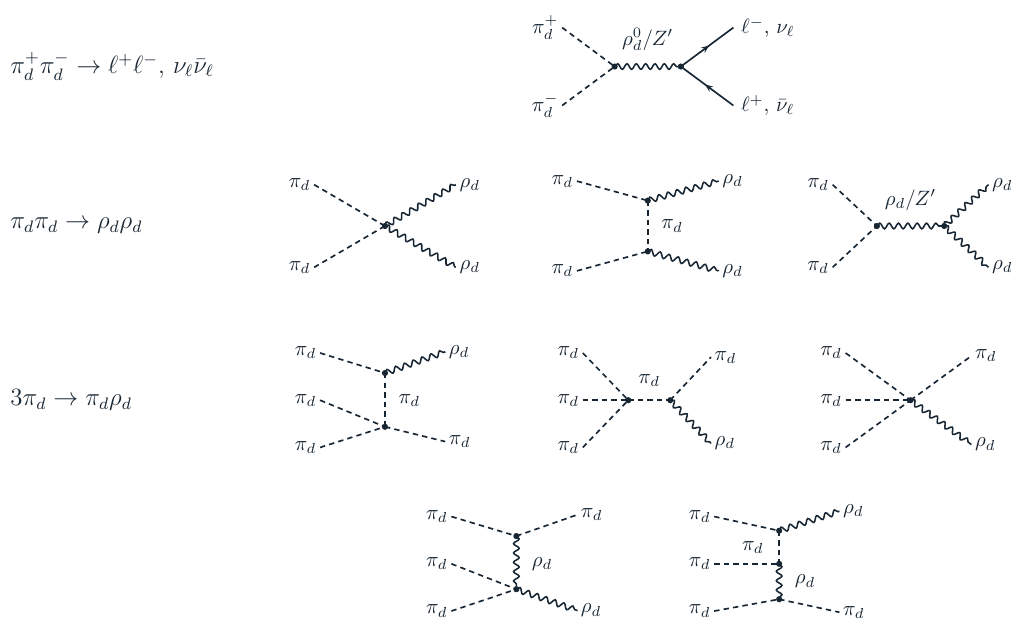}
\caption{Representative Feynman diagrams for the three reactions of dark pions annihilation processes.} 
\label{fig:relic_reactions}
\end{figure}

The two-body reactions are
$\pi_d^+\pi_d^-\leftrightarrow\ell^+\ell^-,\,\nu_\ell\bar\nu_\ell$ (direct annihilation) and
$\pi_d\pi_d\leftrightarrow\rho_d\rho_d$ (forbidden annihilation),
where $\ell=\mu,\tau$.
The $3\to2$ reaction, $3\pi_d\leftrightarrow\pi_d\rho_d$, is included for $1<r<2$.
Figure~\ref{fig:relic_reactions} shows representative Feynman diagrams for dark pions annihilation processes. 
CalcHEP~\cite{Belyaev:2012qa} generates the tree-level
matrix elements for the two-body reactions.
We calculate the relic density with micrOMEGAs~7.1.4~\cite{Belanger:2026asz} by solving Eq.~\eqref{eq:dark_pion_yield_boltzmann} including the reactions listed above. In addition, we calculate the $3\to2$ rate at leading nonrelativistic order following the approach of Ref.~\cite{Bernreuther:2023kcg}. The squared amplitude is derived from the dark meson Lagrangian in Eq.~\eqref{eq:dark_meson_eft}, as described in Appendix~\ref{sec:rdapp}. 

With $x=m_{\pi_d}/T$ and $Y_{\pi_d}=n_{\pi_d}/s$, where $s$ is the entropy density, the total dark pion yield obeys
\begin{equation}
\frac{dY_{\pi_d}}{d\ln x}
=-\frac{s}{\widetilde H}
\bigl[Y_{\pi_d}^2-(Y_{\pi_d}^{\mathrm{eq}})^2\bigr]\left[
\langle\sigma v\rangle_{\mathrm{dir,eff}}
+\langle\sigma v\rangle_{\mathrm{forb,eff}}
+n_{\pi_d}\langle\sigma v^2\rangle_{3\to2,\mathrm{eff}}\right],
\label{eq:dark_pion_yield_boltzmann}
\end{equation}
where $H$ is the Hubble rate, $\widetilde H=d\ln x/dt=H[1+\tfrac13 d\ln h_{\mathrm{eff}}/d\ln T]^{-1}$
and $h_{\mathrm{eff}}$ counts the SM entropy degrees of freedom.
Appendix~\ref{sec:rdapp} gives the expressions for the three reaction rates.
The final yield $Y_{\pi_d}(\infty)$ gives the present relic density $\Omega_{\pi_d}h^2=m_{\pi_d}s_0Y_{\pi_d}(\infty)/(\rho_{\mathrm{crit}}/h^2)$,
where $s_0$ and $\rho_{\mathrm{crit}}$ are the entropy density
and the critical density today. 

\begin{figure}[htbp]
\centering
\includegraphics[width=0.48\textwidth]{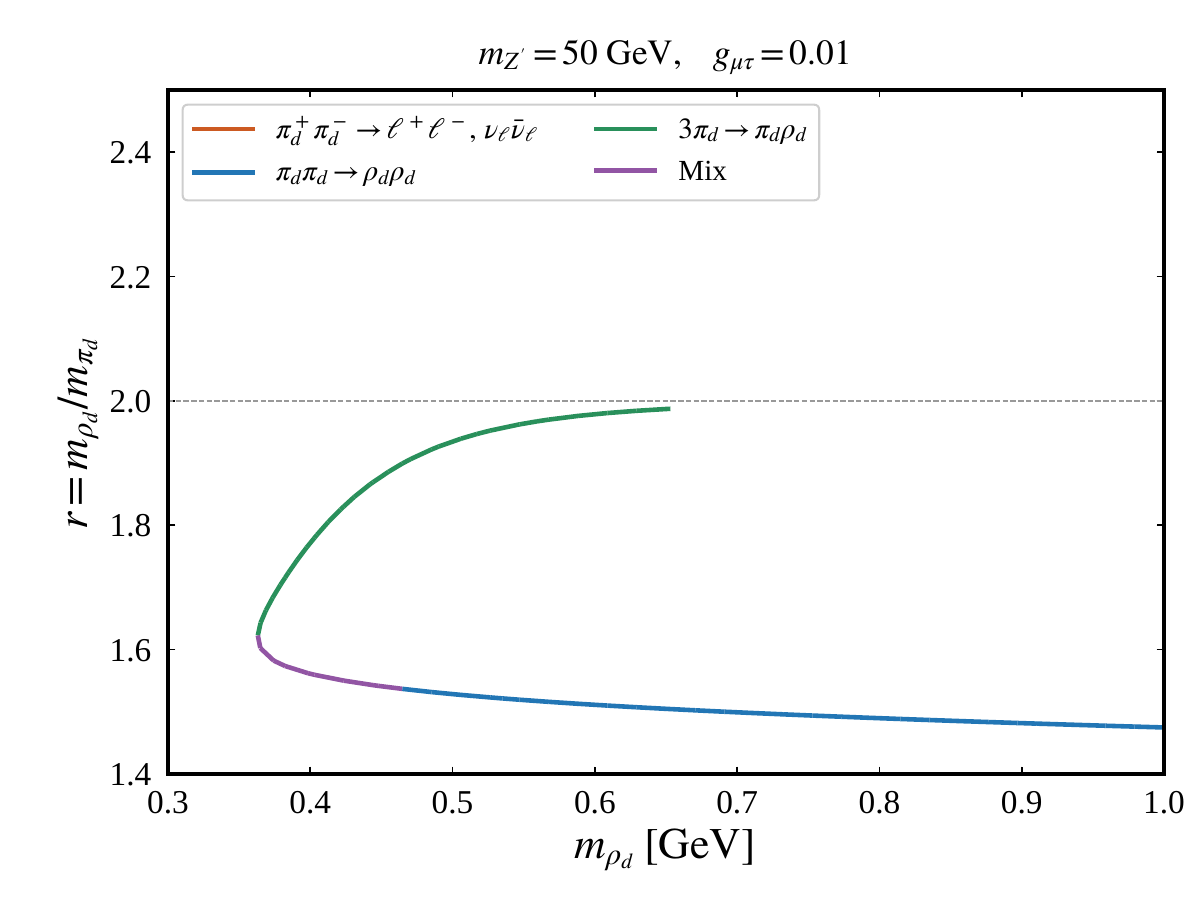}
\hfill
\includegraphics[width=0.48\textwidth]{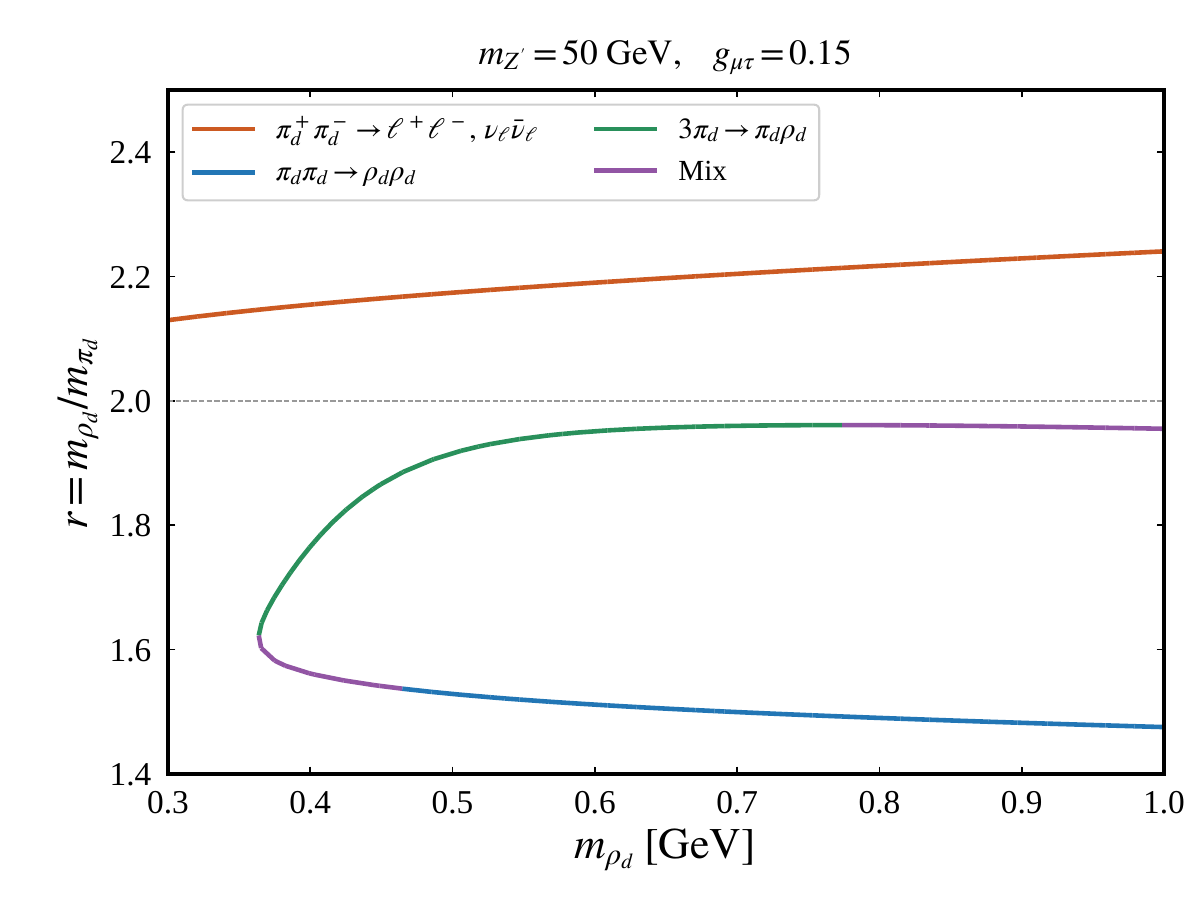}
\par\vspace{-0.2cm}
\includegraphics[width=0.48\textwidth]{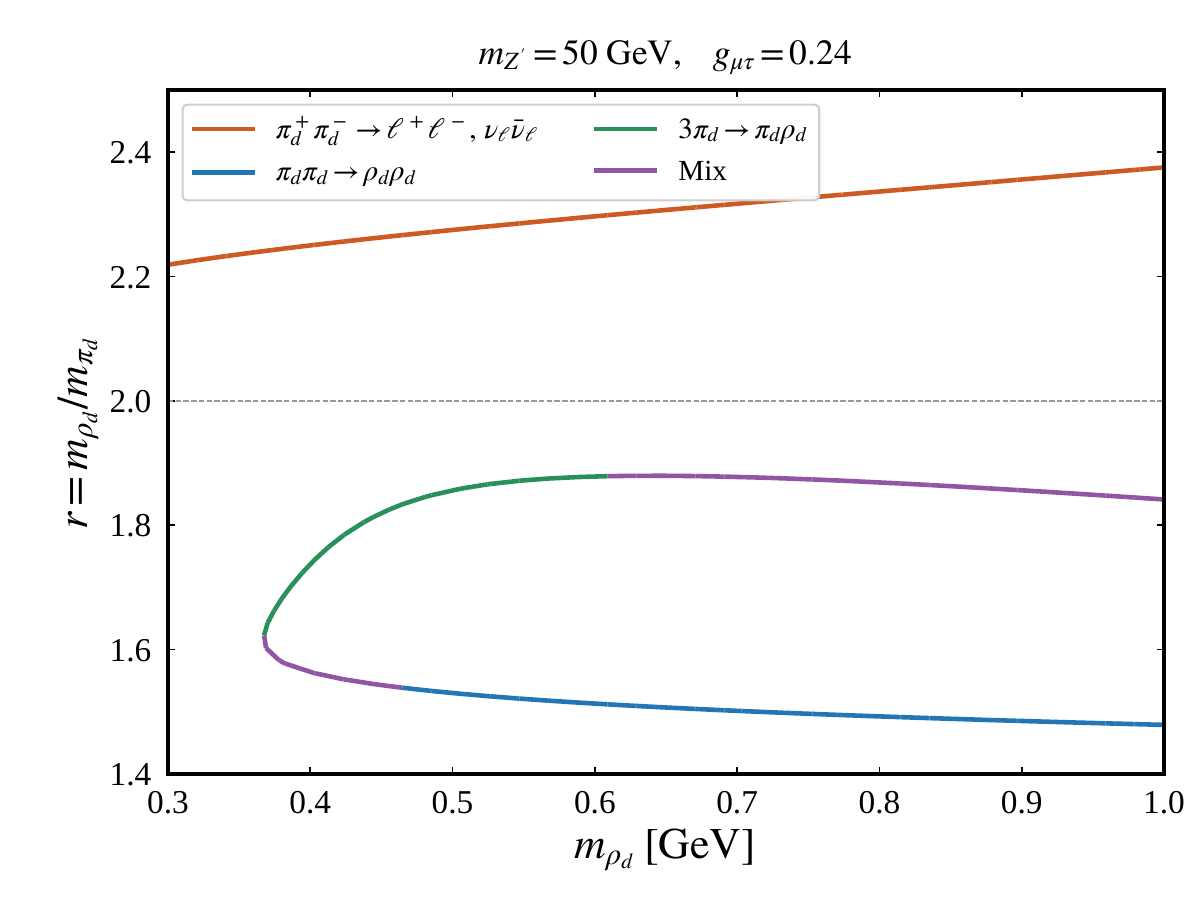}
\hfill
\includegraphics[width=0.48\textwidth]{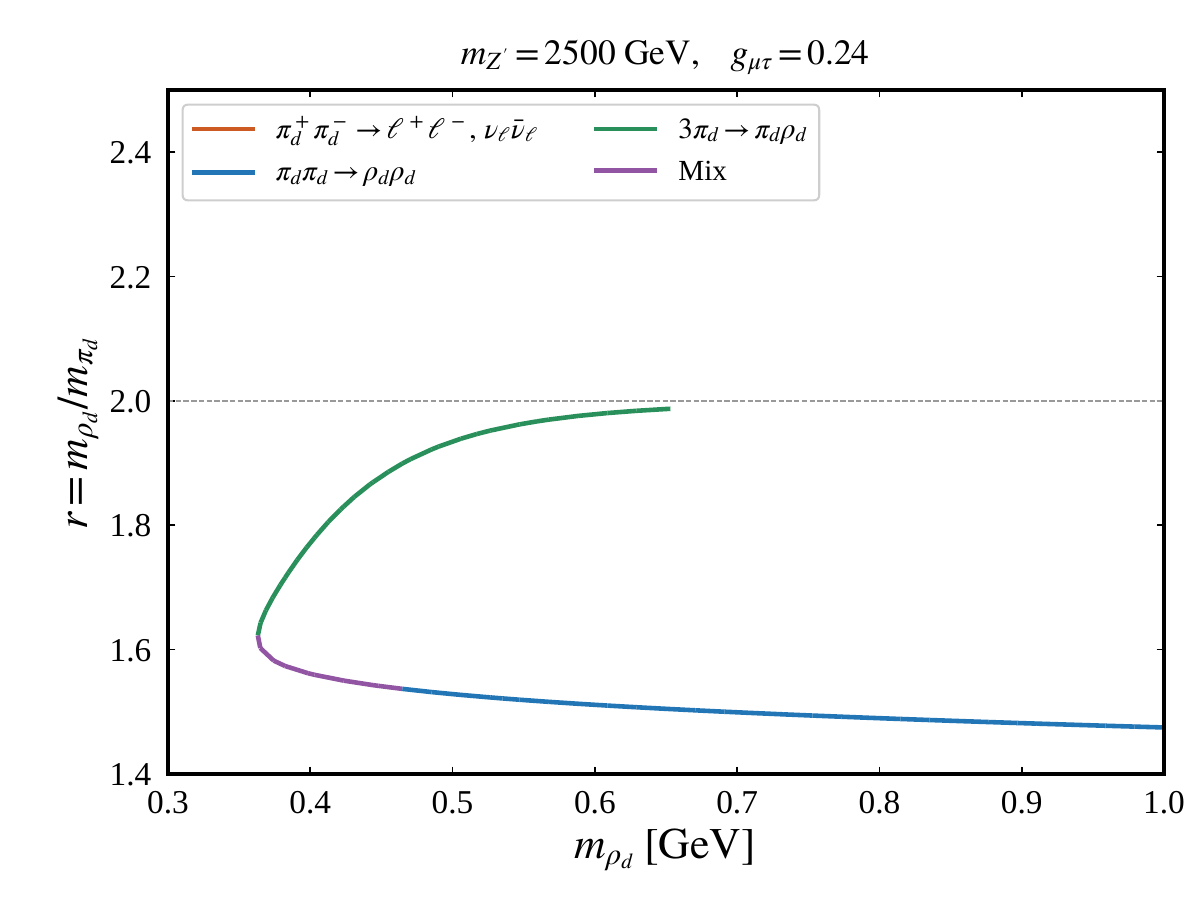}
\caption{Contours of $\Omega_{\pi_d}h^2=0.12$ in the $(m_{\rho_d},r)$ plane for $g=5$.
The colors identify the process responsible for at least $80\%$ of the net dark pion
depletion at $T_*$, with the remaining segments labeled \textit{Mix}. In the upper panels, 
$m_{Z'}=50~\mathrm{GeV}$ and $g_{\mu\tau}=0.01$ (left) or $0.15$ (right). In the lower
panels, $g_{\mu\tau}=0.24$ and $m_{Z'}=50~\mathrm{GeV}$ (left) or $2500~\mathrm{GeV}$
(right). The horizontal dashed line marks $r=2$.}
\label{fig:relic_low_mass}
\end{figure}

In Fig.~\ref{fig:relic_low_mass}, each curve gives the values of $m_{\rho_d}$ and $r$ that reproduce $\Omega_{\pi_d}h^2=0.12$~\cite{Planck:2018vyg}. Its color indicates which reaction dominates at freeze-out. We compare all
parameter points at the same departure from equilibrium, defining $T_*$
by $Y_{\pi_d}(T_*)/Y_{\pi_d}^{\mathrm{eq}}(T_*)=2.5$.
The three terms in the last bracket of Eq.~\eqref{eq:dark_pion_yield_boltzmann} have the same prefactor. At $T_*$, dividing each term by their sum gives its share of the net decrease in the dark pion yield. For direct annihilation, this gives
\begin{equation}
F_{\mathrm{dir}}(T_*)=
\left.\frac{\langle\sigma v\rangle_{\mathrm{dir,eff}}}
{\langle\sigma v\rangle_{\mathrm{dir,eff}}
 +\langle\sigma v\rangle_{\mathrm{forb,eff}}
 +n_{\pi_d}\langle\sigma v^2\rangle_{3\to2,\mathrm{eff}}}
\right|_{T_*}.
\label{eq:relic_fraction}
\end{equation}
The other two fractions use the corresponding terms in the denominator as their
numerators. The extra factor $n_{\pi_d}$ in the three-body term comes from
the third incoming dark pion. We label a contour segment by the dominant reaction if its fraction is at least 80\%. If no single reaction reaches this
threshold, the segment is labeled as ``\textit{Mix}''. 

Figure~\ref{fig:relic_low_mass} compares the effects of varying $g_{\mu\tau}$ at fixed $m_{Z'}$ and varying $m_{Z'}$ at fixed $g_{\mu\tau}$. For $m_{Z'}=50~\mathrm{GeV}$ and $g_{\mu\tau}=0.01$ (upper left), forbidden annihilation dominates the lower branch. As $m_{\rho_d}$ increases, this branch shifts to smaller $r$, where the suppression factor $e^{-2(r-1)x}$ is weaker~\cite{Bernreuther:2019pfb}. On the upper branch, $r$ approaches 2 from below, enhancing the $3\to2$ rate as the exchanged dark pion approaches its mass shell~\cite{Bernreuther:2023kcg}.
Increasing $g_{\mu\tau}$ to $0.15$ (upper right) strengthens direct annihilation. It competes with the $3\to2$ reaction on the upper branch, which flattens below $r=2$, and dominates a separate branch at $r>2$.
At $g_{\mu\tau}=0.24$ (lower left), direct annihilation competes with the $3\to2$ reaction at smaller $m_{\rho_d}$ than in the upper right panel. The upper branch bends toward smaller $r$ as $m_{\rho_d}$ increases, while forbidden annihilation still dominates the lower branch.
At the same coupling but with $m_{Z'}=2500~\mathrm{GeV}$ (lower right), the heavier $Z'$ weakens the coupling of $\rho_d^0$ to leptons and suppresses direct annihilation. The two branches at $r<2$ closely follow those in the upper left panel, and the scan gives no solution at $r>2$ in the mass range shown. 

\begin{figure}[htbp]
\centering
\includegraphics[width=0.48\textwidth]{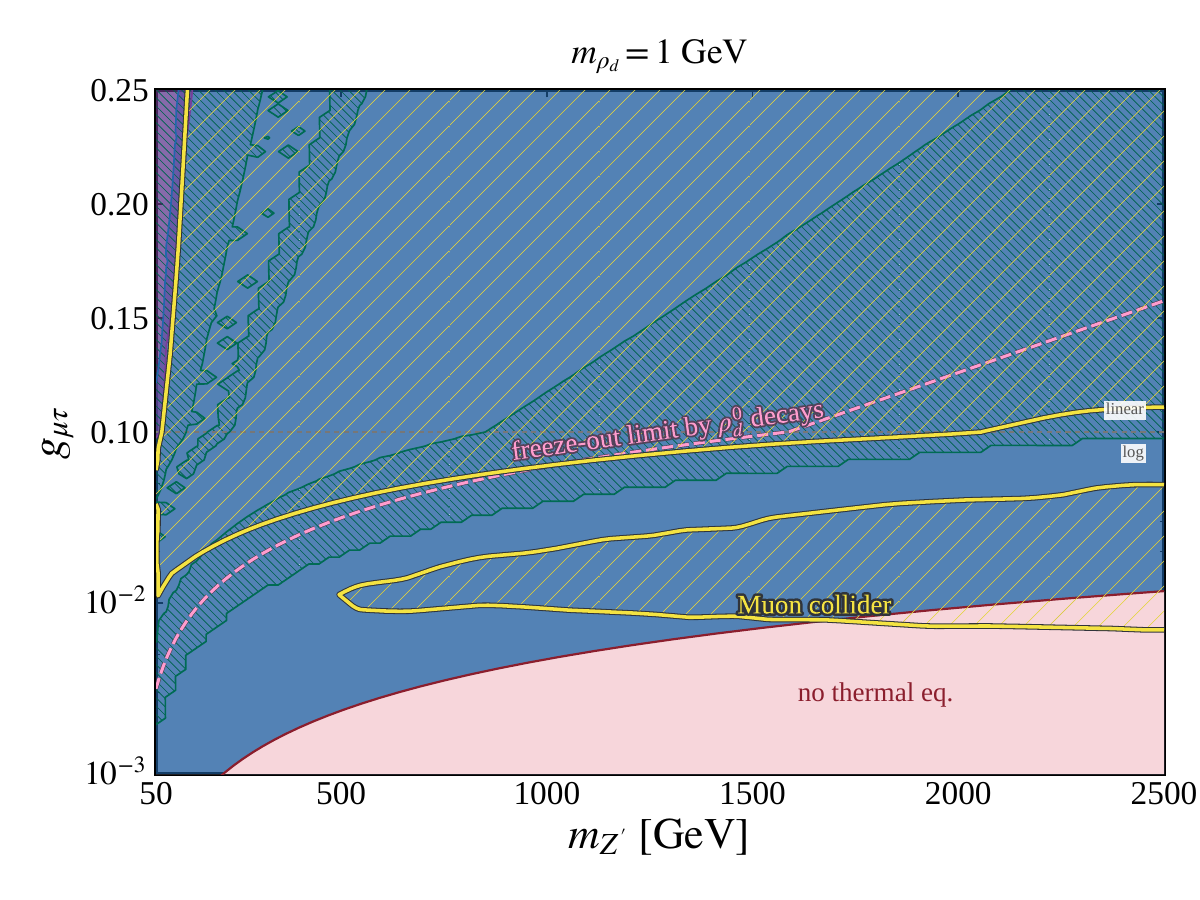}
\hfill
\includegraphics[width=0.48\textwidth]{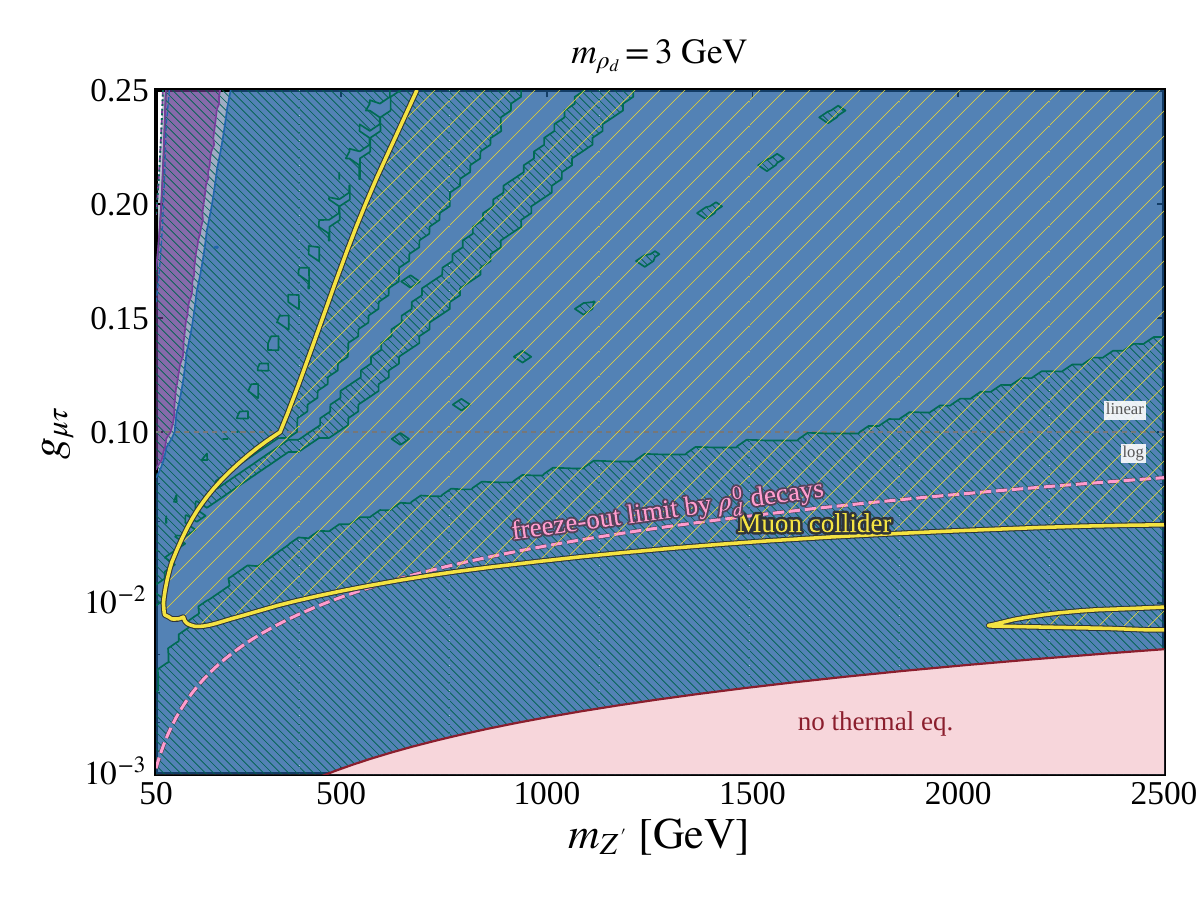}
\par\vspace{-0.2cm}
\includegraphics[width=0.48\textwidth]{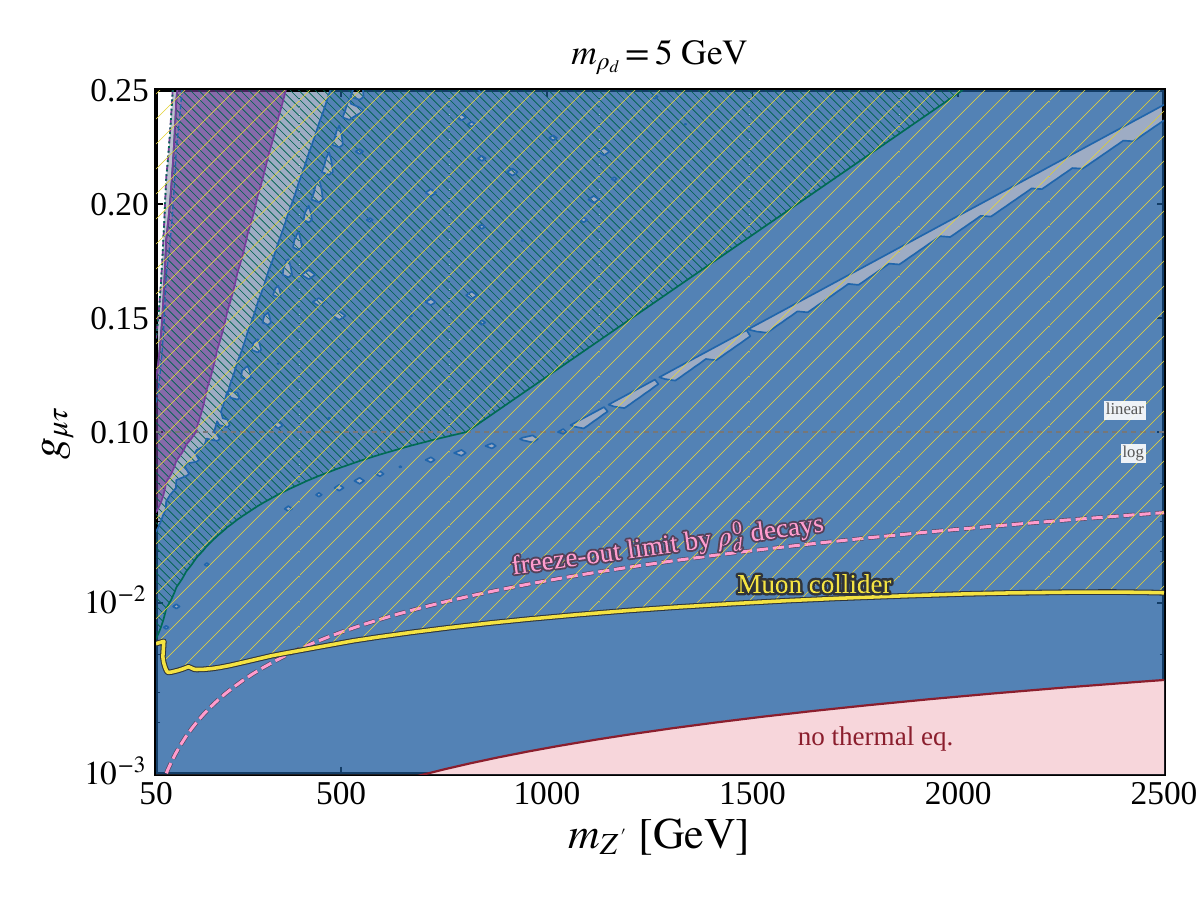}
\hfill
\includegraphics[width=0.48\textwidth]{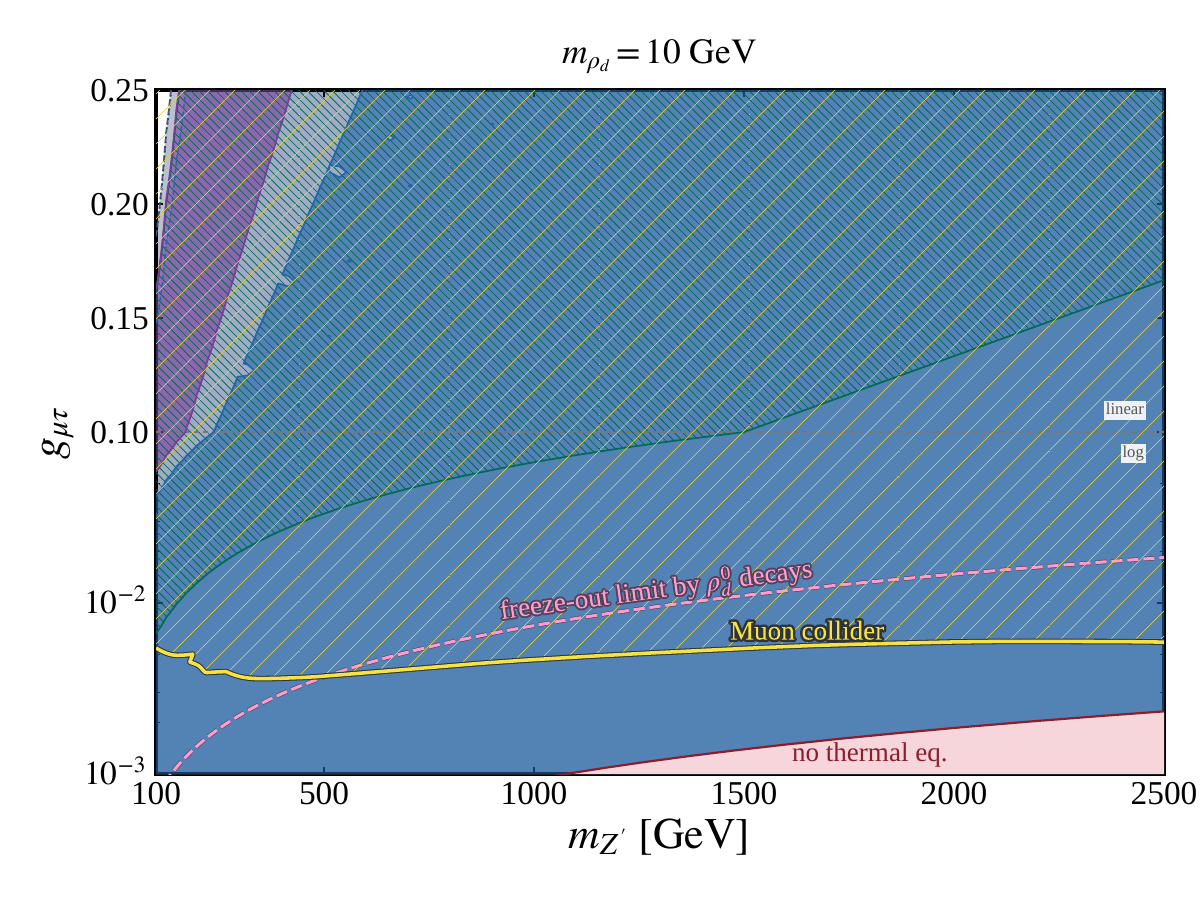}
\par
\includegraphics[width=\textwidth]{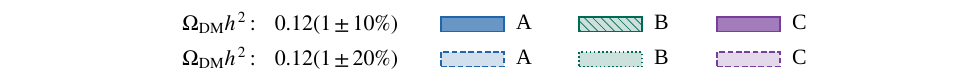}
\caption{Relic abundance and projected muon collider reach in the $(m_{Z'},g_{\mu\tau})$
plane for mass ratios A, B, and C. The panels show
$m_{\rho_d}=1,\,3,\,5,\,10~\mathrm{GeV}$ from left to right and top to bottom. The solid
boundaries enclose the $0.12(1\pm10\%)$ abundance window, and the lighter regions show
the $0.12(1\pm20\%)$ window. For benchmark A, the dark red curve bounds the region with $\Gamma_{\mathrm{SM}}<H(T_*)$ and the pale pink dashed curve gives the freeze-out limit from $\rho_d^0$ decays. The yellow hatching shows the projected muon collider reach for $r=1.5$ from Sec.~\ref{sec:muc}.
The vertical axis is logarithmic from $10^{-3}$ to $0.10$ and linear from $0.10$ to $0.25$. The horizontal dashed guide marks the transition at $0.10$.}
\label{fig:relic_abc}
\end{figure}

Figure~\ref{fig:relic_abc} shows the portal parameters that reproduce the relic
abundance on the forbidden annihilation branch. For each of the four masses we take
three nearby ratios, $r_A<r_B<r_C$, listed in Table~\ref{tab:abc_mass_ratios} in Appendix~\ref{sec:rdapp}.
The dark red curve marks $\Gamma_{\mathrm{SM}}=H(T_*)$, where $\Gamma_{\mathrm{SM}}$ is the $\rho_d^0$ decay width into SM states. In the light red region below it, the decays are too slow to maintain equilibrium with the SM. The pale pink dashed curve marks the stronger condition $(n_{\rho_d^0}^{\rm eq}/n_{\pi_d}^{\rm eq})\Gamma_{\mathrm{SM}}=H$ at $T_*$. Below this curve, $\rho_d^0$ decays can limit dark pion depletion by forbidden annihilation~\cite{Bernreuther:2019pfb}. Both curves use benchmark A.

For weak portal coupling, $\Omega_{\pi_d}h^2$ for the benchmark A is close to $0.108$, the lower limit of the $10\%$ window $[0.108,0.132]$. Increasing $g_{\mu\tau}$ or decreasing $m_{Z'}$ strengthens direct annihilation and can lower the abundance below $0.108$. The larger mass ratios for benchmarks B and C suppress forbidden annihilation, giving abundances near $0.132$ at weak coupling. At the upper left point of the $m_{\rho_d}=1~\mathrm{GeV}$ panel ($m_{Z'}=50~\mathrm{GeV}$, $g_{\mu\tau}\simeq0.25$), forbidden annihilation still dominates pion depletion at $T_*$ for benchmarks B and C.
Direct annihilation lowers both abundances to about $0.12$ at this point. At the same $m_{Z'}$ and $g_{\mu\tau}$, direct annihilation is stronger for heavier dark mesons and can lower $\Omega_{\pi_d}h^2$ below $0.108$. Some white gaps enclosed by the $10\%$ contours are sensitive to the temperature spacing used for the two-body rates.
For $m_{\rho_d}=1~\mathrm{GeV}$, all scanned points for benchmarks A, B, and C lie within the $20\%$ window, $0.096\leq\Omega_{\pi_d}h^2\leq0.144$. For $m_{\rho_d}=3,\ 5,$ and $10~\mathrm{GeV}$, the only points outside this window lie at low $m_{Z'}$ and large $g_{\mu\tau}$, where direct annihilation lowers $\Omega_{\pi_d}h^2$ below $0.096$. 

For the comparison of collider searches in Fig.~\ref{fig:relic_abc}, we select points with $0.108\leq\Omega_{\pi_d}h^2\leq0.132$ that lie above both the dark red solid line and the pale pink dashed line in the same panel. At $m_{\rho_d}=1~\mathrm{GeV}$, the projected muon collider searches cover most points for benchmarks A and B and very few for benchmark C. At $3~\mathrm{GeV}$, they cover most for benchmark A, just over half for benchmark B and none for benchmark C. At both $m_{\rho_d}=5$ and $10~\mathrm{GeV}$, they cover nearly all points for benchmark A and all points for benchmarks B and C. 
For all four masses, some selected points at low $m_{Z'}$ and small $g_{\mu\tau}$ lie outside the collider reach. At $m_{\rho_d}=1$ and $3~\mathrm{GeV}$, the uncovered region also extends to larger $g_{\mu\tau}$. For $m_{\rho_d}=1~\mathrm{GeV}$, the invisible decay $\rho_d^0\to\nu_\ell\bar\nu_\ell$ allows NA64$\mu$ to probe part of this region. Its post-LS4 projection covers additional points for both benchmarks B and C at $g_{\mu\tau}\gtrsim0.1$ and $50\lesssim m_{Z'}/\mathrm{GeV}\lesssim79$ (Fig.~\ref{fig:beam_dump_exclusion_plot})~\cite{NA64:2024nwj}.

In $\mu^+\mu^-\to\gamma Z'$, the $Z'$ can also decay directly to $\mu^+\mu^-$, $\tau^+\tau^-$, $\nu_\mu\bar\nu_\mu$, or $\nu_\tau\bar\nu_\tau$. At large $g_{\mu\tau}$, the higher production cross section can partly offset the small branching fractions to these final states. Searches for a photon accompanied by a muon pair, a tau pair, or missing transverse momentum could therefore exclude some of the large-$g_{\mu\tau}$ relic-density solutions outside the projected dark shower reach. 
Additionally, the projected dark shower limits also depend on the shower simulation. At all six benchmarks in Table~\ref{tab:rho_pythia_versions} of Appendix~\ref{app:dark_quark_mass}, Pythia~8.318 produces more $\rho_d^0$ mesons per event than Pythia~8.312. With more opportunities for visible decays, searches requiring several leptons or displaced vertices could exclude a larger region of parameter space. 

\begin{figure}[!t]
\centering
\includegraphics[width=0.48\textwidth]{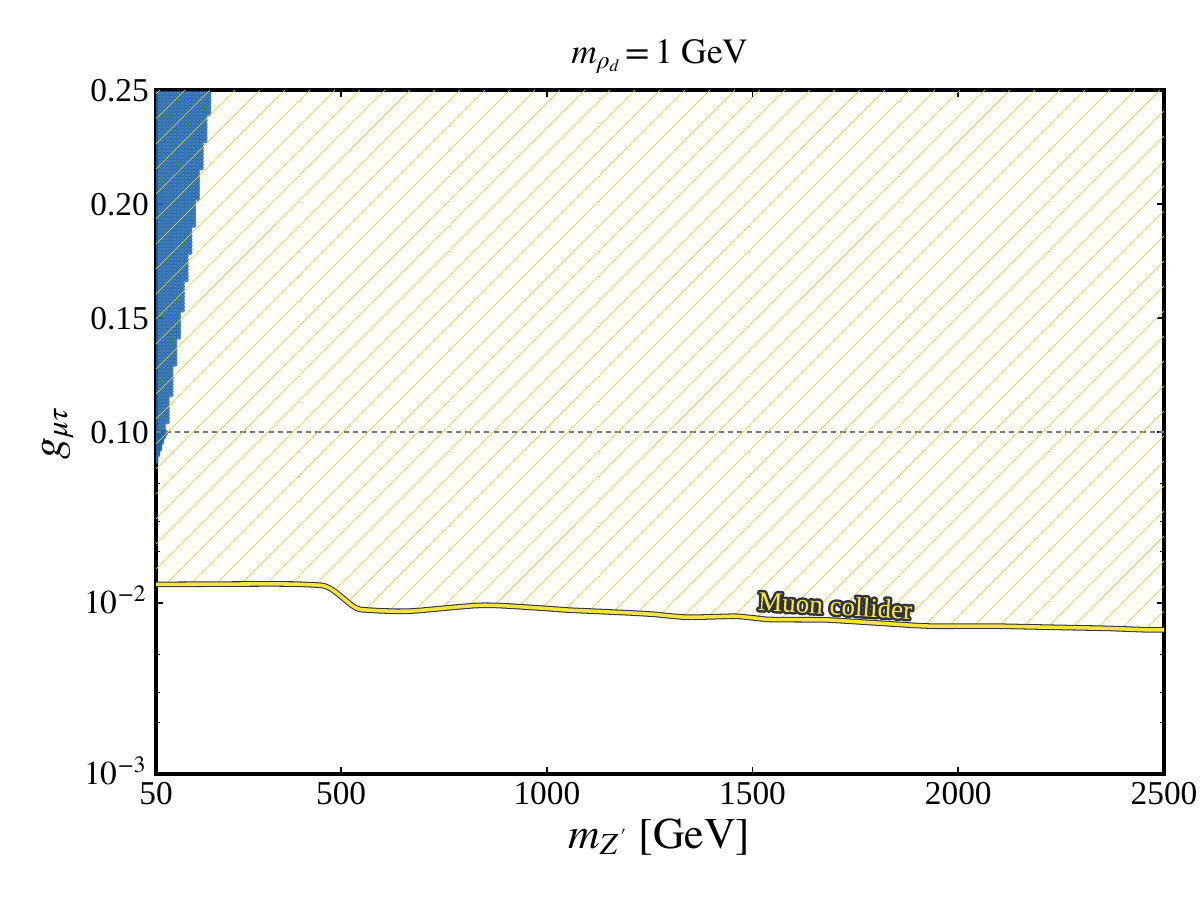}
\hfill
\includegraphics[width=0.48\textwidth]{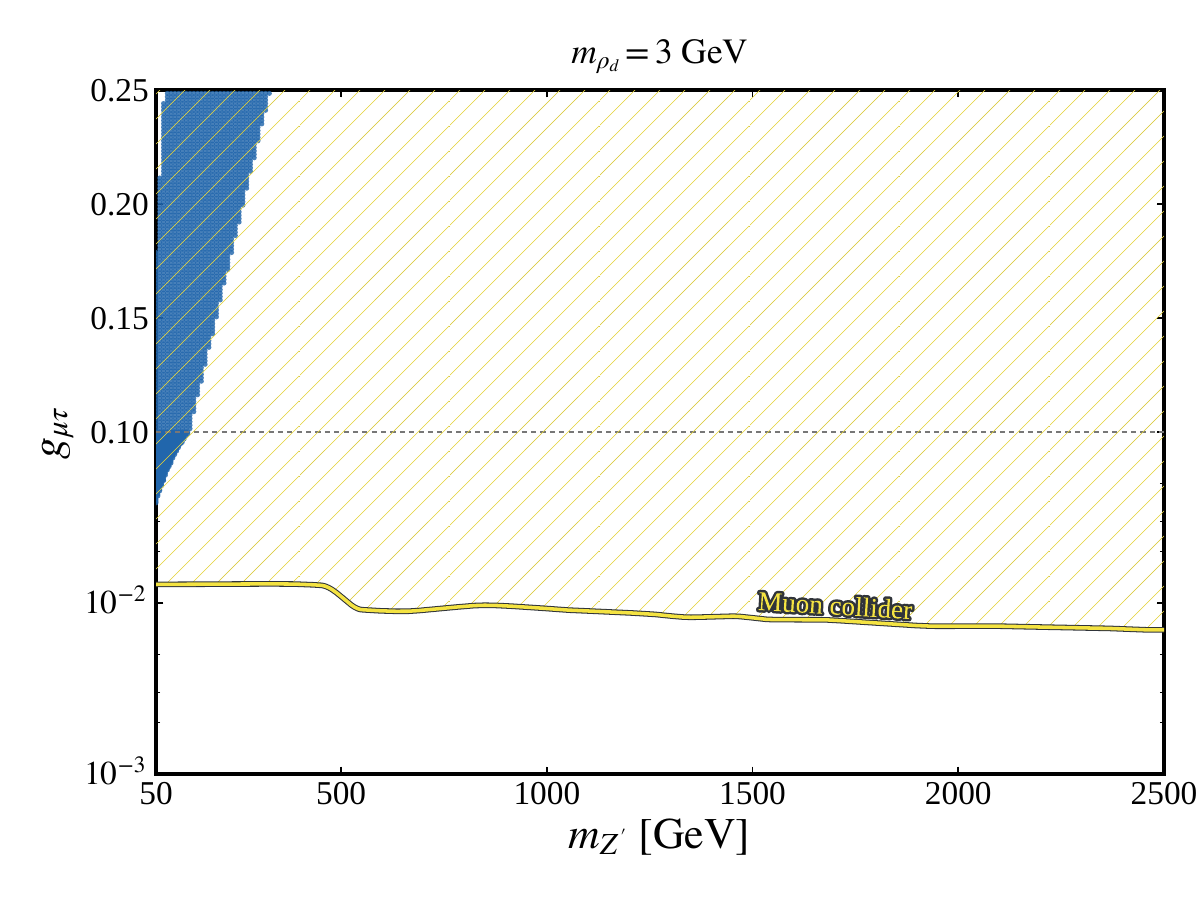}
\par
\includegraphics[width=0.48\textwidth]{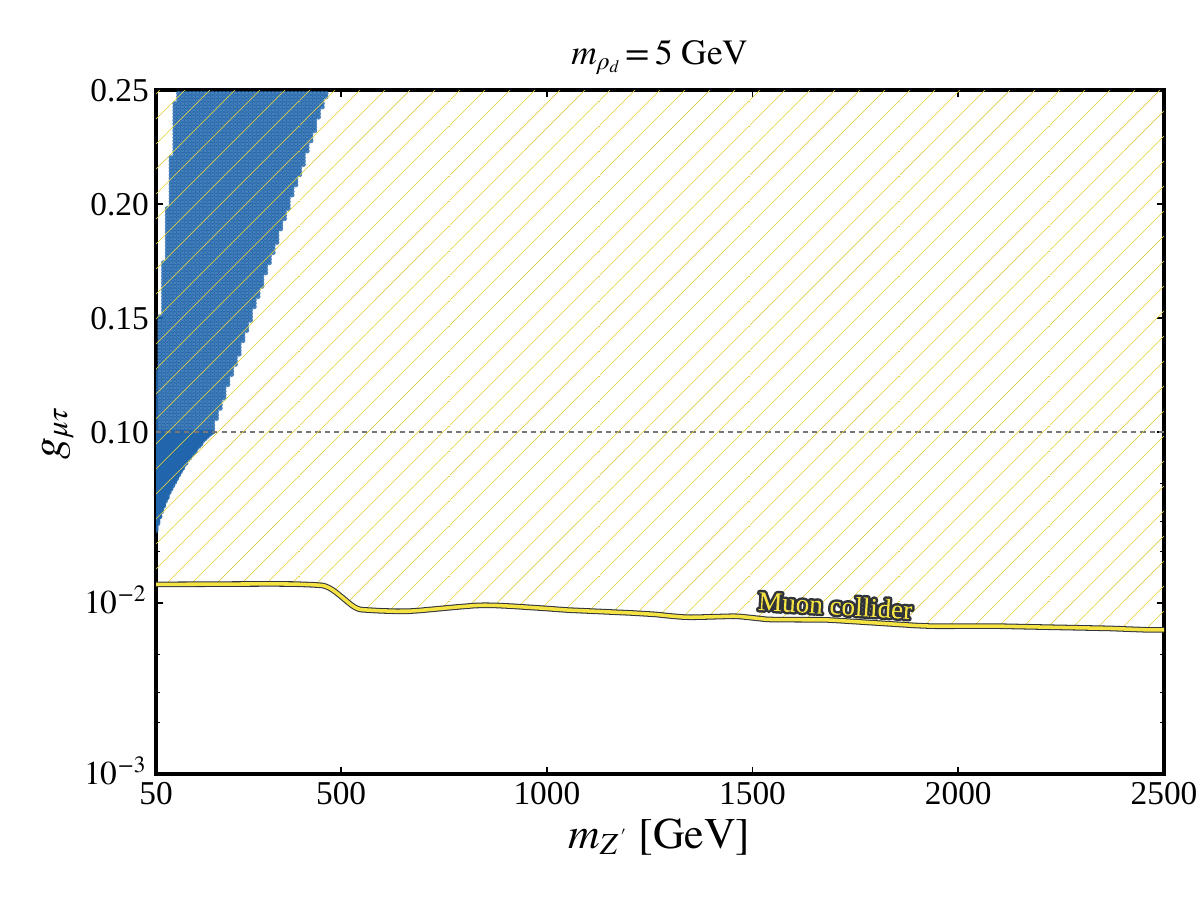}
\hfill
\includegraphics[width=0.48\textwidth]{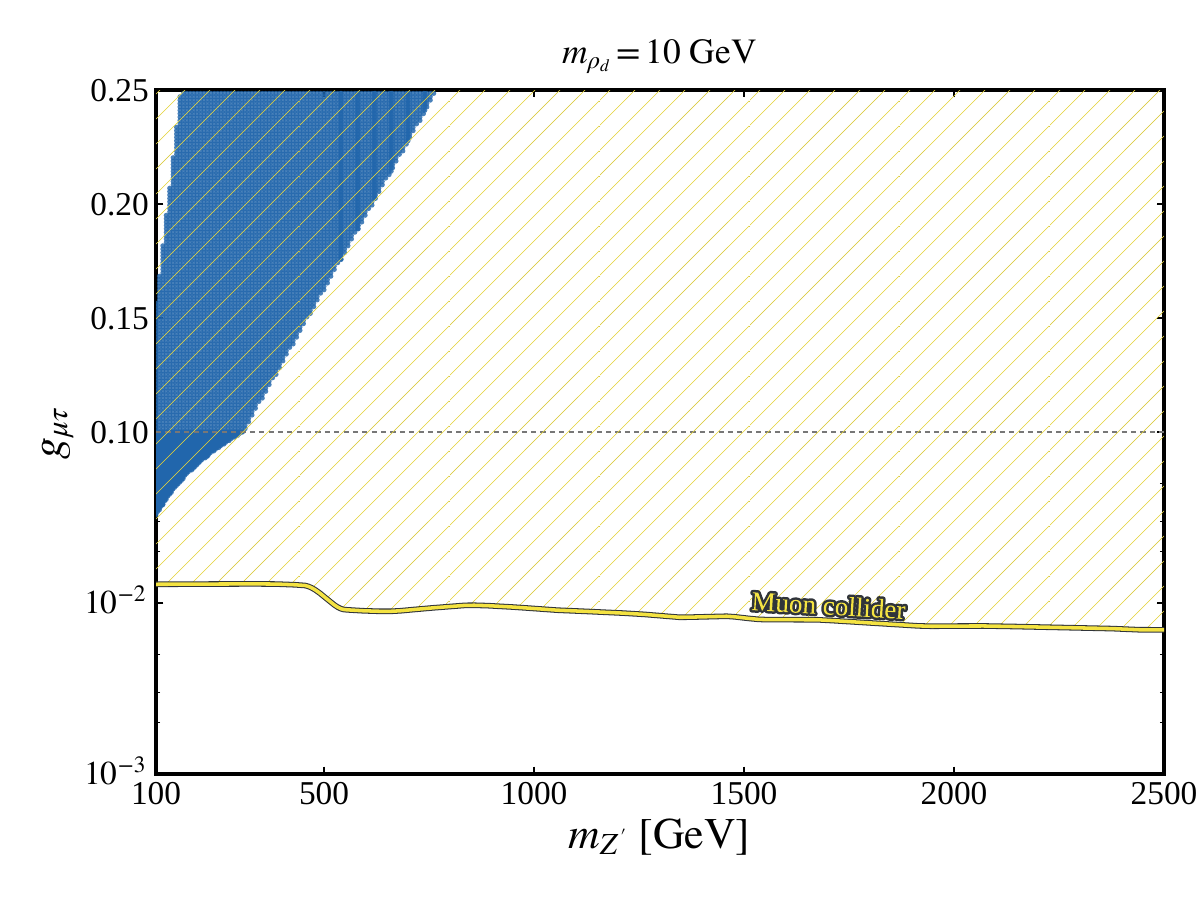}
\par
\includegraphics[width=\textwidth]{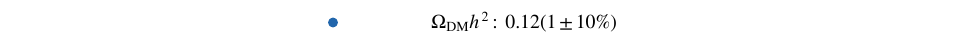}
\caption{Relic abundance scan for $2.1\leq r\leq2.5$.
Blue points reproduce the observed relic abundance
within $10\%$ for at least one sampled value of $r$.
The yellow line marks the lower boundary of the
monophoton reach for fully invisible final states.
The panel ordering and vertical axes are the same as
in Fig.~\ref{fig:relic_abc}.}
\label{fig:relic_over2}
\end{figure}

Figure~\ref{fig:relic_over2} shows where direct annihilation gives the observed abundance for $2.1\leq r\leq2.5$. Each blue point has at least one sampled $r$ for which $0.108\leq\Omega_{\pi_d}h^2\leq0.132$. In this scan, only the two-body reactions are included, and forbidden annihilation is strongly suppressed. 
In the blue region, elastic scattering of $\pi_d^\pm$
off SM leptons (including neutrinos), together with
rapid interconversion among dark pions, helps maintain
kinetic equilibrium between the dark sector
and the SM thermal bath around freeze-out~\cite{Gondolo:2016mrz,Binder:2017rgn}.
At fixed $g_{\mu\tau}$, a lighter $Z'$ enhances direct annihilation and lowers the abundance. Along the upper edge of the $m_{\rho_d}=3~\mathrm{GeV}$ panel, all sampled $r$ give $\Omega_{\pi_d}h^2<0.108$ at $m_{Z'}=50~\mathrm{GeV}$ and $\Omega_{\pi_d}h^2>0.132$ at $2500~\mathrm{GeV}$. Across the four panels, increasing $m_{\rho_d}$ strengthens direct annihilation at the same portal parameters, so the abundance window extends to larger $m_{Z'}$. For $m_{\rho_d}=1,3,5$, and $10~\mathrm{GeV}$, all blue points lie within the projected monophoton reach of the fully invisible benchmark.

Following Ref.~\cite{Bernreuther:2019pfb}, we consider all allowed dark pion self-scattering channels and obtain
\begin{equation}
\frac{\sigma_{\rm self}}{m_{\pi_d}}
=
\frac{45}{128\pi}
\frac{m_{\pi_d}}{f^4_{\pi_d}}
=
\frac{45g^4}{32\pi r^4m_{\pi_d}^3}.
\label{eq:self_scattering_eff}
\end{equation}
For the GeV-scale dark pions considered in this work, $\sigma_{\rm self}/m_{\pi_d}\ll 1~{\rm cm^2/g}$, and thus astrophysical constraints on DM self-interactions are easily satisfied. However, this ratio can increase significantly in the sub-GeV mass regime. For example, taking $g=5$, $r=1.5$, and $m_{\rho_d}=0.2~\mathrm{GeV}$, we obtain $\sigma_{\rm self}/m_{\pi_d}\simeq 5.09~\mathrm{cm^2/g}$, which satisfies the conservative upper bound $\sigma_{\rm self}/m_{\pi_d}\lesssim 10~{\rm cm^2/g}$~\cite{Ho:2022erb}, but exceeds the more stringent Bullet Cluster bound of $\sigma_{\rm self}/m_{\pi_d}\lesssim 1~{\rm cm^2/g}$~\cite{Randall:2008ppe}, and may therefore be in tension with this constraint. Therefore, as can be seen from Eq.~\eqref{eq:self_scattering_eff}, lighter dark pions and smaller values of the mass ratio $m_{\rho_d}/m_{\pi_d}$ enhance DM self-interactions, making astrophysical constraints increasingly relevant in this region of parameter space. 

We next consider direct detection of dark matter. After the
$\rho_d^0$-$Z'$ mixing, the dark vector meson couples to the SM
muons, taus, and their corresponding neutrinos, but not directly
to electrons or quarks. Setting the tree-level kinetic mixing $\epsilon=0$,
$\pi_d$--$p$ scattering proceeds at one loop through
$\rho_d^0$--$\gamma$ kinetic mixing induced by muon
and tau loops (see Fig.~2 of Ref.~\cite{Hapitas:2021ilr}
for an analogous scattering diagram).
We neglect the $Z'$-exchange contribution since its
coupling to dark pions is suppressed by
$m_{\rho_d}^2/m_{Z'}^2$~\cite{Bernreuther:2019pfb}.


At leading order, the effective coupling of $\rho_d^0$ to the
charged leptons is given by
$g_{\rho\ell}$. 
The loop-induced kinetic mixing parameter is
\begin{equation}
\epsilon_0=\frac{e g_{\rho\ell}}{12\pi^2}\ln\frac{m_\tau^2}{m_\mu^2}.
\end{equation}
Following Refs.~\cite{Bernreuther:2019pfb,Hapitas:2021ilr,Kopp:2009et},
the effective dimension-six operator for $\pi_d$-$p$
scattering can be written as
\begin{equation}
\begin{aligned}
\mathcal O_p
&=
\frac{g e\epsilon_0}{m_{\rho_d}^2}
i\left[
\pi_d^+\partial_\mu\pi_d^-
-(\partial_\mu\pi_d^+)\pi_d^-
\right]\bar p\gamma^\mu p
\\
&=
\frac{10e^2g_{\mu\tau}^2}
{3\pi^2m_{Z'}^2}
\ln\frac{m_\tau}{m_\mu}
i\left[
\pi_d^+\partial_\mu\pi_d^-
-(\partial_\mu\pi_d^+)\pi_d^-
\right]\bar p\gamma^\mu p.
\end{aligned}
\end{equation}
The corresponding spin-independent (SI) $\pi_d$-$p$
scattering cross section is
\begin{equation}
\sigma_{\pi_dp}^{\rm SI}
=
\frac{100e^4g_{\mu\tau}^4\mu_{\pi_dp}^2}
{9\pi^5m_{Z'}^4}
\ln^2\frac{m_\tau}{m_\mu},
\end{equation}
where the reduced mass is defined as $\mu_{\pi_dp}=m_{\pi_d}m_p/(m_{\pi_d}+m_p)$. 
At leading order and in the zero-momentum-transfer limit,
the $\pi_d$-$n$ scattering vanishes,
as discussed in Ref.~\cite{Lao:2020inc}.
Since $m_{\pi_d}\gg m_e$ in this work, the $\pi_d$-$e$
scattering cross section is expected to be significantly
suppressed relative to the $\pi_d$-$p$ scattering cross
section due to the smaller reduced mass.
Therefore, we focus on $\pi_d$-$p$ scattering.
Moreover, the $\rho_d^0\pi_d^0\pi_d^0$ vertex is absent in the
effective interaction, and hence only the
$\pi_d^\pm$ contribute to proton scattering.
Assuming equal abundances of the three dark pion
components~\cite{Bernreuther:2019pfb}, we convert the DM-proton
cross section into an effective SI DM-nucleon cross section
for comparison with the limits reported by direct detection
experiments according to
\begin{equation}
\sigma_N^{\rm SI}
=
\frac{2}{3}
\left(\frac{Z_T}{A_T}\right)^2
\sigma_{\pi_dp}^{\rm SI},
\label{eq:sigma_N_conversion}
\end{equation}
where $Z_T$ and $A_T$ denote the proton number and mass number
of the target nucleus, respectively. 

\begin{figure*}[htbp]
    \centering
    \includegraphics[width=0.48\textwidth]
    {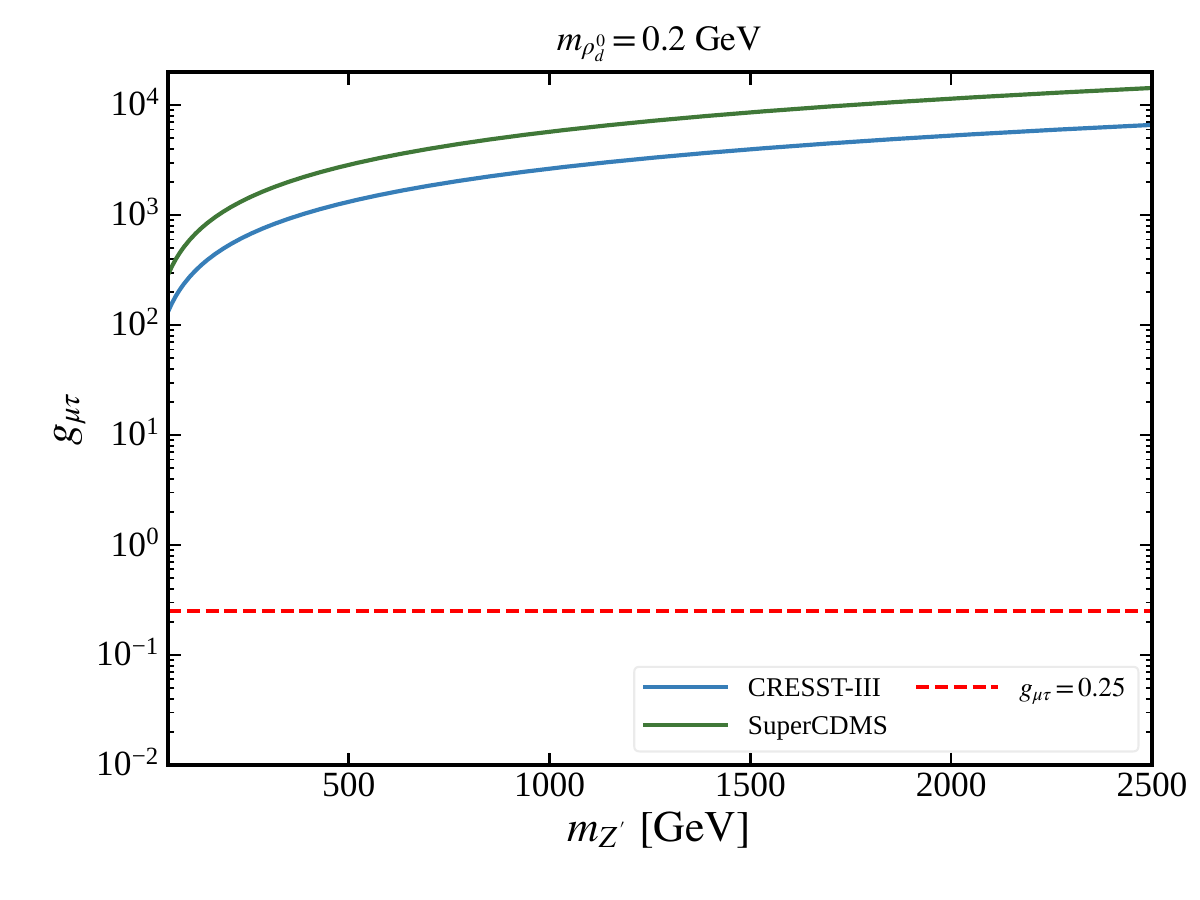}
    \hfill
    \includegraphics[width=0.48\textwidth]
    {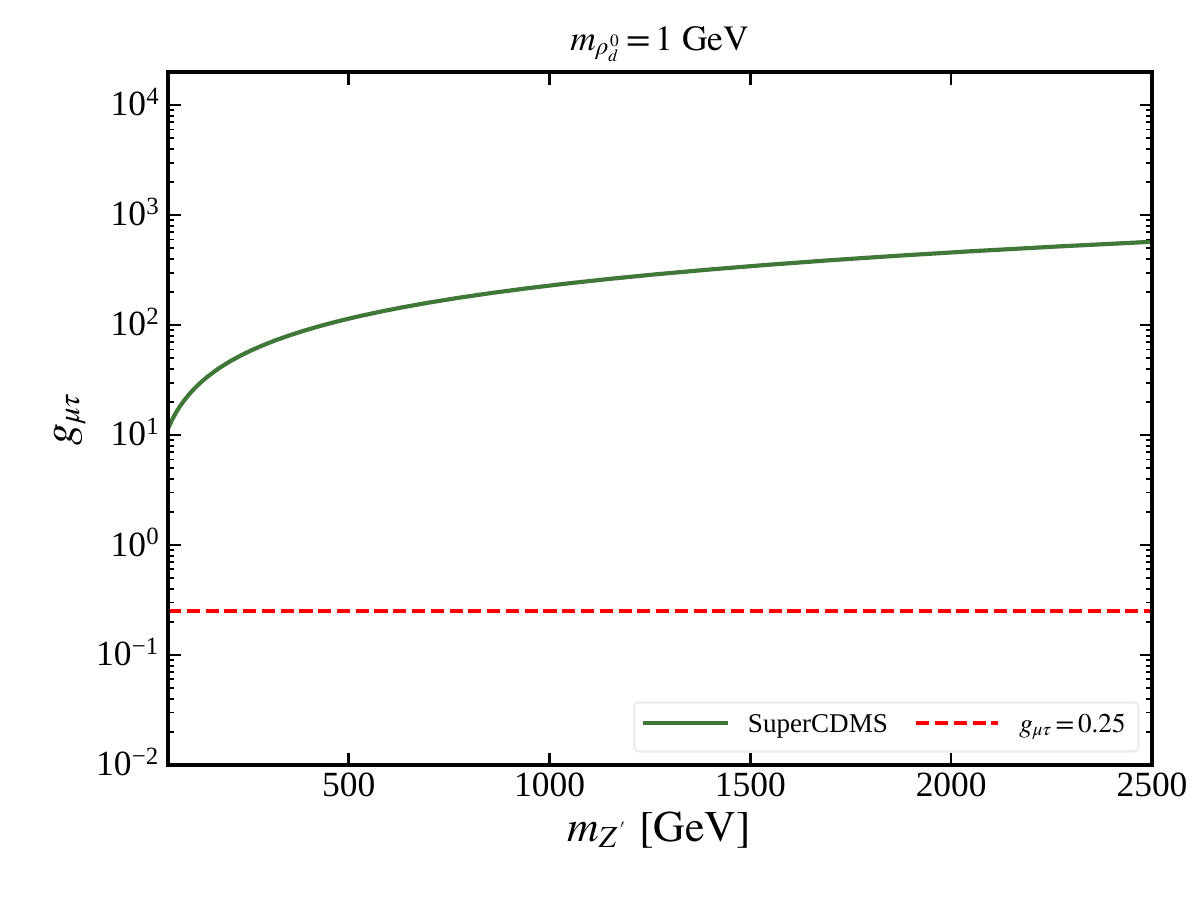}

    \vspace{-0.2cm}

    \includegraphics[width=0.48\textwidth]
    {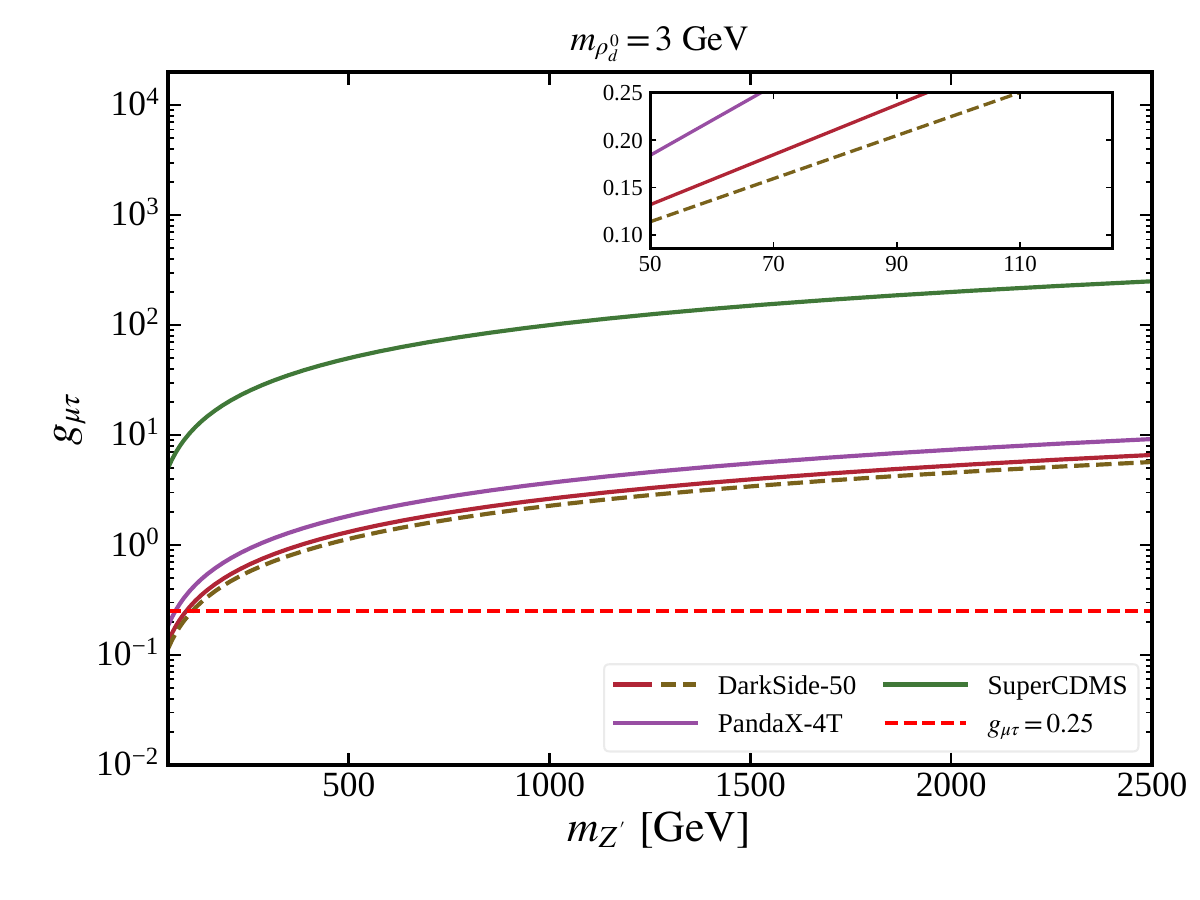}
    \hfill
    \includegraphics[width=0.48\textwidth]
    {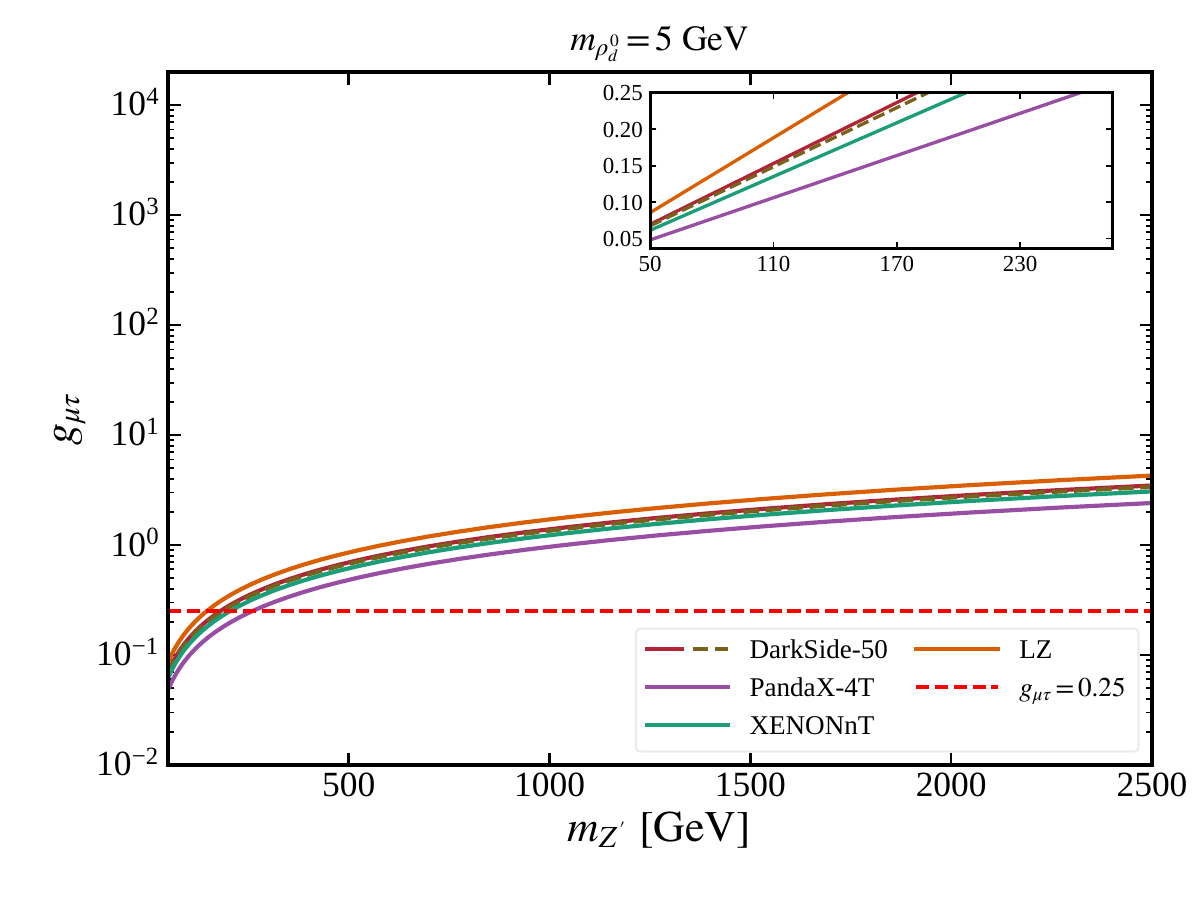}

    \vspace{-0.2cm}

    \includegraphics[width=0.48\textwidth]
    {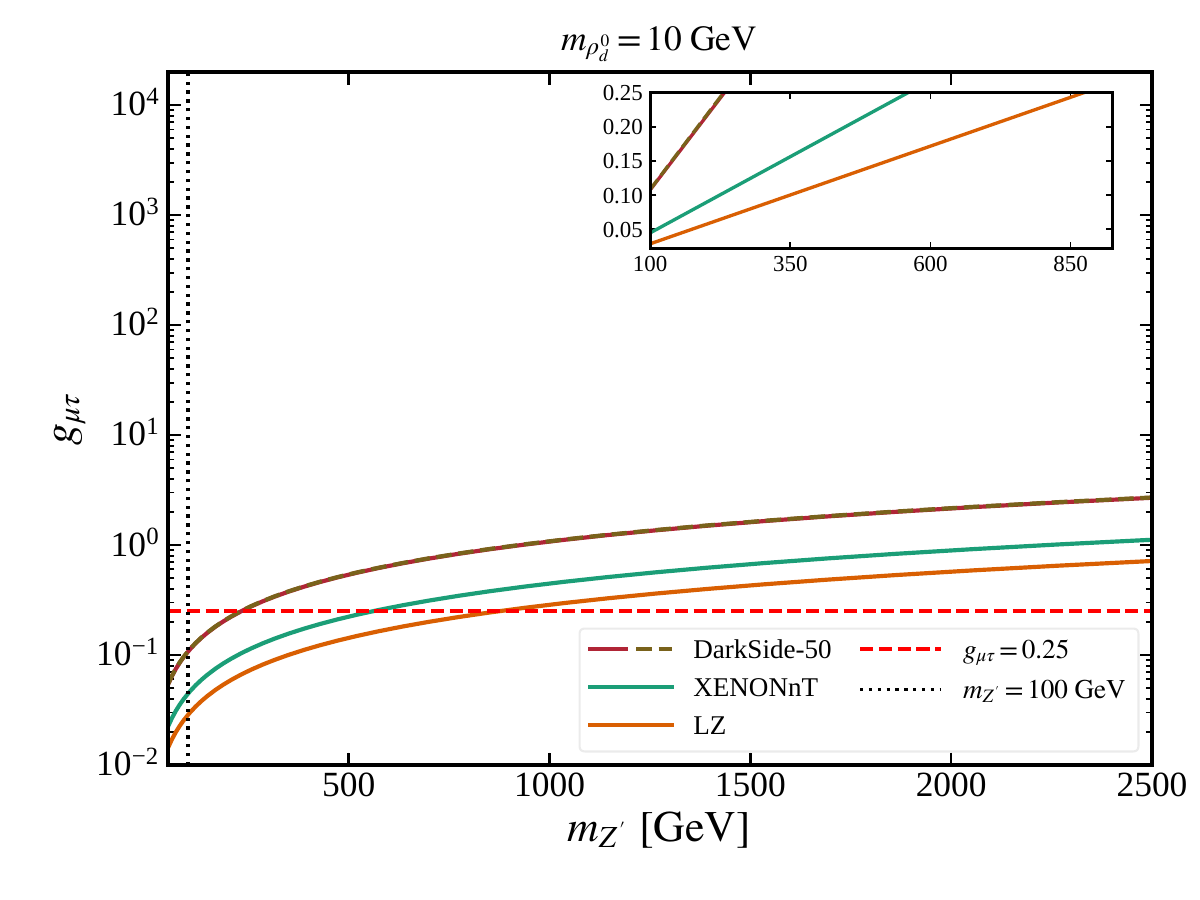}

    \caption{Dark matter direct detection constraints at 90\% C.L. from
CRESST-III (Si)~\cite{CRESST:2022lqw}, SuperCDMS-HVeV (Si)~\cite{SuperCDMS:2022zmd},
DarkSide-50 (Ar)~\cite{DarkSide-50:2022qzh}, PandaX-4T (Xe)~\cite{PandaX:2025rrz},
XENONnT (Xe)~\cite{XENON:2026gxb}, and LZ (Xe)~\cite{LZ:2025igz}. The regions above the curves are excluded. The red dashed and vertical dotted lines have the same meanings as in Fig.~\ref{fig:beam_dump_exclusion_plot}.}
    \label{fig:direct_detection_limits}
\end{figure*}

We compare our results with the 90\% C.L. upper limits on the
SI DM-nucleon scattering cross section from
CRESST-III (Si)~\cite{CRESST:2022lqw},
SuperCDMS-HVeV (Si)~\cite{SuperCDMS:2022zmd},
DarkSide-50 (Ar)~\cite{DarkSide-50:2022qzh},
PandaX-4T (Xe)~\cite{PandaX:2025rrz},
XENONnT (Xe)~\cite{XENON:2026gxb},
and LZ (Xe)~\cite{LZ:2025igz}.
We choose five benchmark points with
$m_{\rho_d}=0.2,\,1,\,3,\,5,$ and $10~\mathrm{GeV}$, fixing $r=1.5$.
The resulting comparison is shown in
Fig.~\ref{fig:direct_detection_limits}.
For $m_{\rho_d}=0.2$ and $1~\mathrm{GeV}$, direct detection
experiments do not exclude any parameter space within the
considered range. For $m_{\rho_d}=3$, $5$, and $10~\mathrm{GeV}$,
part of the parameter space in the upper-left region of
Fig.~\ref{fig:direct_detection_limits} is excluded.
In particular, for $m_{\rho_d}=10~\mathrm{GeV}$, the exclusion
extends down to $g_{\mu\tau}\simeq 0.03$ and up to
$m_{Z'}\simeq 850~\mathrm{GeV}$, providing significantly
stronger constraints than those from collider and fixed-target
experiments discussed in Sec.~\ref{sec:directly_detecting}. 

Finally, we discuss cosmological and astrophysical constraints from DM indirect detection. SM particles produced through DM annihilation can be probed by gamma-ray observations from Fermi-LAT~\cite{Fermi-LAT:2015att}, cosmic-ray positron measurements from AMS-02~\cite{Bergstrom:2013jra}, neutrino searches at Super-Kamiokande~\cite{Olivares-DelCampo:2017feq,Super-Kamiokande:2020sgt}, and CMB measurements from Planck~\cite{Planck:2018vyg}. These experiments primarily probe DM masses in the GeV--TeV range. In our scenario, forbidden annihilation is strongly Boltzmann suppressed and is therefore practically inactive in the present Universe. For the $3\to2$ processes, we estimate the effective annihilation cross section as $n_{\pi_d}\langle\sigma v^2\rangle_{3\to2}$, which is highly suppressed by the low DM number density in the present Universe. Moreover, for heavier dark pions, obtaining the observed relic abundance through dominant $3\to2$ processes requires $r$ to be very close to 2 and is extremely sensitive to its value. We therefore do not further consider this particular parameter region. Direct annihilation is subject to $p$-wave suppression, with $\sigma v_{\rm rel}\propto v_{\rm rel}^2$. Taking $v_{\rm rel}\sim10^{-3}c$, even after summing over all allowed direct annihilation channels, the total annihilation cross section is only of $\mathcal{O}(10^{-29})~\mathrm{cm^3/s}$, well below the representative upper limits from the aforementioned indirect detection experiments. For the CMB constraints, we consider the effective annihilation parameter $p_{\rm ann}=f_{\rm eff}\langle\sigma v\rangle/m_{\pi_d}$~\cite{Planck:2018vyg}, where $f_{\rm eff}$ denotes the effective energy deposition efficiency. Taking $z\simeq600$ as the reference redshift, the estimated $p_{\rm ann}$ remains well below the Planck upper limit of $3.2\times10^{-28}~\mathrm{cm^3\,s^{-1}\,GeV^{-1}}$, even assuming $f_{\rm eff}=1$. Based on these order-of-magnitude estimates, the above three annihilation mechanisms are not expected to impose significant indirect detection constraints on the parameter space considered in this work. However, when one of the $\rho_d^0$ mesons in forbidden annihilation becomes off-shell, the resulting three-body annihilation processes, $\pi_d\pi_d\to\rho_d\ell\bar{\ell},\,\rho_d\nu\bar{\nu}$, can receive $s$-wave contributions without velocity suppression. Our preliminary estimates using CalcHEP indicate that the corresponding
$\langle\sigma v\rangle$ can reach $\mathcal{O}(10^{-26})~\mathrm{cm^3/s}$
for small $r$ and large $g_{\mu\tau}$, while remaining significantly
smaller in the regions consistent with the observed relic abundance
shown above. We leave a detailed investigation of these processes
and their potential indirect detection constraints to future work. 
\section{Conclusions}\label{sec:conclusion}

In this work, we studied the collider and dark matter phenomenology of a QCD-like dark sector containing two vector-like dark quarks coupled to the SM through a gauged $U(1)_{L_\mu-L_\tau}$ symmetry. In this model, the stable dark pions $\pi_d$ serve as dark matter candidates, while decays of the neutral dark vector meson $\rho_d^0$ into SM leptons via $\rho_d^0$--$Z'$ mixing produce distinctive dark shower signatures at colliders. At a $3~\mathrm{TeV}$ muon collider with an integrated luminosity of $1~\mathrm{ab}^{-1}$, we investigated dark quark pair production with an accompanying initial-state radiation photon and the resulting dark showers across different $\rho_d^0$ masses and lifetimes. For $m_{\rho_d^0}<2m_\mu$, invisible $\rho_d^0$ decays are probed by the monophoton plus MET channel: without background systematic uncertainties, the lower coupling bound extends down to $g_{\mu\tau}\simeq 7\times 10^{-3}$, whereas including a $5\%$ SM background systematic uncertainty raises the minimum bound to about $1.3\times 10^{-2}$ and causes it to rise further at high $m_{Z'}$ due to the rapid growth of the background yield.
For $2m_\mu \le m_{\rho_d^0} < 2m_\tau$, increasing $m_{\rho_d^0}$ shortens the $\rho_d^0$ lifetime, reducing the monophoton exclusion reach while shifting the displaced muon exclusion regions toward smaller couplings. For $m_{\rho_d^0}=1~\mathrm{GeV}$, the monophoton channel covers intermediate and high $m_{Z'}$, complementing the displaced isolated muon and displaced muon-jet analyses that cover nearly the entire scanned $m_{Z'}$ range down to $g_{\mu\tau}\sim 1.1\times 10^{-2}$. For $m_{\rho_d^0}=3~\mathrm{GeV}$, the monophoton coverage shrinks markedly to high $m_{Z'}$ and disappears once the $5\%$ systematic uncertainty is included, while the displaced muon searches shift down to $g_{\mu\tau}\sim 7\times 10^{-3}$, still leaving an uncovered corner at low $m_{Z'}$ and large $g_{\mu\tau}$.
For $m_{\rho_d^0}\ge 2m_\tau$, where the $\rho_d^0\to\tau^+\tau^-$ decay channel opens, no monophoton exclusion region remains for the $m_{\rho_d^0}=5$ and $10~\mathrm{GeV}$ benchmarks within the scanned parameter space. Displaced isolated muons set the lowest coupling bounds, reaching down to $g_{\mu\tau}\sim 4\times 10^{-3}$ at $5~\mathrm{GeV}$ and $\sim 3.5\times 10^{-3}$ at $10~\mathrm{GeV}$. The SVEJ analysis, targeting three displaced vertices from $\rho_d^0\to\tau^+\tau^-$ decays within one jet, extends the displaced coverage toward smaller $m_{Z'}$ and larger $g_{\mu\tau}$, while the SVDJ and displaced slim muon jet exclusions largely overlap with these regions. Searches for muons from short-lived $\rho_d^0$ decays together with the SVJ channel further extend coverage to larger couplings approaching the $g_{\mu\tau}=0.25$ boundary and to lower $m_{Z'}$. By contrast, existing bounds from other collider, fixed-target, and neutrino searches for light vector bosons remain relatively weak because the effective $\rho_d^0$--lepton coupling is suppressed by $m_{\rho_d}^2/m_{Z'}^2$. 

For stable dark pion dark matter, we computed the thermal relic abundance from forbidden annihilation ($\pi_d\pi_d\to\rho_d\rho_d$), $3\to 2$ reactions ($3\pi_d\to\pi_d\rho_d$), and direct annihilation ($\pi_d^+\pi_d^-\to\ell^+\ell^-,\,\nu_\ell\bar\nu_\ell$ with $\ell=\mu,\tau$). On the forbidden-annihilation branch, the reference muon collider reach for $m_{\rho_d}=5$ and $10~\mathrm{GeV}$ covers nearly all sampled points satisfying both the relic-density requirement and the adopted $\rho_d^0$ decay rate condition. For $m_{\rho_d}=1$ and $3~\mathrm{GeV}$, the coverage is more sensitive to the mass ratio $m_{\rho_d}/m_{\pi_d}$ and leaves gaps at low $m_{Z'}$ and large $g_{\mu\tau}$, part of which can be probed at $m_{\rho_d}=1~\mathrm{GeV}$ by the future NA64$\mu$ post-LS4 run. In the direct annihilation regime $2.1\le m_{\rho_d}/m_{\pi_d}\le 2.5$, all sampled points satisfying the relic density requirement across all four mass benchmarks lie within the reference monophoton reach for fully invisible dark showers.
We further examined dark pion self-interactions and constraints from direct and indirect detection. At fixed $m_{\rho_d}/m_{\pi_d}$ and $g$, the self-scattering cross section per unit mass satisfies $\sigma_{\mathrm{self}}/m_{\pi_d}\ll 1~\mathrm{cm^2/g}$ for GeV-scale dark pions, well below representative astrophysical upper bounds, but grows as $m_{\pi_d}^{-3}$ and becomes increasingly constrained in the sub-GeV regime. Loop-induced $\pi_d$--$p$ direct detection provides stronger constraints for heavier dark pions than the light-vector searches; for example, at $m_{\rho_d}=10~\mathrm{GeV}$ with $m_{\rho_d}/m_{\pi_d}=1.5$, LZ excludes $g_{\mu\tau}$ down to about $0.03$ and extends up to $m_{Z'}\simeq 850~\mathrm{GeV}$. For indirect detection, forbidden annihilation is strongly Boltzmann-suppressed by the low present-day DM kinetic energy, $3\to 2$ annihilation is heavily suppressed by the low DM number density, and direct $2\to 2$ annihilation is $p$-wave suppressed, giving $\langle\sigma v\rangle\sim\mathcal{O}(10^{-29})~\mathrm{cm^3/s}$ at $v_{\mathrm{rel}}\sim 10^{-3}c$ and CMB energy-injection rates well below the Planck limit. Hence, none of these three mechanisms imposes significant constraints in the parameter space studied.

Finally, investigating direct $Z'$ decays into SM charged leptons or neutrinos would clarify whether they can help cover regions beyond dark shower searches, particularly at large $g_{\mu\tau}$ where the larger coupling can compensate for the small leptonic branching fractions. In addition, where kinematically allowed, the three-body annihilation processes $\pi_d\pi_d\to\rho_d\ell\bar{\ell},\,\rho_d\nu_\ell\bar\nu_\ell$ can receive velocity-unsuppressed $s$-wave contributions, and a dedicated study of their potential indirect detection constraints is left for future work. 

\section*{Acknowledgments}
C.T.L. and C.B.X. are supported by the National Natural Science Foundation of China (NNSFC) under grants No.~12335005, No.~12575118, and the Special funds for postdoctoral overseas recruitment, Ministry of Education of China. 

\appendix

\section{Dark meson effective Lagrangian and vector mixing}
\label{app:meson_eft}

With $\Pi=\pi^aT^a$, $V_\mu=\rho_\mu^aT^a$ and $\operatorname{Tr}(T^aT^b)=\delta^{ab}/2$, the dark meson Lagrangian through fourth order in $\Pi$ is~\cite{Bernreuther:2019pfb}

\begingroup\small\medmuskip=2mu\thickmuskip=3mu
\begin{equation}
\begin{aligned}
\mathcal L_{\rm EFT}={}&
\operatorname{Tr}(D_\mu\Pi D^\mu\Pi)-m_\pi^2\operatorname{Tr}(\Pi^2)\\
&-\frac{2}{3f_\pi^2}\operatorname{Tr}\!\left(\Pi^2 D_\mu\Pi D^\mu\Pi-\Pi D_\mu\Pi\,\Pi D^\mu\Pi\right)
+\frac{m_\pi^2}{3f_\pi^2}\operatorname{Tr}(\Pi^4)\\
&-\tfrac12\operatorname{Tr}(V_{\mu\nu}V^{\mu\nu})
+m_\rho^2\operatorname{Tr}(V_\mu V^\mu)
-\frac{g_{\mu\tau}}{g}Z'_{\mu\nu}\operatorname{Tr}(QV^{\mu\nu}).
\end{aligned}
\label{eq:dark_meson_eft}
\end{equation}
\endgroup
The covariant derivative and the field strengths are
\begingroup\small\medmuskip=2mu\thickmuskip=3mu
\begin{equation}
\begin{aligned}
D_\mu\Pi &= \partial_\mu\Pi+ig[\Pi,V_\mu]+ig_{\mu\tau}[\Pi,Q]Z'_\mu,\\
V_{\mu\nu} &= \partial_\mu V_\nu-\partial_\nu V_\mu-ig[V_\mu,V_\nu],\\
Z'_{\mu\nu} &= \partial_\mu Z'_\nu-\partial_\nu Z'_\mu.
\end{aligned}
\label{eq:eft_covariant_derivatives}
\end{equation}
\endgroup
The last term in Eq.~\eqref{eq:dark_meson_eft} mixes the $Z'$ and $\rho^0$
kinetic terms. The mixing angle satisfies
\begin{equation}
\sin\epsilon_{\rho Z'}=\frac{20g_{\mu\tau}}{g},
\qquad
|\sin\epsilon_{\rho Z'}|<1.
\label{eq:mixing_angle}
\end{equation}
In the limit $m_{Z'}\gg m_\rho$, retaining terms
up to first order in $m_\rho^2/m_{Z'}^2$,
the transformation is given by
\begin{equation}
\begin{aligned}
\begin{pmatrix}
\widetilde Z'_\mu\\[2pt]
\widetilde\rho_\mu^0
\end{pmatrix}
={}&
\begin{pmatrix}
\sec\epsilon_{\rho Z'}
&
\sin\epsilon_{\rho Z'}\,\dfrac{m_\rho^2}{m_{Z'}^2}
\\[8pt]
-\tan\epsilon_{\rho Z'}
-\dfrac12\sin(2\epsilon_{\rho Z'})\dfrac{m_\rho^2}{m_{Z'}^2}
&
1-\sin^2\epsilon_{\rho Z'}\,\dfrac{m_\rho^2}{m_{Z'}^2}
\end{pmatrix}
\begin{pmatrix}
Z'_\mu\\[2pt]
\rho_\mu^0
\end{pmatrix}
&+\mathcal O\left(\frac{m_\rho^4}{m_{Z'}^4}\right),
\end{aligned}
\label{eq:vector_field_transformation}
\end{equation}
The tilded fields are the interaction eigenstates and the fields on the right are the physical mass eigenstates.

This work mainly considers vectorlike $U(1)_{L_\mu-L_\tau}$ interactions
between dark quarks and SM leptons, for which the neutral dark pion $\pi_d^0$
is stable in the benchmark model. If both the dark quark and charged lepton
couplings have axial components, a single off-shell $Z'$ can instead mediate
$\pi_d^0\to\ell^+\ell^-$ ($\ell=\mu,\tau$)~\cite{Beauchesne:2022phk}.
Both vertices require axial components: the vacuum-to-pion matrix element
of the dark isovector axial current is nonzero and proportional to the dark pion
four-momentum $p^\mu$. For a purely axial portal, $\rho_d^0$ is stable in the
simplified scenario considered here when
$m_{\rho_d^0}<2m_{\pi_d}$.
Different left-handed and right-handed charges also change the origin of fermion
masses. The dark quark bilinear $\bar q_{d,iL}q_{d,iR}$ carries $U(1)'$
charge $Q_{iR}^d-Q_{iL}^d$, so unequal chiral charges forbid a bare
flavor-diagonal Dirac mass. Charged scalars can generate these masses after
$U(1)'$ breaking. Likewise, the neutral SM Higgs $H$ cannot generate the
diagonal muon and tau masses for axial lepton charges. Additional
$U(1)'$-charged Higgs doublets can supply the corresponding Yukawa couplings. Thus, the
axial scenario requires more scalar fields than the vectorlike model studied
here. Since the dark quarks are electroweak singlets, the SM $Z$ boson has no
direct tree-level coupling to the dark current and hence no direct
$Z$-exchange contribution. 

For the vectorlike charge assignment $Q=\operatorname{diag}(10,-10)$ used in
this work, consider changing only $N_{c_D}$ from three to two while
retaining two fundamental Dirac flavors. The dark vector current can still
couple to $\rho_d^0$, while its vacuum-to-single-$\pi_d^0$ matrix element
remains zero. Moreover, $Q^2=100\,\mathbf{1}$ implies
$\operatorname{Tr}(T^3Q^2)=0$, so the anomalous $\pi_d^0Z'Z'$ coupling
coefficient vanishes for either number of dark colors.

In addition, changing the number of dark colors also affects the $Z'$ width. At fixed
dark quark masses and couplings, the tree-level partial width
$\Gamma(Z'\to q_d\bar q_d)$ scales with $N_{c_D}$ and therefore becomes
$2/3$ of its three-color value when $N_{c_D}=2$. If dark quark decays
dominate the total width, their branching fraction remains close to unity.
Provided the narrow-width approximation holds, Eq.~\eqref{eq:muc_nwa_rate}
then gives $\sigma_{\rm NWA}\simeq\sigma_{\gamma Z'}^{\rm cuts}$, so the
integrated dark quark pair production rate changes little. The integrand
of Eq.~\eqref{eq:muc_full_rate} has a different color dependence: far
from the resonance, where the propagator width term is negligible, the
two-color to three-color ratio approaches $2/3$. At the pole, it
approaches $3/2$ if dark quark decays dominate the total width. 

\section{Signal cross section and validation with MadGraph5}
\label{app:muc_rate}

The production cross section in Eq.~\eqref{eq:muc_full_rate} is obtained by integrating over the accepted photon angles. For the generator-level photon cuts $p_T^\gamma>10~\mathrm{GeV}$ and $|\eta_\gamma|<2.5$ of Sec.~\ref{sec:muc}, the photon energy and the
maximum accepted value $c$ of $|\cos\theta_\gamma|$ are
\begin{equation}
E_\gamma=\frac{s-Q^2}{2\sqrt{s}},\qquad
c=\min\!\left\{\tanh\eta_{\max},
\sqrt{1-(p_{T,\min}^\gamma/E_\gamma)^2}\right\}.
\end{equation}
The kernel vanishes for $E_\gamma\leq p_{T,\min}^\gamma$,
so that $Q_{\max}^2=s-2\sqrt{s}\,p_{T,\min}^\gamma$.
Writing $x=Q^2/s$ and neglecting the incident muon mass, integration
over the accepted photon angles gives
\begin{equation}
\sigma_{\gamma Z'^*}^{\rm cuts}(s,Q^2)
=\frac{\alpha_{\rm em}g_{\mu\tau}^2}{s}
\left[\frac{1+x^2}{1-x}\ln\frac{1+c}{1-c}-(1-x)c\right].
\label{eq:muc_angular_kernel}
\end{equation}

We first integrated the three-body process with MadGraph5 over the full allowed range of the dark quark pair mass $Q$ in a single run per benchmark. At $m_{Z'}=50~\mathrm{GeV}$ and $g_{\mu\tau}=0.05$, the result was $5.08\%$ below Eq.~\eqref{eq:muc_full_rate}. To check the integration, we used 17 adjacent, nonoverlapping $Q$ intervals, integrated each separately with the same masses, couplings, pole width and photon cuts, and summed the results, $\sigma_{\rm MG5}^{\rm sliced}=\sum_{k=1}^{17}\sigma_k$. One interval contains the pole, and the intervals are narrower at high $Q$. In each interval $[Q_{\rm lo},Q_{\rm hi}]$, where $Q_{\rm lo}$ and $Q_{\rm hi}$ denote the lower and upper bounds on $Q$,
respectively, the MadGraph5 parameter \texttt{mxx\_min\_pdg}
(minimum invariant mass of the dark quark pair) sets
$Q\geq Q_{\rm lo}$, and \texttt{ea} (minimum photon energy)
imposes $E_\gamma\geq(s-Q_{\rm hi}^2)/(2\sqrt{s})$,
equivalent to $Q\leq Q_{\rm hi}$.

\begin{table}[htbp]
\centering
\small
\setlength{\tabcolsep}{5pt}
\renewcommand{\arraystretch}{1.15}
\begin{tabular}{|r|c|c|r|r|r|r|}
\hline
\multirow{2}{*}{$m_{Z'}$ [GeV]} & \multirow{2}{*}{$g_{\mu\tau}$}
& \multirow{2}{*}{$\Gamma_{Z'}/m_{Z'}$} & \multicolumn{4}{c|}{Cross section [fb]} \\
\cline{4-7}
& & & Eq.~\eqref{eq:muc_full_rate} & Eq.~\eqref{eq:muc_nwa_rate} & MG5 full range & MG5 sliced \\
\hline
50   & 0.01 & 0.00160 & 0.13630 & 0.13514 & 0.13539 & 0.13630 \\
1250 & 0.01 & 0.00160 & 0.18343 & 0.18234 & 0.18319 & 0.18341 \\
2500 & 0.01 & 0.00160 & 0.81120 & 0.80624 & 0.81083 & 0.81287 \\
\hline
50   & 0.05 & 0.03999 & 4.1046  & 3.3785  & 3.8960  & 4.1058 \\
2500 & 0.10 & 0.15995 & 109.143 & 80.624  & 109.143 & 109.111 \\
50   & 0.24 & 0.92132 & 460.611 & 77.841 & 428.856 & 460.506 \\
\hline
\end{tabular}
\caption{Signal production cross sections at $\sqrt{s}=3~\mathrm{TeV}$
with $p_T^\gamma>10~\mathrm{GeV}$ and $|\eta_\gamma|<2.5$.
The benchmarks use $N_{c_D}=3$, two dark quarks of mass
$0.1~\mathrm{GeV}$ and charges $+10$ and $-10$, and
$\alpha_{\rm em}^{-1}=127.9$.}
\label{tab:muc_rate_validation}
\end{table}

As shown in Table~\ref{tab:muc_rate_validation}, the sum over intervals is $0.03\%$ above Eq.~\eqref{eq:muc_full_rate} at the same benchmark. At $g_{\mu\tau}=0.01$, the NWA agrees with Eq.~\eqref{eq:muc_full_rate} to within $1\%$ at all three masses. Across the six benchmarks, including the point with $\Gamma_{Z'}/m_{Z'}\simeq0.92$, the summed MadGraph5 cross sections differ from Eq.~\eqref{eq:muc_full_rate} by at most $0.21\%$. At the broadest benchmark, $m_{Z'}=50~\mathrm{GeV}$ and $g_{\mu\tau}=0.24$, the full-range MadGraph5 result is $6.89\%$ below the full-width calculation, while the sliced result is only $0.023\%$ below it. This agreement validates the numerical evaluation of Eq.~\eqref{eq:muc_full_rate} for the generator-level cuts and fixed pole widths used here. 

\section{Dark quark mass dependence and Pythia8 version comparison}
\label{app:dark_quark_mass}

This appendix discusses the effect of the dark quark mass on the collider limits
and the effect of the Pythia8 version on the simulated dark showers.
Table~\ref{tab:mass_ratio_limits} compares $r_q=m_{\rho_d}/m_{q_d}=2,10,100$ at fixed $m_{\rho_d}$, $m_{Z'}$ and $m_{\pi_d}=m_{\rho_d}/1.5$. The monophoton limits agree to the precision shown. For searches of displaced vertices, the lower boundary of the excluded coupling range is generally slightly higher at $r_q=100$ than at $r_q=10$. At $r_q=2$, it generally shifts to smaller couplings, and the shift is usually larger. Where an upper boundary is found, it is slightly lower for $r_q=2$ and either unchanged or slightly lower for $r_q=100$.

\begin{table}[htbp]
\centering
\small
\setlength{\tabcolsep}{5.5pt}
\renewcommand{\arraystretch}{1.15}
\begin{tabular}{|c|c|c|c|}
\hline
$m_{Z'}$ [GeV] & $r_q=100$ & $r_q=10$ & $r_q=2$ \\
\hline
\multicolumn{4}{|c|}{
Monophoton ($m_{\rho_d}=0.2~\mathrm{GeV}$)
} \\
\multicolumn{4}{|c|}{$g_{\mu\tau}^{\min}$} \\
\hline
150  & $1.29\times10^{-2}$ & $1.29\times10^{-2}$ & $1.29\times10^{-2}$ \\
1250 & $8.63\times10^{-3}$ & $8.63\times10^{-3}$ & $8.63\times10^{-3}$ \\
2500 & $6.97\times10^{-3}$ & $6.97\times10^{-3}$ & $6.97\times10^{-3}$ \\
\hline
\multicolumn{4}{|c|}{
Displaced isolated muons ($m_{\rho_d}=1~\mathrm{GeV}$)
} \\
\multicolumn{4}{|c|}{$(g_{\mu\tau}^{\min},\,g_{\mu\tau}^{\max})$} \\
\hline
150  & $(2.02\times10^{-2}, 1.18\times10^{-1})$
     & $(1.89\times10^{-2}, 1.20\times10^{-1})$
     & $(1.64\times10^{-2}, 1.18\times10^{-1})$ \\
1250 & $(7.65\times10^{-2}, \text{---})$
     & $(7.31\times10^{-2}, \text{---})$
     & $(6.72\times10^{-2}, \text{---})$ \\
2500 & $(1.16\times10^{-1}, \text{---})$
     & $(1.05\times10^{-1}, \text{---})$
     & $(1.05\times10^{-1}, \text{---})$ \\
\hline
\multicolumn{4}{|c|}{
SVEJ ($m_{\rho_d}=5~\mathrm{GeV}$)
} \\
\multicolumn{4}{|c|}{$(g_{\mu\tau}^{\min},\,g_{\mu\tau}^{\max})$} \\
\hline
150  & $(4.44\times10^{-3}, 2.08\times10^{-2})$
     & $(4.44\times10^{-3}, 2.08\times10^{-2})$
     & $(3.94\times10^{-3}, 1.97\times10^{-2})$ \\
1250 & $(1.37\times10^{-2}, \text{---})$
     & $(1.34\times10^{-2}, \text{---})$
     & $(1.26\times10^{-2}, \text{---})$ \\
2500 & $(1.65\times10^{-2}, \text{---})$
     & $(1.63\times10^{-2}, \text{---})$
     & $(1.55\times10^{-2}, \text{---})$ \\
\hline
\end{tabular}
\caption{Collider limits on $g_{\mu\tau}$ for different values of
$r_q=m_{\rho_d}/m_{q_d}$.
The monophoton entries give the lower boundary, while the
displaced signal entries give the (lower, upper) boundaries.
A dash indicates that the corresponding boundary was not found
within $g_{\mu\tau}<0.25$.}
\label{tab:mass_ratio_limits}
\end{table}

In Pythia~8.312, the Hidden Valley fragmentation inputs specify the
dimensionless combinations $b\,m_{q_d}^2$ and $\sigma/m_{q_d}$, where $b$ is a parameter of the Lund symmetric fragmentation
function, $\sigma$ is the width of transverse momenta in the
Hidden Valley fragmentation process, and $m_{q_d}$
is the dark quark mass used for fragmentation. 
Since version~8.313, the default prescription uses
$k=m_{\rho_d}/m_{\rho_{\rm QCD}}$ and sets
$b_{\rm HV}=b_{\rm QCD}/k^2$ and $\sigma_{\rm HV}=k\sigma_{\rm QCD}$.
The default longitudinal shape parameter $a$ takes its QCD tune value,
and the default Bowler correction for light dark quarks changes from one
to zero.
Table~\ref{tab:rho_pythia_versions} compares the mean multiplicity and transverse
momentum of $\rho_d^0$ mesons in Pythia~8.312 and 8.318.
For all six benchmarks, Pythia~8.318 yields a higher mean multiplicity
and a lower mean transverse momentum.
The higher $\rho_d^0$ multiplicity gives more opportunities for visible decays in the same event. We therefore expect that Pythia~8.318 could extend the exclusion reach of searches requiring several leptons or displaced vertices. 

\begin{table}[!h]
\centering
\small
\setlength{\tabcolsep}{5.5pt}
\renewcommand{\arraystretch}{1.15}
\begin{tabular}{|c|c|c|c|c|c|}
\hline
\multirow{2}{*}{$r$} & \multirow{2}{*}{$m_{\rho_d^0}$ [GeV]}
 & \multicolumn{2}{c|}{Pythia 8.312} & \multicolumn{2}{c|}{Pythia 8.318} \\
\cline{3-6}
 & & $\langle N\rangle$ & $\langle p_T\rangle$ [GeV]
   & $\langle N\rangle$ & $\langle p_T\rangle$ [GeV] \\
\hline
\multirow{3}{*}{1.5} & 0.2 & 7.895 & 39.19 & 25.360 & 12.89 \\
                     & 1   & 8.044 & 39.06 & 14.295 & 22.73 \\
                     & 5   & 4.602 & 67.87 &  7.588 & 42.06 \\
\hline
\multirow{3}{*}{1.9} & 0.2 & 8.359 & 38.58 & 26.418 & 12.93 \\
                     & 1   & 8.595 & 38.16 & 14.878 & 22.80 \\
                     & 5   & 5.108 & 66.54 &  7.867 & 42.33 \\
\hline
\end{tabular}
\caption{Mean $\rho_d^0$ multiplicity per event, $\langle N\rangle$, and mean
$\rho_d^0$ transverse momentum, $\langle p_T\rangle$, for two Pythia versions
at $r=m_{\rho_d}/m_{\pi_d}=1.5$ and $1.9$.}
\label{tab:rho_pythia_versions}
\end{table}

\section{Cutflow efficiencies for the muon collider analyses}
\label{app:cutflows}
This appendix collects the cumulative signal and background selection
efficiencies for the $3~\mathrm{TeV}$ muon collider analyses presented in
Sec.~\ref{sec:muc}.
Table~\ref{tab:sig_monophoton} lists the efficiencies for
the monophoton channel ($m_{\rho_d^0}<2m_\mu$).
For $m_{\rho_d^0}\ge 2m_\tau$, Tables~\ref{tab:eff_iso}--\ref{tab:nc_3_md_5+10_bgeff_muonjet}
summarize the efficiencies for the long-lived muon channels,
Tables~\ref{tab:eff_iso_short}--\ref{tab:nc3_s3_short_muon_part_nb_1550}
present the efficiencies and expected background yields for the short-lived muon channels,
and Tables~\ref{tab:eff_sig_3dvs}--\ref{tab:bgeff_svj} give the efficiencies
for the SVEJ, SVDJ, and SVJ tau channels.

\begin{table}[htbp]
\centering
\footnotesize\linespread{1}\selectfont
\setlength{\tabcolsep}{6pt}
\renewcommand{\arraystretch}{1.11}
\begin{adjustbox}{max width=\textwidth}
\begin{tabular}{|c|c|cccccc|}
\hline
\multirow{2}{*}{Sample} & \multirow{2}{*}{Cut} & \multicolumn{6}{c|}{$m_{Z'}$ [GeV]} \\
\cline{3-8}
 &  & 50 & 550 & 1050 & 1550 & 2050 & 2500 \\
\hline
\multirow{3}{*}{\shortstack{Mono-$\gamma$\\[2pt]signal}} & Cut-1 & $9.08\!\times\!10^{-1}$ & $9.08\!\times\!10^{-1}$ & $9.09\!\times\!10^{-1}$ & $9.09\!\times\!10^{-1}$ & $9.09\!\times\!10^{-1}$ & $9.07\!\times\!10^{-1}$ \\
 & Cut-2 & $9.08\!\times\!10^{-1}$ & $7.23\!\times\!10^{-1}$ & $8.92\!\times\!10^{-1}$ & $9.03\!\times\!10^{-1}$ & $9.03\!\times\!10^{-1}$ & $9.04\!\times\!10^{-1}$ \\
 & Cut-3 & $9.06\!\times\!10^{-1}$ & $7.23\!\times\!10^{-1}$ & $4.81\!\times\!10^{-1}$ & $7.02\!\times\!10^{-1}$ & $8.45\!\times\!10^{-1}$ & $8.66\!\times\!10^{-1}$ \\
\hline
\multirow{3}{*}{\shortstack{Mono-$\gamma$\\[2pt]background}} & Cut-1 & $2.24\!\times\!10^{-1}$ & $2.24\!\times\!10^{-1}$ & $2.24\!\times\!10^{-1}$ & $2.24\!\times\!10^{-1}$ & $2.24\!\times\!10^{-1}$ & $2.24\!\times\!10^{-1}$ \\
 & Cut-2 & $4.54\!\times\!10^{-3}$ & $6.93\!\times\!10^{-4}$ & $1.39\!\times\!10^{-3}$ & $4.68\!\times\!10^{-3}$ & $1.73\!\times\!10^{-2}$ & $1.11\!\times\!10^{-1}$ \\
 & Cut-3 & $3.68\!\times\!10^{-3}$ & $6.40\!\times\!10^{-4}$ & $3.72\!\times\!10^{-4}$ & $8.68\!\times\!10^{-4}$ & $2.45\!\times\!10^{-3}$ & $1.01\!\times\!10^{-2}$ \\
\hline
\end{tabular}
\end{adjustbox}
\caption{Monophoton selection efficiencies for the signal ($m_{\rho_d^0}=0.2~\mathrm{GeV}$, $g_{\mu\tau}=0.01$) and the $\mu^+\mu^-\to\nu\bar{\nu}\gamma$ background.}
\label{tab:sig_monophoton}
\label{tab:bg_monophoton}
\end{table}

\begin{table}[htbp]
\centering
\footnotesize
\linespread{1}\selectfont
\setlength{\tabcolsep}{3.4pt}
\renewcommand{\arraystretch}{1.11}
\begin{adjustbox}{max width=\textwidth}
\begin{tabular}{|c|c|cccc|cccc|}
\hline
\multirow{3}{*}{Sample} & \multirow{3}{*}{Cut}
& \multicolumn{4}{c|}{\textbf{BP4} ($m_{\rho_d^0}=5~\mathrm{GeV}$)}
& \multicolumn{4}{c|}{\textbf{BP5} ($m_{\rho_d^0}=10~\mathrm{GeV}$)} \\
\cline{3-10}
& & \multicolumn{4}{c|}{$m_{Z'}$ [GeV]}
& \multicolumn{4}{c|}{$m_{Z'}$ [GeV]} \\
& & 550 & 1050 & 1550 & 2050 & 550 & 1050 & 1550 & 2050 \\
\hline
\multirow{4}{*}{\shortstack{Isolated\\muon\\(long-lived)}}
& Cut-1
& $2.89\!\times\!10^{-1}$ & $2.53\!\times\!10^{-1}$
& $2.15\!\times\!10^{-1}$ & $1.81\!\times\!10^{-1}$
& $2.79\!\times\!10^{-1}$ & $2.66\!\times\!10^{-1}$
& $2.43\!\times\!10^{-1}$ & $2.20\!\times\!10^{-1}$ \\
& Cut-2
& $1.95\!\times\!10^{-1}$ & $1.79\!\times\!10^{-1}$
& $1.54\!\times\!10^{-1}$ & $1.31\!\times\!10^{-1}$
& $2.05\!\times\!10^{-1}$ & $2.07\!\times\!10^{-1}$
& $1.91\!\times\!10^{-1}$ & $1.74\!\times\!10^{-1}$ \\
& Cut-3
& $1.95\!\times\!10^{-1}$ & $1.78\!\times\!10^{-1}$
& $1.52\!\times\!10^{-1}$ & $1.29\!\times\!10^{-1}$
& $2.05\!\times\!10^{-1}$ & $2.06\!\times\!10^{-1}$
& $1.89\!\times\!10^{-1}$ & $1.72\!\times\!10^{-1}$ \\
& Cut-4
& $1.62\!\times\!10^{-1}$ & $1.48\!\times\!10^{-1}$
& $1.28\!\times\!10^{-1}$ & $1.08\!\times\!10^{-1}$
& $1.65\!\times\!10^{-1}$ & $1.64\!\times\!10^{-1}$
& $1.51\!\times\!10^{-1}$ & $1.38\!\times\!10^{-1}$ \\
\hline
\multirow{4}{*}{\shortstack{Slim\\muon jet\\(long-lived)}}
& Cut-1
& $2.89\!\times\!10^{-1}$ & $2.53\!\times\!10^{-1}$
& $2.15\!\times\!10^{-1}$ & $1.81\!\times\!10^{-1}$
& $2.79\!\times\!10^{-1}$ & $2.66\!\times\!10^{-1}$
& $2.43\!\times\!10^{-1}$ & $2.20\!\times\!10^{-1}$ \\
& Cut-2
& $3.77\!\times\!10^{-2}$ & $3.72\!\times\!10^{-2}$
& $3.53\!\times\!10^{-2}$ & $3.20\!\times\!10^{-2}$
& $1.79\!\times\!10^{-2}$ & $1.97\!\times\!10^{-2}$
& $1.96\!\times\!10^{-2}$ & $1.99\!\times\!10^{-2}$ \\
& Cut-3
& $3.46\!\times\!10^{-2}$ & $3.56\!\times\!10^{-2}$
& $3.46\!\times\!10^{-2}$ & $3.12\!\times\!10^{-2}$
& $1.77\!\times\!10^{-2}$ & $1.96\!\times\!10^{-2}$
& $1.95\!\times\!10^{-2}$ & $1.97\!\times\!10^{-2}$ \\
& Cut-4
& $3.21\!\times\!10^{-2}$ & $3.31\!\times\!10^{-2}$
& $3.20\!\times\!10^{-2}$ & $2.85\!\times\!10^{-2}$
& $1.67\!\times\!10^{-2}$ & $1.83\!\times\!10^{-2}$
& $1.83\!\times\!10^{-2}$ & $1.84\!\times\!10^{-2}$ \\
\hline
\end{tabular}
\end{adjustbox}
\caption{Signal cut efficiencies for the displaced muon channels
at BP4 and BP5 with $c\tau=50~\mathrm{mm}$.}
\label{tab:eff_iso}
\label{tab:eff_jet}
\end{table}

\begin{table}[htbp]
\centering
\footnotesize
\linespread{1}\selectfont
\setlength{\tabcolsep}{9pt}
\renewcommand{\arraystretch}{1.11}
\begin{adjustbox}{max width=\textwidth}
\begin{tabular}{|c|c|cc|cc|}
\hline
\multirow{2}{*}{Sample} & \multirow{2}{*}{Cut}
& \multicolumn{2}{c|}{\textbf{BP4} ($m_{\rho_d^0}=5~\mathrm{GeV}$)}
& \multicolumn{2}{c|}{\textbf{BP5} ($m_{\rho_d^0}=10~\mathrm{GeV}$)} \\
\cline{3-6}
& & $t\bar t\gamma$ & $b\bar b\gamma$
& $t\bar t\gamma$ & $b\bar b\gamma$ \\
\hline
\multirow{4}{*}{\shortstack{Isolated muon\\(long-lived)}}
& Cut-1
& $7.68\!\times\!10^{-4}$ & $8.48\!\times\!10^{-3}$
& $7.68\!\times\!10^{-4}$ & $8.48\!\times\!10^{-3}$ \\
& Cut-2
& $5.00\!\times\!10^{-7}$ & $2.00\!\times\!10^{-6}$
& $1.00\!\times\!10^{-6}$ & $0.00$ \\
& Cut-3
& $5.00\!\times\!10^{-7}$ & $2.00\!\times\!10^{-6}$
& $1.00\!\times\!10^{-6}$ & $0.00$ \\
& Cut-4
& $0.00$ & $0.00$ & $0.00$ & $0.00$ \\
\hline
\multirow{4}{*}{\shortstack{Slim muon jet\\(long-lived)}}
& Cut-1
& $7.68\!\times\!10^{-4}$ & $8.48\!\times\!10^{-3}$
& $7.68\!\times\!10^{-4}$ & $8.48\!\times\!10^{-3}$ \\
& Cut-2
& $5.00\!\times\!10^{-7}$ & $2.20\!\times\!10^{-5}$
& $0.00$ & $2.00\!\times\!10^{-6}$ \\
& Cut-3
& $0.00$ & $1.50\!\times\!10^{-6}$
& $0.00$ & $1.00\!\times\!10^{-6}$ \\
& Cut-4
& $0.00$ & $0.00$ & $0.00$ & $0.00$ \\
\hline
\end{tabular}
\end{adjustbox}
\caption{Background cut efficiencies for the displaced muon
channels at BP4 and BP5. The isolated muon selection is
independent of $m_{Z'}$, while the slim muon jet efficiencies
are evaluated at $m_{Z'}=1550~\mathrm{GeV}$.}
\label{tab:nc_3_md_5+10_bgeff_iso_muon}
\label{tab:nc_3_md_5+10_bgeff_muonjet}
\end{table}

\begin{table}[htbp]
\centering
\footnotesize
\linespread{1}\selectfont
\setlength{\tabcolsep}{3.4pt}
\renewcommand{\arraystretch}{1.11}
\begin{adjustbox}{max width=\textwidth}
\begin{tabular}{|c|c|cccc|cccc|}
\hline
\multirow{3}{*}{Sample} & \multirow{3}{*}{Cut}
& \multicolumn{4}{c|}{\textbf{BP4} ($m_{\rho_d^0}=5~\mathrm{GeV}$)}
& \multicolumn{4}{c|}{\textbf{BP5} ($m_{\rho_d^0}=10~\mathrm{GeV}$)} \\
\cline{3-10}
& & \multicolumn{4}{c|}{$m_{Z'}$ [GeV]}
  & \multicolumn{4}{c|}{$m_{Z'}$ [GeV]} \\
& & 550 & 1050 & 1550 & 2050
  & 550 & 1050 & 1550 & 2050 \\
\hline
\multirow{3}{*}{\shortstack{Isolated\\muon\\(short-lived)}}
& Cut-1
& $1.94\!\times\!10^{-1}$ & $1.26\!\times\!10^{-1}$
& $8.61\!\times\!10^{-2}$ & $5.85\!\times\!10^{-2}$
& $2.24\!\times\!10^{-1}$ & $1.93\!\times\!10^{-1}$
& $1.56\!\times\!10^{-1}$ & $1.19\!\times\!10^{-1}$ \\
& Cut-2
& $1.53\!\times\!10^{-1}$ & $1.00\!\times\!10^{-1}$
& $6.82\!\times\!10^{-2}$ & $4.58\!\times\!10^{-2}$
& $1.89\!\times\!10^{-1}$ & $1.67\!\times\!10^{-1}$
& $1.33\!\times\!10^{-1}$ & $1.02\!\times\!10^{-1}$ \\
& Cut-3
& $1.50\!\times\!10^{-1}$ & $9.21\!\times\!10^{-2}$
& $5.57\!\times\!10^{-2}$ & $3.19\!\times\!10^{-2}$
& $1.89\!\times\!10^{-1}$ & $1.63\!\times\!10^{-1}$
& $1.25\!\times\!10^{-1}$ & $8.83\!\times\!10^{-2}$ \\
\hline
\multirow{3}{*}{\shortstack{Slim\\muon jet\\(short-lived)}}
& Cut-1
& $2.21\!\times\!10^{-1}$ & $1.50\!\times\!10^{-1}$
& $1.05\!\times\!10^{-1}$ & $7.17\!\times\!10^{-2}$
& $2.44\!\times\!10^{-1}$ & $2.19\!\times\!10^{-1}$
& $1.81\!\times\!10^{-1}$ & $1.40\!\times\!10^{-1}$ \\
& Cut-2
& $3.90\!\times\!10^{-2}$ & $3.05\!\times\!10^{-2}$
& $2.25\!\times\!10^{-2}$ & $1.55\!\times\!10^{-2}$
& $2.00\!\times\!10^{-2}$ & $1.95\!\times\!10^{-2}$
& $1.86\!\times\!10^{-2}$ & $1.51\!\times\!10^{-2}$ \\
& Cut-3
& $3.38\!\times\!10^{-2}$ & $2.86\!\times\!10^{-2}$
& $2.18\!\times\!10^{-2}$ & $1.52\!\times\!10^{-2}$
& $1.94\!\times\!10^{-2}$ & $1.89\!\times\!10^{-2}$
& $1.83\!\times\!10^{-2}$ & $1.49\!\times\!10^{-2}$ \\
\hline
\end{tabular}
\end{adjustbox}
\caption{Signal cut efficiencies for the short-lived muon channels
at BP4 and BP5 with $c\tau=0.1~\mathrm{mm}$.}
\label{tab:eff_iso_short}
\label{tab:eff_jet_short}
\end{table}

\begin{table}[htbp]
\centering
\footnotesize
\linespread{1}\selectfont
\setlength{\tabcolsep}{6pt}
\renewcommand{\arraystretch}{1.11}
\begin{adjustbox}{max width=\textwidth}
\begin{tabular}{|c|c|c|ccccc|}
\hline
Sample & BP & Cut
& $b\bar b\gamma$ & $t\bar t\gamma$
& $\tau^+\tau^-\gamma$ & $jj\gamma$
& $\mu^+\mu^-\nu\bar{\nu}\gamma$ \\
\hline
\multirow{6}{*}{\shortstack{Isolated muon\\(short-lived)}}
& \multirow{3}{*}{BP4}
& Cut-1
& $7.89\!\times\!10^{-4}$ & $1.85\!\times\!10^{-4}$
& $2.03\!\times\!10^{-2}$ & $1.60\!\times\!10^{-5}$
& $3.41\!\times\!10^{-1}$ \\
& & Cut-2
& $2.00\!\times\!10^{-6}$ & $5.00\!\times\!10^{-7}$
& $2.49\!\times\!10^{-4}$ & $0.00$
& $4.00\!\times\!10^{-5}$ \\
& & Cut-3
& $2.00\!\times\!10^{-6}$ & $5.00\!\times\!10^{-7}$
& $2.38\!\times\!10^{-4}$ & $0.00$
& $2.30\!\times\!10^{-5}$ \\
\cline{2-8}
& \multirow{3}{*}{BP5}
& Cut-1
& $7.89\!\times\!10^{-4}$ & $1.85\!\times\!10^{-4}$
& $2.03\!\times\!10^{-2}$ & $1.60\!\times\!10^{-5}$
& $3.41\!\times\!10^{-1}$ \\
& & Cut-2
& $0.00$ & $1.00\!\times\!10^{-6}$
& $4.16\!\times\!10^{-4}$ & $0.00$
& $2.36\!\times\!10^{-4}$ \\
& & Cut-3
& $0.00$ & $1.00\!\times\!10^{-6}$
& $4.14\!\times\!10^{-4}$ & $0.00$
& $1.45\!\times\!10^{-4}$ \\
\hline
\multirow{6}{*}{\shortstack{Slim muon jet\\(short-lived)}}
& \multirow{3}{*}{BP4}
& Cut-1
& $7.89\!\times\!10^{-4}$ & $1.85\!\times\!10^{-4}$
& $2.03\!\times\!10^{-2}$ & $1.60\!\times\!10^{-5}$
& $3.41\!\times\!10^{-1}$ \\
& & Cut-2
& $1.15\!\times\!10^{-5}$ & $5.00\!\times\!10^{-7}$
& $4.30\!\times\!10^{-5}$ & $0.00$
& $4.50\!\times\!10^{-6}$ \\
& & Cut-3
& $5.00\!\times\!10^{-7}$ & $0.00$
& $3.40\!\times\!10^{-5}$ & $0.00$
& $4.00\!\times\!10^{-6}$ \\
\cline{2-8}
& \multirow{3}{*}{BP5}
& Cut-1
& $7.89\!\times\!10^{-4}$ & $1.85\!\times\!10^{-4}$
& $2.03\!\times\!10^{-2}$ & $1.60\!\times\!10^{-5}$
& $3.41\!\times\!10^{-1}$ \\
& & Cut-2
& $0.00$ & $0.00$
& $1.05\!\times\!10^{-5}$ & $0.00$
& $1.00\!\times\!10^{-6}$ \\
& & Cut-3
& $0.00$ & $0.00$
& $9.50\!\times\!10^{-6}$ & $0.00$
& $1.00\!\times\!10^{-6}$ \\
\hline
\end{tabular}
\end{adjustbox}
\caption{Background cut efficiencies for the short-lived muon
channels at BP4 and BP5, corresponding to $m_{\rho_d^0}=5$
and $10~\mathrm{GeV}$, respectively.
The slim muon jet efficiencies are evaluated at
$m_{Z'}=1550~\mathrm{GeV}$.}
\label{tab:bgeff_iso_short}
\label{tab:bgeff_jet_short}
\end{table}

\begin{table}[htbp]
\centering
\small
\setlength{\tabcolsep}{7pt}
\renewcommand{\arraystretch}{1.1}
\begin{tabular}{|c|cc|cc|}
\hline
\multicolumn{1}{|c|}{\multirow{2}{*}{Process}} & \multicolumn{2}{c|}{BP4 ($m_{\rho_d^0}=5~\mathrm{GeV}$)} & \multicolumn{2}{c|}{BP5 ($m_{\rho_d^0}=10~\mathrm{GeV}$)} \\
\cline{2-5}
 & Isolated muon & Slim muon jet & Isolated muon & Slim muon jet \\
\hline
$t\bar{t}\gamma$ & 0.0019 & 0.0000 & 0.0038 & 0.0000 \\
$\mu^+\mu^-\nu\bar{\nu}\gamma$ & 0.2445 & 0.0425 & 1.5414 & 0.0106 \\
$\tau^+\tau^-\gamma$ & 0.6447 & 0.0919 & 1.1190 & 0.0257 \\
$jj\gamma$ & 0.0000 & 0.0000 & 0.0000 & 0.0000 \\
$b\bar{b}\gamma$ & 0.0167 & 0.0042 & 0.0000 & 0.0000 \\
\hline
\textbf{Total} & 0.9077 & 0.1386 & 2.6642 & 0.0363 \\
\hline
\end{tabular}
\caption{Expected number of background events $N_b$ for the short-lived channels at $m_{Z'}=1550~\mathrm{GeV}$.}
\label{tab:nc3_s3_short_muon_part_nb_1550}
\end{table}

\begin{table}[htbp]
\centering
\footnotesize
\linespread{1}\selectfont
\setlength{\tabcolsep}{3.4pt}
\renewcommand{\arraystretch}{1.11}
\begin{adjustbox}{max width=\textwidth}
\begin{tabular}{|c|c|cccc|cccc|}
\hline
\multirow{3}{*}{Sample} & \multirow{3}{*}{Cut}
& \multicolumn{4}{c|}{\textbf{BP4} ($m_{\rho_d^0}=5~\mathrm{GeV}$)}
& \multicolumn{4}{c|}{\textbf{BP5} ($m_{\rho_d^0}=10~\mathrm{GeV}$)} \\
\cline{3-10}
& & \multicolumn{4}{c|}{$m_{Z'}$ [GeV]}
  & \multicolumn{4}{c|}{$m_{Z'}$ [GeV]} \\
& & 550 & 1050 & 1550 & 2050
  & 550 & 1050 & 1550 & 2050 \\
\hline
\multirow{4}{*}{\shortstack{SVEJ}}
& Cut-1
& $5.35\!\times\!10^{-1}$ & $6.25\!\times\!10^{-1}$
& $6.53\!\times\!10^{-1}$ & $6.37\!\times\!10^{-1}$
& $4.64\!\times\!10^{-1}$ & $5.62\!\times\!10^{-1}$
& $6.19\!\times\!10^{-1}$ & $6.50\!\times\!10^{-1}$ \\
& Cut-2
& $4.00\!\times\!10^{-1}$ & $5.01\!\times\!10^{-1}$
& $5.42\!\times\!10^{-1}$ & $5.40\!\times\!10^{-1}$
& $3.65\!\times\!10^{-1}$ & $4.65\!\times\!10^{-1}$
& $5.27\!\times\!10^{-1}$ & $5.62\!\times\!10^{-1}$ \\
& Cut-3
& $3.61\!\times\!10^{-1}$ & $4.64\!\times\!10^{-1}$
& $5.05\!\times\!10^{-1}$ & $5.05\!\times\!10^{-1}$
& $3.29\!\times\!10^{-1}$ & $4.29\!\times\!10^{-1}$
& $4.90\!\times\!10^{-1}$ & $5.25\!\times\!10^{-1}$ \\
& Cut-4
& $1.92\!\times\!10^{-1}$ & $2.45\!\times\!10^{-1}$
& $2.69\!\times\!10^{-1}$ & $2.73\!\times\!10^{-1}$
& $1.70\!\times\!10^{-1}$ & $2.18\!\times\!10^{-1}$
& $2.50\!\times\!10^{-1}$ & $2.71\!\times\!10^{-1}$ \\
\hline
\multirow{4}{*}{\shortstack{SVDJ}}
& Cut-1
& $5.35\!\times\!10^{-1}$ & $6.25\!\times\!10^{-1}$
& $6.53\!\times\!10^{-1}$ & $6.37\!\times\!10^{-1}$
& $4.64\!\times\!10^{-1}$ & $5.62\!\times\!10^{-1}$
& $6.19\!\times\!10^{-1}$ & $6.50\!\times\!10^{-1}$ \\
& Cut-2
& $4.00\!\times\!10^{-1}$ & $5.01\!\times\!10^{-1}$
& $5.42\!\times\!10^{-1}$ & $5.40\!\times\!10^{-1}$
& $3.65\!\times\!10^{-1}$ & $4.65\!\times\!10^{-1}$
& $5.27\!\times\!10^{-1}$ & $5.62\!\times\!10^{-1}$ \\
& Cut-3
& $7.32\!\times\!10^{-2}$ & $9.66\!\times\!10^{-2}$
& $1.06\!\times\!10^{-1}$ & $1.05\!\times\!10^{-1}$
& $7.37\!\times\!10^{-2}$ & $9.60\!\times\!10^{-2}$
& $1.10\!\times\!10^{-1}$ & $1.18\!\times\!10^{-1}$ \\
& Cut-4
& $6.72\!\times\!10^{-2}$ & $8.42\!\times\!10^{-2}$
& $8.12\!\times\!10^{-2}$ & $7.99\!\times\!10^{-2}$
& $6.84\!\times\!10^{-2}$ & $8.41\!\times\!10^{-2}$
& $8.51\!\times\!10^{-2}$ & $9.10\!\times\!10^{-2}$ \\
\hline
\multirow{4}{*}{\shortstack{SVJ}}
& Cut-1
& $5.30\!\times\!10^{-1}$ & $5.01\!\times\!10^{-1}$
& $4.16\!\times\!10^{-1}$ & $3.01\!\times\!10^{-1}$
& $4.69\!\times\!10^{-1}$ & $5.43\!\times\!10^{-1}$
& $5.34\!\times\!10^{-1}$ & $4.66\!\times\!10^{-1}$ \\
& Cut-2
& $4.38\!\times\!10^{-1}$ & $4.38\!\times\!10^{-1}$
& $3.70\!\times\!10^{-1}$ & $2.70\!\times\!10^{-1}$
& $3.83\!\times\!10^{-1}$ & $4.65\!\times\!10^{-1}$
& $4.70\!\times\!10^{-1}$ & $4.16\!\times\!10^{-1}$ \\
& Cut-3
& $3.22\!\times\!10^{-1}$ & $3.40\!\times\!10^{-1}$
& $2.95\!\times\!10^{-1}$ & $2.15\!\times\!10^{-1}$
& $2.87\!\times\!10^{-1}$ & $3.63\!\times\!10^{-1}$
& $3.81\!\times\!10^{-1}$ & $3.44\!\times\!10^{-1}$ \\
& Cut-4
& $1.72\!\times\!10^{-1}$ & $1.58\!\times\!10^{-1}$
& $1.31\!\times\!10^{-1}$ & $8.92\!\times\!10^{-2}$
& $1.30\!\times\!10^{-1}$ & $1.63\!\times\!10^{-1}$
& $1.56\!\times\!10^{-1}$ & $1.30\!\times\!10^{-1}$ \\
\hline
\end{tabular}
\end{adjustbox}
\caption{Signal cut efficiencies for the tau channels at BP4
and BP5 after the cuts in Table~\ref{tab:sel_tau}.
We use $c\tau=50~\mathrm{mm}$ for SVEJ and SVDJ
and $c\tau=0.1~\mathrm{mm}$ for SVJ.}
\label{tab:eff_sig_3dvs}
\label{tab:eff_sig_svdj}
\label{tab:eff_sig_svj}
\end{table}

\begin{table}[htbp]
\centering
\small
\linespread{1}\selectfont
\setlength{\tabcolsep}{4pt}
\renewcommand{\arraystretch}{1.1}
\begin{adjustbox}{max width=\textwidth}
\begin{tabular}{|c|cccc|cccc|}
\hline
\multirow{3}{*}{\textbf{Cut}} & \multicolumn{4}{c|}{$t\bar t\gamma$} & \multicolumn{4}{c|}{$b\bar b\gamma$} \\
\cline{2-9}
 & \multicolumn{4}{c|}{$m_{Z'}$ [GeV]} & \multicolumn{4}{c|}{$m_{Z'}$ [GeV]} \\
 & 550 & 1050 & 1550 & 2050 & 550 & 1050 & 1550 & 2050 \\
\hline
Cut-1 & $3.75\times10^{-1}$ & $3.75\times10^{-1}$ & $3.75\times10^{-1}$ & $3.75\times10^{-1}$ & $4.54\times10^{-1}$ & $4.54\times10^{-1}$ & $4.54\times10^{-1}$ & $4.54\times10^{-1}$ \\
Cut-2 & $3.75\times10^{-1}$ & $3.75\times10^{-1}$ & $3.75\times10^{-1}$ & $3.75\times10^{-1}$ & $4.54\times10^{-1}$ & $4.54\times10^{-1}$ & $4.54\times10^{-1}$ & $4.54\times10^{-1}$ \\
Cut-3 & $1.31\times10^{-2}$ & $1.31\times10^{-2}$ & $1.31\times10^{-2}$ & $1.31\times10^{-2}$ & $5.22\times10^{-2}$ & $5.22\times10^{-2}$ & $5.22\times10^{-2}$ & $5.22\times10^{-2}$ \\
Cut-4 & $1.90\times10^{-4}$ & $2.15\times10^{-4}$ & $1.40\times10^{-4}$ & $1.40\times10^{-4}$ & $2.07\times10^{-3}$ & $2.07\times10^{-3}$ & $1.90\times10^{-4}$ & $1.90\times10^{-4}$ \\
\hline
\end{tabular}%
\end{adjustbox}
\vskip 4pt
\begin{adjustbox}{max width=\textwidth}
\begin{tabular}{|c|cccc|cccc|}
\hline
\multirow{3}{*}{\textbf{Cut}} & \multicolumn{4}{c|}{$jj\gamma$} & \multicolumn{4}{c|}{$\tau^+\tau^-\gamma$} \\
\cline{2-9}
 & \multicolumn{4}{c|}{$m_{Z'}$ [GeV]} & \multicolumn{4}{c|}{$m_{Z'}$ [GeV]} \\
 & 550 & 1050 & 1550 & 2050 & 550 & 1050 & 1550 & 2050 \\
\hline
Cut-1 & $2.48\times10^{-1}$ & $2.48\times10^{-1}$ & $2.48\times10^{-1}$ & $2.48\times10^{-1}$ & $6.53\times10^{-1}$ & $6.53\times10^{-1}$ & $6.53\times10^{-1}$ & $6.53\times10^{-1}$ \\
Cut-2 & $2.47\times10^{-1}$ & $2.47\times10^{-1}$ & $2.47\times10^{-1}$ & $2.47\times10^{-1}$ & $6.51\times10^{-1}$ & $6.51\times10^{-1}$ & $6.51\times10^{-1}$ & $6.51\times10^{-1}$ \\
Cut-3 & $6.07\times10^{-2}$ & $6.07\times10^{-2}$ & $6.07\times10^{-2}$ & $6.07\times10^{-2}$ & $6.41\times10^{-1}$ & $6.41\times10^{-1}$ & $6.41\times10^{-1}$ & $6.41\times10^{-1}$ \\
Cut-4 & $3.50\times10^{-5}$ & $3.50\times10^{-5}$ & $2.50\times10^{-6}$ & $2.50\times10^{-6}$ & $1.33\times10^{-4}$ & $1.45\times10^{-4}$ & $5.50\times10^{-5}$ & $5.75\times10^{-5}$ \\
\hline
\end{tabular}%
\end{adjustbox}
\caption{Background cut efficiencies for the SVJ channel. Each row includes all preceding cuts in Table~\ref{tab:sel_tau}.}
\label{tab:bgeff_svj}
\end{table}

\section{Dark pion reaction rates and relic density calculation}
\label{sec:rdapp}

\begin{table}[htbp]
\centering
\small
\setlength{\tabcolsep}{8pt}
\renewcommand{\arraystretch}{1.15}
\begin{tabular}{|c|c|c|c|}
\hline
$m_{\rho_d}$ [GeV] & $r_A$ & $r_B$ & $r_C$ \\
\hline
1  & 1.469592 & 1.479897 & 1.480000 \\
3  & 1.402041 & 1.411018 & 1.411224 \\
5  & 1.390051 & 1.399135 & 1.399235 \\
10 & 1.360765 & 1.369303 & 1.369592 \\
\hline
\end{tabular}
\caption{Fixed mass ratios $r=m_{\rho_d}/m_{\pi_d}$ used for benchmarks A, B, and C in Fig.~\ref{fig:relic_abc}.}
\label{tab:abc_mass_ratios}
\end{table}

\subsection{Two-body reactions}

The three dark pion states have equal densities so that the density of $\pi_d^+\pi_d^-$ pairs is $n_{\pi_d^+}n_{\pi_d^-}=n_{\pi_d}^2/9$. Each annihilation removes two dark pions, giving the factor $2/9$ in the direct contribution to Eq.~\eqref{eq:dark_pion_yield_boltzmann}, 
\begin{equation}
\langle\sigma v\rangle_{\mathrm{dir,eff}}
=\frac{2}{9}\sum_{\ell=\mu,\tau}\left(
\langle\sigma v\rangle_{\pi_d^+\pi_d^-\to\ell^+\ell^-}
+\langle\sigma v\rangle_{\pi_d^+\pi_d^-\to\nu_\ell\bar\nu_\ell}\right).
\label{eq:rdapp_direct}
\end{equation}
The matrix elements include exchange of both physical neutral vectors,
$\rho_d^0$ and $Z'$, and their interference.

Detailed balance relates each forbidden channel to its inverse because their reaction densities are equal in equilibrium~\cite{Bernreuther:2019pfb}. Summing the inverse channels gives

\begin{equation}
\langle\sigma v\rangle_{\mathrm{forb,eff}}=
\frac{2}{(n_{\pi_d}^{\rm eq})^2}
\sum_{ab\to ce}
\frac{n_{\rho_d^a}^{\rm eq}n_{\rho_d^b}^{\rm eq}}{1+\delta_{ab}}\,
\langle\sigma v\rangle_{\rho_d^a\rho_d^b\to\pi_d^c\pi_d^e}.
\label{eq:rdapp_forbidden}
\end{equation}
The factor $1/(1+\delta_{ab})$ accounts for identical incoming particles. The channels in the sum are
$\rho_d^0\rho_d^0\to\pi_d^+\pi_d^-$,
$\rho_d^+\rho_d^-\to\pi_d^+\pi_d^-,\,\pi_d^0\pi_d^0$,
$\rho_d^0\rho_d^\pm\to\pi_d^0\pi_d^\pm$, and
$\rho_d^\pm\rho_d^\pm\to\pi_d^\pm\pi_d^\pm$.
We use the physical mass $m_i$ of each charge state in the equilibrium density
$n_i^{\rm eq}=g_i m_i^2 T K_2(m_i/T)/(2\pi^2)$, where $K_2 (x)$ is the modified Bessel function of the second
kind of order two, and $g_{\rho_d^a}=3$ and $g_{\pi_d^a}=1$. 
The neutral vector mass is obtained by diagonalizing the mixed vector
system. The mass of $\rho^{\pm}_d$ equal to the input $m_{\rho_d}$.
The splitting is less than $0.5\%$ of this input mass throughout the scan. 

\subsection{Three-body reaction}

At leading nonrelativistic order, the incoming dark pion momenta are set to zero. Using a common $m_{\rho_d}$ for the three dark vector states and writing $y=r^2/4$ gives 
\begin{equation}
\langle\sigma v^2\rangle_{3\to2,\mathrm{eff}}=
\frac{\overline{|\mathcal{M}|^2}}{432\pi m_{\pi_d}^3}
\sqrt{(1-y)(4-y)} .
\label{eq:rdapp_three}
\end{equation}
The squared amplitude is averaged over initial flavors and summed over final states. Equation~(8) of Ref.~\cite{Bernreuther:2023kcg} gives the event rate, including $1/3!$ for the initial dark pions. Each event removes two dark pions, changing the denominator from $864\pi m_{\pi_d}^3$ to $432\pi m_{\pi_d}^3$ in the yield equation.

For two dark flavors, we use $u=(\Gamma_{\pi_d,\mathrm{th}}/m_{\pi_d})^2$
and the following expressions in the scan,
\begin{align}
\overline{|\mathcal{M}|^2}
&=\frac{8 m_{\pi_d}^{4}(1-y)(4-y)(u+4y^2)}
 {3 f_{\pi_d}^6(u+64)(2y+1)^2}
 \frac{80u(13y+2)^2+1440(6y+1)^2}{9u+64(1-y)^2},
\label{eq:rdapp_amplitude}\\
\Gamma_{\pi_d,\mathrm{th}}
&=\frac{3 m_{\pi_d}^3}{\pi^2 x^2}\,\sigma_c\,e^{-x},
\qquad \sigma_c=\frac{23m_{\pi_d}^2}{384\pi f_{\pi_d}^4}.
\label{eq:rdapp_pionwidth}
\end{align} 
We derive the amplitude directly from Eq.~\eqref{eq:dark_meson_eft}. The tree-level diagrams have the topologies shown in Fig.~\ref{fig:relic_reactions}. The dark pion exchange diagrams combine a four dark pion vertex with a $\rho_d\pi_d\pi_d$ vertex. The four dark pion vertex receives contributions from both the derivative term and the mass term $m_{\pi_d}^2\operatorname{Tr}(\Pi^4)/(3f_{\pi_d}^2)$. In the nonrelativistic limit, the mass term adds $+4m_{\pi_d}^2$ to the momentum brackets of the dark pion exchange amplitude. The contact diagram uses the $\rho_d\pi_d^4$ vertex proportional to $g/f_{\pi_d}^2$ from the same Lagrangian. For every assignment of the initial and final flavors, we sum the tree amplitudes before squaring. We then sum over final states and average over initial flavors. For two dark flavors, this yields the width-independent term $(160/9)[(52y+8)+(2y+1)]^2=1440(6y+1)^2$ in the numerator bracket of Eq.~\eqref{eq:rdapp_amplitude}.

As $r\to2$, the intermediate dark pion approaches its mass shell. We regulate this pole with the thermal width $\Gamma_{\pi_d,\mathrm{th}}$ of Eq.~\eqref{eq:rdapp_pionwidth}. This width is the rate at which a nonrelativistic dark pion scatters off bath dark pions with the cross section $\sigma_c$. Following Eq.~(14) of the Supplemental Material to Ref.~\cite{Bernreuther:2023kcg}, we integrate this rate over the Maxwell--Boltzmann distribution of the bath dark pions with the momentum measure $d^3p/(2\pi)^3$. For two dark flavors, this gives the coefficient $3/\pi^2$\footnote{The corresponding expressions in Ref.~\cite{Bernreuther:2023kcg} contain $(160/9)(50y+7)^2$ in place of $1440(6y+1)^2$ [its Eq.~(9)], and the coefficient $24\pi$ in place of $3/\pi^2$ in the thermal width [its Eq.~(11)]. For $1<r<2$ and $x\gtrsim10$, our $\langle\sigma v^2\rangle_{3\to2,\mathrm{eff}}$ is larger than the rate obtained with those expressions by $22$--$33\%$; for example, the two rates differ by $26\%$ at $r=1.5$. The difference comes almost entirely from the width-independent term. At these temperatures, $u\ll(1-y)^2$ for both choices of the width, so the different width coefficients change the rate by less than $0.2\%$ for $r\leq1.999$.}.


\end{document}